%% file: main.tex
\documentclass[10pt, conference, letterpaper]{ IEEEtran}
\IEEEoverridecommandlockouts     

\usepackage[utf8]{inputenc}
\usepackage{xfrac}
\usepackage{amsmath}
\usepackage{amsthm}
\usepackage{amssymb}
\usepackage{mathtools}
\usepackage{enumerate}
\usepackage{bbm}
\usepackage{algorithm}
\usepackage{algpseudocode}
\usepackage{epsfig}
\usepackage{xcolor}
\usepackage{graphicx}
\usepackage{caption}
\usepackage{subcaption}
\usepackage{cases}
\usepackage{url}
\usepackage{cite}
\usepackage{mleftright}
\usepackage{xparse}
\usepackage{multirow}
\usepackage{xr}
\usepackage{comment}
\usepackage{float} 
\usepackage{multicol}
\usepackage{tabularx,makecell,booktabs,array}
\usepackage{arydshln} 
\usepackage{textcomp}
\usepackage{placeins}
\usepackage{enumitem}

\DeclareMathOperator*{\argmax}{arg\,max}
\DeclareMathOperator*{\argmin}{arg\,min}

\usepackage{soul}

\newtheorem{lemma}{\bf Lemma}
\newtheorem{theorem}{\bf Theorem}
\newtheorem{proposition}{\bf Proposition}
\newtheorem{corollary}{\bf Corollary}

\begin{document}


\title{Age-Optimal Transmit Power Control for LEO Satellite IoT Systems}

\author{Sunjung Kang, Vishrant Tripathi, and Christopher G. Brinton
    \thanks{S. Kang is with the Department of Electrical Engineering
    and Computer Science, Gwangju Institute of Science and Technology
    (GIST), Gwangju 61005, Republic of Korea.
    E-mail: sunjungkang@gist.ac.kr.}
    \thanks{V. Tripathi and C. G. Brinton are with the Elmore Family
    School of Electrical and Computer Engineering, Purdue University,
    West Lafayette, IN 47907, USA.
    E-mail: \{tripathv,cgb\}@purdue.edu.}
}


     

\maketitle
\input{Input0_abstract}

\IEEEdisplaynontitleabstractindextext

\IEEEpeerreviewmaketitle

\input{Input1_introduction}

\input{Input2_system_model}

\input{Input3_Lower_bound}

\input{Input4_MDP}

\input{Input4_P1_L}

\input{Input5_Virtual_Queue}

\input{Input6_Simulation}

\input{Input7_Conclusion}

\bibliographystyle{IEEEtran}
\bibliography{sunjung_LEO}

\appendices
\numberwithin{equation}{section}
\renewcommand{\theequation}{\Alph{section}.\arabic{equation}}

\input{Input9_Appendix}

\end{document}

%% file: Input0_abstract.tex
\begin{abstract}
Low Earth  Orbit (LEO) can support freshness-critical IoT applications in remote and underserved areas. In these systems, the uplink quality varies predictably with satellite motion, enabling transmit-power allocation across favorable and unfavorable channel phases. In this work, we study age-aware transmit-power allocation for power-constrained ground sensors with the goal of minimizing long-term average Age of Information (AoI). A central challenge is that average AoI depends not only on the frequency of successful updates but also on their temporal placement along the predictable LEO channel cycle. We capture this effect through a novel phase-aware lower bound and show that throughput maximization can be substantially misaligned with time-average AoI minimization. This motivates age-aware power control, where the value of transmit power depends jointly on the current AoI, predictable channel evolution, and long-term power budget. We formulate the problem as a constrained Markov decision process (CMDP) and show that, despite this coupling, the optimal policy admits an age and phase dependent threshold structure. To reduce the computational burden of the CMDP, we develop lower-complexity phase-aware policies with explicit performance guarantees. Numerical results show that age and phase aware power allocation reduces time-average AoI compared with success rate oriented and phase-only baselines.
\end{abstract}

%% file: Input1_Introduction.tex
\section{Introduction}\label{sec:introduction}

Low Earth Orbit (LEO) satellite networks are emerging as a key component of Non-Terrestrial Networks (NTNs), with the potential to extend  connectivity to remote, rural, maritime, and disaster-affected areas where terrestrial infrastructure is unavailable or unreliable~\cite{3gpp2020study,lin20215g,wang2022performance}. This trend is also reflected in standardization efforts for satellite access and IoT-oriented NTN services, including 3GPP studies on New Radio over NTN (NR-NTN) and Narrowband Internet of Things/enhanced Machine-Type Communication (NB-IoT/eMTC) support over NTN~\cite{3gpp2020study,3gpp36763}. In such systems, ground sensors may transmit compact status updates, telemetry reports, or alarm messages to a passing satellite or to the entry point of a satellite network, rather than large data files~\cite{conti2020nbiot,wang2022performance}. For these satellite IoT applications, reliable delivery alone is not sufficient: the usefulness of the received information depends critically on how fresh it is when it arrives. Age of Information (AoI) provides a natural metric for quantifying such freshness by measuring the time elapsed since the generation time of the most recently received update~\cite{kaul2012real,sun2017update,yates2021age}.

A distinctive feature of LEO satellite IoT is that the uplink quality varies \textit{predictably} with satellite motion, visibility windows, and handovers~\cite{3gpp2020study,lin20215g,conti2020nbiot,wang2022performance}. Unlike generic fading variations, this geometry-driven channel variation creates recurrent favorable and unfavorable transmission phases whose timing can be anticipated. This predictability opens up the possibility of shifting transmit power across temporal phases. However, for freshness-critical status updates, it is not clear how such power shifting should be performed, since the value of a transmission depends on the current information freshness, the current and future link qualities, and the long-term power budget.
This raises the following question: 
\begin{itemize}[topsep=2pt]
\item[ ] \textbf{\textit{How should a power-constrained ground sensor allocate transmit power over predictable LEO channel phases to minimize the long-term average AoI?}}
\end{itemize}

In this paper, we study this question through an age- and phase-aware power-control framework. We first examine the relationship between successful-update-rate maximization and time-average AoI minimization, and then formulate the AoI-optimal power-control problem as a constrained Markov decision process whose state captures both the LEO temporal phase and the current AoI.

\subsection{Related Work}

\subsubsection{AoI-Aware Scheduling and Power Control}

AoI-aware scheduling has been extensively studied in wireless and networked systems. Prior work has considered wireless broadcast networks, stochastic packet arrivals, timely-throughput constraints, and multi-source scheduling, demonstrating that freshness-aware decisions can differ from throughput- or delay-oriented scheduling~\cite{kadota2019minimizing,bedewy2021optimal,hsu2018age,talak2018optimizing,fountoulakis2023scheduling}. A complementary line of work has investigated power- and energy-constrained status updating under transmission costs, energy-harvesting constraints, packet erasures, finite batteries, and service preemption~\cite{yates2015lazy,bacinoglu2018achieving,arafa2017age,farazi2018age,feng2021age,hatami2021aoi}. These studies show that freshness-aware control must balance update urgency with available resources, often yielding age-dependent or threshold policies.

Another related line of work considers AoI over fading and time-varying channels, including channel-aware sampling, scheduling, power control, and adaptive transmission over random or Markovian channel processes~\cite{talak2020improving,qiao2019age,yates2017status,jaiswal2024age,wang2021adaptive}. These works demonstrate the benefit of exploiting channel state when transmission opportunities vary. In our setting, however, the dominant channel variation follows a predictable and recurrent profile induced by satellite motion, visibility, and handovers. This predictability allows favorable and unfavorable phases to be anticipated, making the timing of power allocation within the channel cycle an integral part of freshness-aware control.

Several works have investigated the relationship between throughput and information freshness. Prior studies have shown that age-optimal and throughput-optimal policies can exhibit different structures in RF-powered status-update systems~\cite{abd2020reinforcement}, and that throughput-maximizing configurations in random-access networks may degrade AoI~\cite{munari2023dynamic}. The tradeoff between AoI and throughput has been studied in routing-aware multi-hop wireless networks~\cite{lou2020aoi}. Our work sharpens this observation in a power-controlled system with predictable periodic channel variation by showing that the AoI loss of successful-update-rate maximization can grow linearly with the channel-cycle length, as successful updates may become temporally concentrated within favorable portions of the cycle.

\subsubsection{Information Freshness in NTNs} 
Freshness in satellite and NTNs has recently attracted attention. Prior studies have analyzed AoI in LEO satellite multi-hop networks, satellite IoT systems, NOMA-based LEO networks, and freshness-critical satellite communication protocols~\cite{chiariotti2020information,soret2020latency,li2019age,lin2024energy,lu2023analysis,guo2024service,ke2025information,zhang2025age}. More closely related to our setting,~\cite{zhang2025age} analyzes LEO satellite-terrestrial uplinks under a prescribed Slotted Aloha access  and fixed transmit power, deriving average-AoI expressions through an induced transmission-success probability. In contrast, we retain the predictable LEO serving-link profile in the AoI dynamics, so that the temporal phase, current AoI, and power decision jointly determine freshness. This is essential since average AoI depends not only on update frequency but also on the temporal placement of successful updates. Building on this model, we study how transmit power should be allocated across LEO temporal phases under average and peak power constraints.

Overall, these studies leave open how predictable LEO channel evolution should be exploited for freshness-aware transmit-power control under average and peak power constraints. We address this gap by optimizing power allocation across the recurrent LEO temporal phases.


\subsection{Contributions}

In this paper, we study the coupled effects of information age, transmit power, and predictable channel evolution in LEO-IoT systems. Unlike prior studies that analyze freshness under prescribed satellite-link, access, or resource models, we formulate an age- and phase-aware power-control problem that accounts jointly for the current AoI, channel condition, and anticipated future link quality.



\begin{itemize}
\item We formulate a freshness-critical satellite IoT uplink model in which the success probability depends on transmit power and predictable temporal phases induced by satellite motion, capturing the coupling across AoI, power usage, and channel variation.

\item We establish a policy-independent phase-aware lower bound using cumulative marginal success probabilities over preceding phases without assuming independent update outcomes. By preserving the temporal ordering of update opportunities, the bound exposes the mismatch between throughput maximization and AoI minimization.

\item We formulate the AoI-optimal power-control problem as a CMDP with average and peak power constraints. Through a Lagrangian analysis, we derive age and phase dependent threshold structures that balances the AoI-reduction value of success against its power cost.

\item We design low-complexity phase-aware power control policies and derive explicit performance guarantees relative to the optimal policy. Numerical results demonstrate the gains of age and phase aware power allocation over throughput and channel-only baselines.
\end{itemize}

%% file: Input2_system_model.tex
\section{System Model}
\label{sec:system_model}

\begin{figure} 
    \centering 
    \includegraphics[width=\linewidth]{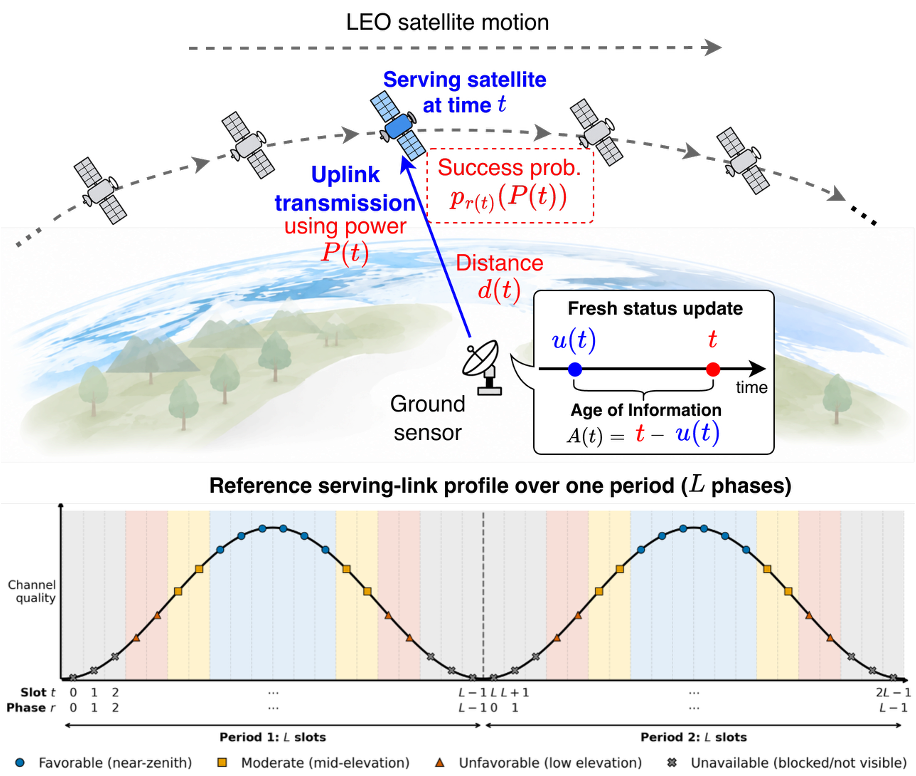}
    \caption{System model for uplink status updates from a ground sensor to a LEO satellite constellation.
    \vspace{-3mm}
    } 
    \label{fig:system_model}   
\end{figure}

We consider a freshness-critical LEO-IoT system in which a power-constrained ground sensor transmits status updates to an LEO satellite constellation over a predictable time-varying uplink, as illustrated in Fig.~\ref{fig:system_model}. Time is divided into slots indexed by $t=0,1,2,\ldots$, where each slot represents one packet-level uplink opportunity.\footnote{This packet-level abstraction suits remote monitoring applications in which ground sensors transmit compact status updates, such as sensing reports, telemetry, or alarms. It is consistent with 3GPP studies of NB-IoT/eMTC over NTNs, including satellite IoT, LEO/GEO scenarios, sub-6 GHz operation, and link-budget evaluations~\cite{3gpp36763}, as well as NB-IoT-over-NTN link-budget analyses using narrowband uplink resources~\cite{conti2020nbiot}.} At the beginning of each slot, the sensor generates a fresh fixed-size status update for immediate transmission using a fixed packet format and modulation-and-coding scheme. Under this fixed-rate model, higher transmit power improves decoding reliability without changing the packet duration \cite{tse2005fundamentals,dulek2013optimum,lagen2020new}.

\subsection{LEO Geometry and Reference Serving-Link Profile}
\label{subsec:leo_geometry}
The ground sensor is associated with a serving satellite according to a predetermined rule, such as shortest-distance association. We do not optimize association or handover; their effects are captured through the serving-distance profile $d(t)$, which is treated as an input to the power-control problem.
Due to LEO orbital motion, the serving distance varies predictably over time. For orbital altitude $H$, let $R_{\rm orb}=R+H$, where $R$ is the Earth's radius. Let $\theta(t)$ denote the central angle between the ground sensor and the serving satellite, measured at the center of the Earth. The slant distance between the sensor and the serving satellite is given by
\begin{equation*}
    d(t)=\sqrt{R_{\rm orb}^2+R^2-2R_{\rm orb}R\cos\theta(t)}.
\end{equation*}
We impose a maximum serviceable slant range $d_{\max}^{\rm vis}$. When $d(t)>d_{\max}^{\rm vis}$, the link is unavailable and the packet success probability is zero.

Motivated by the predictable serving-distance variation induced by satellite constellation motion and handover, we model the serving-link distance using an $L$-slot periodic reference profile. Let $\{d_r\}_{r=0}^{L-1}$ denote the sequence of slant distances over one period, where $d_r$ is the serving distance at temporal phase $r$. For each slot $t$, we define the temporal phase as $r(t)=t\bmod L$. The serving-link distance at slot $t$ is then given by $d(t)=d_{r(t)}$, which implies that $d(t+L)=d(t)$ for all $t\geq 0$.\footnote{
The periodic reference profile captures the dominant predictable variation in the serving-link geometry without requiring the actual satellite trajectories to repeat exactly. Pass-to-pass deviations from this reference profile are treated as perturbations. The robustness of the proposed power-control policies to such deviations is evaluated in Section~\ref{sec:numerical_results}.
}

\subsection{Effective Phase-Dependent Communication Model}
\label{subsec:communication_model}

To characterize periodic uplink reliability, we map the phase-dependent serving distance to the packet-success probability $p_r(P)$ via the link budget and fading model. This yields a concrete LEO instance of the general periodic reliability model used in our analysis. We model the deterministic serving-link condition in phase $r$ by the large-scale channel gain $G_r$, obtained from the serving distance and link-budget parameters. A nominal model is $G_r=G_0d_r^{-\alpha}$, where $\alpha$ is the path-loss exponent and $G_0$ is a link-budget constant. We assume that Doppler shift and carrier-frequency offset are handled by synchronization and compensation mechanisms.

Let $H(t)$ denote the unit-mean Nakagami-$m$ fading power gain, where $m\geq 1/2$ is the fading parameter. We assume that $\{H(t)\}_{t\geq 0}$ are i.i.d. across packet-level transmission slots and that $H(t)$ is independent of the past system history and the sensor's internal randomization. The sensor selects its transmit power $P(t)$ before observing $H(t)$. The probability density function of $H(t)$ is given by
\begin{equation*}
    f_H(x)=\frac{m^m}{\Gamma(m)}x^{m-1}e^{-mx}, \quad x\geq 0,
\end{equation*}
where $\Gamma(\cdot)$ denotes the Gamma function. For integer $m$, the cumulative distribution function is given by
\begin{equation*}
    F_H(x)=1-e^{-mx}\sum_{i=0}^{m-1}\frac{(mx)^i}{i!}, \quad x\geq 0.
\end{equation*}
The special case $m=1$ corresponds to Rayleigh fading, whereas $m>1$ represents less severe fading.

If the sensor transmits with power $P(t)$ in a slot whose temporal phase is $r=r(t)$, the received signal-to-noise ratio (SNR) is modeled as $\gamma_r(P(t))=\frac{P(t)G_rH(t)}{\sigma_n^2}$, where $\sigma_n^2$ is the receiver noise power.
For an unavailable phase $r$ with $d_r>d_{\max}^{\rm vis}$, we set $p_r(P)=0$ for all $P\in[0,P_{\max}]$. For a serviceable phase, a packet is successfully decoded if the received SNR is at least $\gamma_{\rm th}$. Accordingly, for $P>0$, the packet success probability in phase $r$ is given by
\begin{align*}
    p_r(P)
    &:=\mathbb{P}\{\gamma_r(P)\geq\gamma_{\rm th}\}
    =\mathbb{P}\left\{H(t)\geq\frac{\gamma_{\rm th}\sigma_n^2}{PG_r}\right\}\\
    &=1-F_H\left(\frac{\gamma_{\rm th}\sigma_n^2}{PG_r}\right).
\end{align*}

For an integer Nakagami parameter $m$ and a serviceable phase $r$, define the phase-dependent link parameter $\kappa_r:=\frac{m\gamma_{\rm th}\sigma_n^2}{G_r}$, which captures the effective difficulty of delivering an update in phase $r$. A larger $\kappa_r$ indicates a less favorable link condition. Substituting the Nakagami-$m$ CDF into the above expression yields
\begin{equation}
    p_r(P)=e^{-\frac{\kappa_r}{P}}
    \sum_{i=0}^{m-1}\frac{1}{i!}
    \left(\frac{\kappa_r}{P}\right)^i,
    \quad P>0,
    \label{eq:phase_success_probability}
\end{equation}
with $p_r(0)=0$. In particular, under Rayleigh fading ($m=1$), the packet success probability reduces to $p_r(P)=e^{-\kappa_r/P}$ for $P>0$.

\subsection{Age of Information and Power-Control Problem}
\label{subsec:aoi_problem}
Let $A(t)$ denote the AoI at the receiver at the beginning of slot $t$, i.e., the time elapsed since the generation of the most recently received update. If the sensor uses transmit power $P(t)$ in phase $r=r(t)$, the packet is successfully decoded with probability $p_r(P(t))$, which resets the next-slot AoI to one; otherwise, the AoI increases by one. Accordingly, the AoI evolves as
\begin{equation*}
    A(t+1)=
    \begin{cases}
        1, & \text{with probability } p_{r(t)}(P(t)), \\[0.3em]
        A(t)+1, & \text{with probability } 1-p_{r(t)}(P(t)).
    \end{cases}
\end{equation*}

Let $\mathcal{M}$ denote the class of non-anticipative power-control policies under which $P(t)$ may depend on the current phase, the current AoI, past transmission outcomes, and internal randomization, but not on the current fading realization $H(t)$. For a policy $\mu\in\mathcal{M}$, we define the long-term average AoI and transmit power, respectively, as
\begin{align*}
    \bar A_\mu &:= \limsup_{T\to\infty}\frac{1}{T}
    \sum_{t=0}^{T-1}\mathbb{E}_\mu[A(t)], \\[0.3em]
    \bar P_\mu &:= \limsup_{T\to\infty}\frac{1}{T}
    \sum_{t=0}^{T-1}\mathbb{E}_\mu[P(t)],
\end{align*}
where $\mathbb{E}_\mu[\cdot]$ denotes expectation under policy $\mu$.

Our objective is to design a transmit-power control policy that minimizes the long-term average AoI while satisfying average and peak transmit-power constraints:

\noindent\textbf{(P1) Average-AoI Minimization:}
\begin{align*}
    \bar A^\star=\inf_{\mu\in\mathcal{M}} \quad
    & \bar A_\mu \\
    \text{s.t.}\quad
    & \bar P_\mu\leq P_{\mathrm{avg}}, \\
    & 0\leq P(t)\leq P_{\max}, \quad \forall t\geq 0.
\end{align*}
The time-varying effective reliability profile makes the value of transmit power depend on the current phase, while the AoI evolution makes it depend on the urgency of the current status information. In Section~\ref{sec:mdp}, we formulate \textnormal{(P1)} as a constrained Markov decision process (CMDP) and characterize the structure of the resulting age- and phase-aware power-control policy.

%% file: Input3_Lower_bound.tex
\section{A Lower Bound on the Average AoI}
\label{sec:lower_bound}
We derive a policy-independent lower bound on the optimal average AoI of \textnormal{(P1)}. The derivation proceeds in three steps. First, we establish a finite-window lower bound on the expected AoI using only the marginal success probabilities of preceding transmission opportunities, without requiring independence among success events. Second, we exploit the predictable temporal phases to express this bound as a function of a phase-wise success profile. Finally, we minimize this lower-bound function over the profiles compatible with the average- and peak-power constraints, resulting in a finite-dimensional convex program. For $x\in\mathbb{R}$, define $[x]^+:=\max\{x,0\}$, and let $r\ominus i:=(r-i)\bmod L$ denote backward cyclic indexing.

\subsection{Finite-Window AoI Lower Bound}
\label{subsec:finite_window_aoi_lb}
Consider an arbitrary feasible policy $\mu$. Let $\mathcal{E}_t$ denote the event that the update transmitted in slot $t$ is successfully delivered. Since the transmit power may depend on the current AoI, past transmission outcomes, and internal policy randomization, the success events $\{\mathcal{E}_t\}_{t\geq 0}$ need not be independent. We define the slot-wise marginal success probability as
\begin{equation*}
    m_t^\mu:=\mathbb{P}_\mu(\mathcal{E}_t)
    =\mathbb{E}_\mu[p_{r(t)}(P(t))].
\end{equation*}
For $N\in\mathbb{N}$, define the finite-window lower-bound function $\Phi_N:[0,1]^N\to\mathbb{R}$ as
\begin{equation}
    \Phi_N(u_1,\ldots,u_N)
    :=\sum_{j=0}^{N}
    \left[1-\sum_{i=1}^{j}u_i\right]^+,
    \label{eq:finite_window_function}
\end{equation}
where the inner sum is zero when $j=0$.

\begin{lemma}
\label{lem:finite_window_aoi_lb}
For every feasible policy $\mu$, $N\geq 1$, and $t\geq N$, we have
\begin{equation*}
    \mathbb{E}_\mu[A(t)]
    \geq \Phi_N(m_{t-1}^\mu,\ldots,m_{t-N}^\mu).
\end{equation*}
Moreover, $\Phi_N$ is continuous, jointly convex, and coordinatewise nonincreasing on $[0,1]^N$.
\end{lemma}

The detailed proof is provided in Appendix~\ref{app:finite_window_aoi_lb}.
The key observation underlying Lemma~\ref{lem:finite_window_aoi_lb} is that a large AoI results from the absence of successful updates over preceding transmission opportunities. By lower-bounding the probability of such an event using only the marginal success probabilities, the lemma captures the temporal placement of update opportunities without requiring independence among success events. The convexity and monotonicity of $\Phi_N$ allow us to extend this finite-window bound to a phase-aware lower bound on the long-term average AoI.


\subsection{Temporal-Phase-Aware Lower Bound}
\label{subsec:temporal_phase_aware_lb}
Consider a candidate vector of marginal success probabilities across the $L$ temporal phases $\boldsymbol{\eta}=(\eta_0,\ldots,\eta_{L-1})\in[0,1]^L$. For a slot whose current temporal phase is $r$, define the cumulative success-probability mass over the preceding $j$ slots as
\begin{equation*}
    S_r(j;\boldsymbol{\eta}):=\sum_{i=1}^{j}\eta_{r\ominus i},
\end{equation*}
with $S_r(0;\boldsymbol{\eta}):=0$. We define the phase-$r$ lower-bound function and its average across the temporal phases, respectively, as
\begin{align*}
    g_r(\boldsymbol{\eta}) := \sum_{j=0}^{\infty}
    [1-S_r(j;\boldsymbol{\eta})]^+, 
    \quad \mathcal{G}(\boldsymbol{\eta}) := \frac{1}{L}
    \sum_{r=0}^{L-1}g_r(\boldsymbol{\eta}).
\end{align*}

To interpret these quantities, fix a current temporal phase $r$ and consider progressively larger backward windows under a periodic marginal success profile $\boldsymbol{\eta}$. The quantity $S_r(j;\boldsymbol{\eta})$ sums the marginal success probabilities in the $j$ transmission opportunities immediately preceding phase $r$. By the same union-bound argument as in Lemma~\ref{lem:finite_window_aoi_lb}, $[1-S_r(j;\boldsymbol{\eta})]^+$ lower-bounds the probability that none of those opportunities produces a successful update. Thus, $g_r(\boldsymbol{\eta})$ sums such lower bounds over increasing window lengths, mirroring the tail-sum representation of the expected AoI in temporal phase $r$. The function $\mathcal{G}(\boldsymbol{\eta})$ then averages this phase-dependent quantity over one complete period.

If $\sum_{r=0}^{L-1}\eta_r>0$, then
\begin{equation*}
    S_r(j+L;\boldsymbol{\eta})
    =S_r(j;\boldsymbol{\eta})+\sum_{q=0}^{L-1}\eta_q.
\end{equation*}
Hence, as the backward window is extended by complete periods, its accumulated success-probability mass continually increases. Consequently, $[1-S_r(j;\boldsymbol{\eta})]^+=0$ for all sufficiently large $j$, and $g_r(\boldsymbol{\eta})$ contains only finitely many positive terms. For $\boldsymbol{\eta}=\boldsymbol{0}$, we have $\mathcal{G}(\boldsymbol{0})=+\infty$.
The function $\mathcal{G}$ is coordinatewise nonincreasing and retains the cyclic ordering of success opportunities. Unlike a throughput-based quantity, it accounts for how successful update opportunities are distributed across the temporal phases, thereby capturing temporal gaps and predictable blackouts.

It remains to characterize the phase-wise success profiles compatible with the power constraints. A policy may vary or randomize its transmit power across visits to the same phase. Since $p_r(P)$ is not necessarily concave in $P$, let $\widehat p_r$ denote its concave envelope over $[0,P_{\max}]$. Specifically,
\begin{equation}
\begin{aligned}
    \widehat p_r(\overline P)
    := \sup_{\substack{
        \lambda\in[0,1],\ P_1,P_2\in[0,P_{\max}]\\
        \lambda P_1+(1-\lambda)P_2=\overline P}}
    \big\{\lambda p_r(P_1)+(1-\lambda)p_r(P_2)\big\}.
\end{aligned}
\label{eq:concave_envelope}
\end{equation}
Thus, $\widehat p_r(\overline P)$ represents the maximum average success probability achievable in phase $r$ by randomizing transmit power with mean $\overline P$. Since $p_r$ is continuous on the compact interval $[0,P_{\max}]$, the supremum in \eqref{eq:concave_envelope} is attained.

We now minimize the phase-aware lower-bound function over feasible phase-wise mean powers. Let $\overline{\boldsymbol P}=(\overline P_0,\ldots,\overline P_{L-1})$ denote the vector of mean transmit powers across the $L$ temporal phases.

\noindent\textbf{(P2) Temporal-Phase-Aware Lower-Bound Minimization:}
\begin{align*}
    \bar A_{\mathrm{PLB}}
    :=\min_{\overline{\boldsymbol P}}\quad
    &\mathcal{G}\left(
        \widehat p_0(\overline P_0),\ldots,
        \widehat p_{L-1}(\overline P_{L-1})
    \right)\\
    \text{s.t.}\quad
    &\frac{1}{L}\sum_{r=0}^{L-1}\overline P_r
    \leq P_{\mathrm{avg}},\\
    &0\leq\overline P_r\leq P_{\max},
    \quad r=0,\ldots,L-1.
\end{align*}
Problem \textnormal{(P2)} is a finite-dimensional relaxation of \textnormal{(P1)}. The following theorem establishes that its optimal value lower-bounds the average AoI achievable under any feasible power-control policy, including those that adapt their decisions to the current AoI and past transmission outcomes.

\begin{theorem}
\label{theorem:phase_aware_lower_bound}
The optimal values of \textnormal{(P1)} and \textnormal{(P2)} satisfy
\begin{equation*}
    \bar A^\star\geq\bar A_{\mathrm{PLB}}.
\end{equation*}
Moreover, \textnormal{(P2)} is a convex optimization problem and its minimum is attained.
\end{theorem}

The detailed proof is provided in Appendix~\ref{app:phase_aware_lower_bound}.
Theorem~\ref{theorem:phase_aware_lower_bound} provides a policy-independent lower bound through an optimization problem involving only $L$ phase-wise mean-power variables. In particular, evaluating the bound does not require constructing the joint distribution of the AoI and transmit power or solving the underlying age- and phase-aware control problem.

\subsection{Relation to the Throughput-Based Lower Bound}
\label{subsec:relation_throughput_bound}
To compare the proposed phase-aware lower bound with a conventional throughput-based bound, consider the following update-throughput maximization problem.

\noindent\textbf{(P3) Throughput Maximization:}
\begin{align*}
    \eta_{\max}:=\max_{\overline{\boldsymbol P}}\quad
    &\frac{1}{L}\sum_{r=0}^{L-1}
    \widehat p_r(\overline P_r)\\
    \text{s.t.}\quad
    &\frac{1}{L}\sum_{r=0}^{L-1}\overline P_r
    \leq P_{\mathrm{avg}},\\
    &0\leq\overline P_r\leq P_{\max},
    \quad r=0,\ldots,L-1.
\end{align*}
Problem \textnormal{(P3)} maximizes the long-term average rate of successful updates without accounting for their temporal placement. Since each $\widehat p_r$ is concave, \textnormal{(P3)} is an $L$-variable convex optimization problem. Evaluating its objective requires $O(L)$ operations, assuming that each $\widehat p_r$ can be evaluated in constant time.

\begin{corollary}
\label{cor:phase_lb_dominates_rate_lb}
The phase-aware lower bound satisfies
\begin{equation*}
    \bar A_{\mathrm{PLB}}
    \geq \frac{1}{2}\left(\frac{1}{\eta_{\max}}+1\right),
\end{equation*}
and is therefore no weaker than the corresponding throughput-based lower bound. When $\eta_{\max}=0$, both bounds are interpreted as $+\infty$.
\end{corollary}

The detailed proof is provided in Appendix~\ref{app:phase_lb_dominates_rate_lb}.

Corollary~\ref{cor:phase_lb_dominates_rate_lb} establishes that retaining the temporal ordering of marginal success probabilities yields a lower bound that is at least as tight as one based solely on the maximum update throughput. The distinction is particularly important when successful updates are concentrated within favorable channel phases, leaving long intervals with limited update opportunities. In the following subsection, we show that this temporal concentration can make throughput-maximizing policies substantially suboptimal for time-average AoI minimization.

\subsection{Limitations of Throughput Maximization}
\label{subsec:rate_max_limitation}
Problem \textnormal{(P3)} has a direct interpretation in terms of average peak AoI. Let $T_k$ denote the slot in which the $k$th successful update is delivered, and let $\eta$ denote the long-term update throughput along a sample path. Under the one-slot packet model, the $k$th peak AoI equals the inter-delivery time, i.e., $A_k^{\mathrm{peak}}=T_k-T_{k-1}$. Hence, whenever the corresponding limits exist and $\eta>0$, we have
\begin{align*}
    \bar A^{\mathrm{peak}}
    =\lim_{K\to\infty}\frac{1}{K}
    \sum_{k=1}^{K}(T_k-T_{k-1})
    =\lim_{K\to\infty}\frac{T_K}{K}
    =\frac{1}{\eta}.
\end{align*}
Thus, maximizing long-term update throughput is equivalent to minimizing average peak AoI under this sample-path criterion, but not, in general, time-average AoI. While average peak AoI depends only on the long-term update rate, time-average AoI also depends on the temporal spacing of successful updates.

The following theorem demonstrates that the performance gap between throughput maximization and time-average AoI minimization can grow arbitrarily large as the channel-cycle length increases.

\begin{theorem}
\label{theorem:p3_bad_aoi}
Consider Rayleigh fading with $p_r(P)=e^{-\kappa_r/P}$ for $P>0$ and $p_r(0)=0$. Suppose that $L$ is even and the phases form consecutive favorable and unfavorable blocks of equal length, with $\kappa_r=\kappa_g$ and $\kappa_r=\kappa_b$, respectively, where $0<\kappa_g<\kappa_b\leq P_{\max}$ and $0<P_{\mathrm{avg}}<\kappa_g/2$. Every feasible policy achieving the maximum long-term expected update throughput $\eta_{\max}$ of \textnormal{(P3)} is $\Omega(L)$-suboptimal for time-average AoI. In particular,
\begin{equation*}
    \frac{\bar A_{\mathrm{P3}}}{\bar A^\star}
    =\Omega(L),
\end{equation*}
where $\bar A_{\mathrm{P3}}$ denotes the time-average AoI under any such policy and $\kappa_g$, $\kappa_b$, $P_{\mathrm{avg}}$, and $P_{\max}$ are fixed as $L$ increases.
\end{theorem}

The detailed proof is provided in Appendix~\ref{app:p3_bad_aoi}.
Theorem~\ref{theorem:p3_bad_aoi} shows that throughput maximization can \textit{concentrate updates in favorable phases and create long blackouts}. In particular, under a sufficiently restrictive power budget, throughput maximization allocates power exclusively to the favorable phases in the long-term average sense, leaving the unfavorable phases with asymptotically negligible update opportunities. In contrast, an AoI-aware policy may allocate power to unfavorable phases, despite their lower transmission efficiency, to avoid prolonged periods without successful updates. Consequently, exploiting predictable channel variation for freshness-aware power control requires accounting not only for the instantaneous transmission efficiency but also for the temporal distribution of successful updates.

%% file: Input4_MDP.tex
\section{Age- and Phase-Aware Power Control}
\label{sec:mdp}
Unlike the throughput-maximization problem \textnormal{(P3)}, an AoI-optimal policy may adapt its transmit power to both the temporal phase and the current AoI. We thus formulate \textnormal{(P1)} as a constrained Markov decision process (CMDP).

\subsection{Constrained MDP Formulation}
\label{subsec:cmdp_formulation}
Using the temporal phase $r(t)$ and the phase-dependent success probability $p_r(P)$, we formulate the CMDP through the following elements.

\noindent\textbf{State.}
At the beginning of each slot, the system state is $S(t)=(r(t),A(t))$, where $r(t)\in\{0,\ldots,L-1\}$ is the serving-link phase and $A(t)\in\{1,2,\ldots\}$ is the AoI. Thus, the state space is
\begin{equation*}
    \mathcal{S}=\{0,\ldots,L-1\}\times\{1,2,\ldots\}.
\end{equation*}

\noindent\textbf{Action.}
At state $S(t)=(r,a)$, the sensor selects a transmit power $P(t)\in[0,P_{\max}]$, yielding a packet success probability $p_r(P(t))$. The action space is $\mathcal{A}=[0,P_{\max}]$.

\noindent\textbf{State transition.}
Let $r^+=(r+1)\bmod L$ denote the next temporal phase, and define the state-action event $\mathcal{C}_t(r,a,P):=\{S(t)=(r,a),\,P(t)=P\}$. The state transition probabilities are given by
\begin{align*}
    \mathbb{P}\{S(t+1)=(r^+,1)\mid\mathcal{C}_t(r,a,P)\}
    &=p_r(P),\\
    \mathbb{P}\{S(t+1)=(r^+,a+1)\mid\mathcal{C}_t(r,a,P)\}
    &=1-p_r(P).
\end{align*}
All other state transition probabilities are zero.

\noindent\textbf{One-slot costs.}
The AoI and transmit-power costs at state $(r,a)$ under action $P$ are $c_A(r,a,P)=a$ and $c_P(r,a,P)=P$, respectively.

\noindent\textbf{Policy.}
A general non-anticipative policy $\mu\in\mathcal{M}$ may select its transmit power based on the available system history and internal randomization. A stationary randomized policy assigns to each state $(r,a)$ a probability distribution $\mu(\cdot\mid r,a)$ over $[0,P_{\max}]$. A stationary deterministic policy is the special case in which the transmit power is determined by a mapping $\pi:\mathcal{S}\to[0,P_{\max}]$, i.e., $P(t)=\pi(r(t),A(t))$.

The state, action, transition, and cost structure yields the following CMDP formulation of \textnormal{(P1)}.

\noindent\textbf{(P1-CMDP) Age- and Phase-Aware CMDP:}
\begin{align*}
    \bar A^\star=\inf_{\mu\in\mathcal{M}}\quad
    &\bar A_\mu\\
    \text{s.t.}\quad
    &\bar P_\mu\leq P_{\mathrm{avg}},\\
    &P(t)\in[0,P_{\max}]
    \quad \text{a.s. for all }t\geq 0.
\end{align*}
Although \textnormal{(P1-CMDP)} is formulated over general non-anticipative policies, we show below that an optimal policy can be selected from the class of stationary randomized policies.

\subsection{Lagrangian Relaxation and State-Wise Power Decision}
\label{subsec:lagrangian_relaxation}
Since the AoI state is unbounded, the existence of a feasible policy with finite average AoI is not automatic. Throughout this section, we consider nondegenerate instances in which $P_{\mathrm{avg}}>0$ and there exists at least one temporal phase $r_0$ and a power level $P_0\in(0,P_{\max}]$ such that $p_{r_0}(P_0)>0$. Under these conditions, a strictly feasible policy with finite average AoI can always be constructed.

\begin{theorem}
\label{thm:cmdp_stationary_policy}
Problem \textnormal{(P1-CMDP)} admits an optimal stationary randomized policy. Moreover, its occupation-measure formulation has zero duality gap, and an optimal Lagrange multiplier exists.
\end{theorem}

The detailed proof is provided in Appendix~\ref{app:cmdp_stationary_policy}.

Theorem~\ref{thm:cmdp_stationary_policy} justifies restricting the search for an optimal policy to stationary randomized policies. To characterize the structure of an optimal policy, introduce a Lagrange multiplier $\lambda\geq 0$ associated with the average-power constraint and define the one-slot Lagrangian cost as $c_\lambda(r,a,P):=a+\lambda P$. For a fixed $\lambda$, the resulting unconstrained MDP is
\begin{equation}
    g_\lambda:=\inf_{\mu\in\mathcal{M}}
    \limsup_{T\to\infty}\frac{1}{T}
    \mathbb{E}_\mu\left[
        \sum_{t=0}^{T-1}(A(t)+\lambda P(t))
    \right].
    \label{eq:lagrangian_mdp}
\end{equation}

Although the AoI state space is unbounded, the nondegeneracy conditions ensure that the fixed-$\lambda$ MDP admits a finite optimal average cost and satisfies the regularity conditions required for the average-cost optimality equation. In particular, a stationary policy that transmits with power $P_0$ whenever phase $r_0$ occurs and remains silent otherwise provides a reference policy with finite expected hitting times and accumulated costs. Using this policy, we establish the boundedness of the discounted relative value functions and derive the average-cost optimality equation through the vanishing-discount approach~\cite{feinberg2012average,feinberg2022optimality}. The detailed argument is provided in Appendix~\ref{app:average_cost_bellman}.

Consequently, for each $\lambda\geq 0$, there exists a differential value function $V_r^\lambda(a)$ satisfying the Bellman optimality equation
\begin{align}
    g_\lambda+V_r^\lambda(a)
    =\min_{0\leq P\leq P_{\max}}\Big\{
        &a+\lambda P+p_r(P)V_{r^+}^\lambda(1)\nonumber\\
        &+(1-p_r(P))V_{r^+}^\lambda(a+1)
    \Big\}.
    \label{eq:bellman_lagrangian}
\end{align}

Define the differential value of a successful update as
\begin{equation*}
    \Delta_{r^+}^\lambda(a)
    :=V_{r^+}^\lambda(a+1)-V_{r^+}^\lambda(1).
\end{equation*}
This quantity measures the reduction in future cost achieved by a successful update that resets the next-slot AoI to one, relative to a failed update that increases the AoI to $a+1$. Using this definition, the Bellman optimality equation can be rewritten as
\begin{align*}
    g_\lambda+V_r^\lambda(a)
    &=a+V_{r^+}^\lambda(a+1)\\
    &\quad+\min_{0\leq P\leq P_{\max}}
    \left\{\lambda P-\Delta_{r^+}^\lambda(a)p_r(P)\right\}.
\end{align*}
Therefore, a deterministic Lagrangian-optimal action at state $(r,a)$ satisfies
\begin{equation}
    P_\lambda^\star(r,a)\in
    \argmax_{0\leq P\leq P_{\max}}
    \left\{\Delta_{r^+}^\lambda(a)p_r(P)-\lambda P\right\}.
    \label{eq:statewise_power_optimization}
\end{equation}

Equation~\eqref{eq:statewise_power_optimization} reveals the fundamental tradeoff underlying age- and phase-aware power control. The term $\Delta_{r^+}^\lambda(a)p_r(P)$ represents the expected reduction in future cost obtained by transmitting with power $P$, whereas $\lambda P$ represents its associated power cost. The value of a transmission therefore depends jointly on the current AoI, the instantaneous link reliability, and the future evolution of the serving-link profile. The case $\lambda=0$ follows directly from \eqref{eq:statewise_power_optimization}; hence, we focus on $\lambda>0$ in the structural results below.

\subsection{Age-Threshold Transmission Structure}
\label{subsec:structural_policy}
We first establish a monotonicity property of the differential value function in the AoI state, which plays a central role in characterizing the structure of the optimal power-control policy.

\begin{lemma}
\label{lemma:value_monotonicity}
For every fixed $\lambda\geq 0$ and phase $r$, the differential value function $V_r^\lambda(a)$ can be selected such that
\begin{equation*}
    V_r^\lambda(a')-V_r^\lambda(a)
    \geq a'-a,
    \quad a'\geq a\geq 1.
\end{equation*}
Consequently, $\Delta_r^\lambda(a+1)\geq\Delta_r^\lambda(a)+1$ and $\Delta_r^\lambda(a)\geq a$ for all $a\geq 1$.
\end{lemma}

The detailed proof is provided in Appendix~\ref{app:average_cost_bellman}.
Lemma~\ref{lemma:value_monotonicity} shows that the value of a successful update, $\Delta_{r^+}^\lambda(a)$, increases with the current AoI. To relate this freshness urgency to transmission efficiency, define the phase-dependent efficiency threshold as
\begin{equation*}
    \tau_r:=\min_{0<P\leq P_{\max}}\frac{P}{p_r(P)}
\end{equation*}
for a serviceable phase $r$, and set $\tau_r=+\infty$ otherwise. Under the Nakagami-$m$ reliability function, the minimum is attained since $P/p_r(P)$ is continuous for $P>0$ and diverges as $P\downarrow 0$. The quantity $\tau_r$ represents the minimum ratio of transmit power to success probability in phase $r$. A phase with a lower success probability at every positive power has no smaller $\tau_r$ and therefore requires a larger update value to justify transmission.

Together with the monotonicity established in Lemma~\ref{lemma:value_monotonicity}, this efficiency threshold yields the following age-threshold transmission structure.

\begin{lemma}
\label{lemma:general_transmission_structure}
Fix $\lambda>0$. Silence is optimal at state $(r,a)$ if $\Delta_{r^+}^\lambda(a)\leq\lambda\tau_r$, whereas every optimal action is positive if $\Delta_{r^+}^\lambda(a)>\lambda\tau_r$. For each serviceable phase $r$, define the age threshold
\begin{equation*}
    a_r^\lambda:=\min\left\{
        a\geq 1:\Delta_{r^+}^\lambda(a)>\lambda\tau_r
    \right\}.
\end{equation*}
Then, silence is optimal for $a<a_r^\lambda$, while every optimal action is positive for $a\geq a_r^\lambda$. Moreover, the age threshold is finite and satisfies
\begin{equation*}
    a_r^\lambda\leq\lfloor\lambda\tau_r\rfloor+1.
\end{equation*}
For an unavailable phase, silence is the unique optimal action for every AoI state.
\end{lemma}

The detailed proof is provided in Appendix~\ref{app:general_transmission_structure}.
Lemma~\ref{lemma:general_transmission_structure} characterizes when the sensor should remain silent and when it should transmit. The transmission decision balances the freshness value of a successful update against the minimum power cost per unit of success probability. As the AoI increases, the value of a successful update eventually exceeds the phase-dependent threshold, making transmission strictly preferable to silence.
Importantly, the age threshold $a_r^\lambda$ depends not only on the instantaneous transmission efficiency through $\tau_r$, but also on the future evolution of the serving-link profile through $\Delta_{r^+}^\lambda(a)$. Thus, two temporal phases with identical instantaneous link conditions may have different age thresholds because of their different future transmission opportunities.

\subsection{Power-Control Structure under Nakagami-$m$ Fading}
\label{subsec:nakagami_structure}
We next specialize the general transmission structure to the Nakagami-$m$ reliability model with integer $m$. Define
\begin{equation*}
    Q_m(x):=e^{-x}\sum_{i=0}^{m-1}\frac{x^i}{i!},
    \quad x\geq 0.
\end{equation*}
For a serviceable phase $r$, the packet success probability can then be expressed as $p_r(P)=Q_m(\kappa_r/P)$ for $P>0$. Let $P_{r,\mathrm{th}}:=\kappa_r/x_m^\star$, where $x_m^\star$ is the unique positive solution to
\begin{equation}
    \sum_{i=0}^{m-1}\frac{(x_m^\star)^i}{i!}
    =\frac{(x_m^\star)^m}{(m-1)!}.
    \label{eq:xm_threshold_equation}
\end{equation}
The power level $P_{r,\mathrm{th}}$ maximizes the success probability per unit of transmit power in the absence of the peak-power constraint.

Using this characterization, we obtain the following closed-form solution to the state-wise power-control problem in \eqref{eq:statewise_power_optimization}.

\begin{theorem}
\label{theorem:nakagami_power_rule}
Fix $\lambda>0$ and consider a serviceable phase $r$. The optimal power-control action depends on whether $P_{r,\mathrm{th}}$ satisfies the peak-power constraint.

\medskip
\noindent\textbf{Case A: $P_{r,\mathrm{th}}\leq P_{\max}$.}
The power level that maximizes successful-delivery efficiency is feasible, and
\begin{equation*}
    \tau_r=\frac{\kappa_r}{x_m^\star Q_m(x_m^\star)}.
\end{equation*}
For any state satisfying $\Delta_{r^+}^\lambda(a)>\lambda\tau_r$, define
\begin{equation*}
    \xi_\lambda(r,a):=
    \frac{1}{m+1}
    \left(
        \frac{\lambda(m-1)!\kappa_r}
        {\Delta_{r^+}^\lambda(a)}
    \right)^{\frac{1}{m+1}}
\end{equation*}
and
\begin{equation*}
    \widetilde P_\lambda(r,a):=
    -\frac{\kappa_r}
    {(m+1)W_0(-\xi_\lambda(r,a))},
\end{equation*}
where $W_0(\cdot)$ denotes the principal branch of the Lambert $W$ function. Then, one optimal action is
\begin{equation*}
    P_\lambda^\star(r,a)=
    \begin{cases}
        0,
        & \Delta_{r^+}^\lambda(a)\leq\lambda\tau_r,\\[0.4em]
        \min\{P_{\max},\widetilde P_\lambda(r,a)\},
        & \Delta_{r^+}^\lambda(a)>\lambda\tau_r.
    \end{cases}
\end{equation*}

\medskip
\noindent\textbf{Case B: $P_{r,\mathrm{th}}>P_{\max}$.}
The power level that maximizes successful-delivery efficiency is infeasible under the peak-power constraint, and
\begin{equation*}
    \tau_r=\frac{P_{\max}}{p_r(P_{\max})}.
\end{equation*}
Then, one optimal action is
\begin{equation*}
    P_\lambda^\star(r,a)=
    \begin{cases}
        0,
        & \Delta_{r^+}^\lambda(a)\leq\lambda\tau_r,\\[0.4em]
        P_{\max},
        & \Delta_{r^+}^\lambda(a)>\lambda\tau_r.
    \end{cases}
\end{equation*}
At $\Delta_{r^+}^\lambda(a)=\lambda\tau_r$, both silence and the feasible efficiency-maximizing power $\min\{P_{r,\mathrm{th}},P_{\max}\}$ are optimal.
\end{theorem}

The detailed proof is provided in Appendix~\ref{app:nakagami_power_rule}.
Theorem~\ref{theorem:nakagami_power_rule} provides a closed-form characterization of the optimal power decision once the differential value function and the Lagrange multiplier are available. When the efficiency-maximizing power is feasible, the optimal positive transmit power varies with the update value $\Delta_{r^+}^\lambda(a)$, subject to the peak-power constraint. Otherwise, the optimal policy follows an on-off structure, transmitting either at zero power or at the maximum feasible power.
For the special case of Rayleigh fading ($m=1$), \eqref{eq:xm_threshold_equation} gives $x_1^\star=1$, and hence $P_{r,\mathrm{th}}=\kappa_r$.

\subsection{Multiplier Selection and Policy Recovery}
\label{subsec:lambda_selection}
The structural results above characterize an optimal stationary deterministic policy for any fixed Lagrange multiplier $\lambda$. Let $g_\lambda$ denote the optimal average cost for the penalized criterion $a+\lambda P$. The dual function is defined as $d(\lambda):=g_\lambda-\lambda P_{\mathrm{avg}}$. By Theorem~\ref{thm:cmdp_stationary_policy}, we have
\begin{equation*}
    \bar A^\star=\max_{\lambda\geq 0}d(\lambda).
\end{equation*}

Let $\pi_\lambda$ be a stationary deterministic policy attaining the Bellman minimum for the fixed-$\lambda$ problem, and let $\bar P_{\pi_\lambda}$ denote its long-term average transmit power. The dual function $d(\lambda)$ is concave, and $\bar P_{\pi_\lambda}-P_{\mathrm{avg}}$ is a supergradient of $d$ at $\lambda$. Moreover, for any $\lambda_1<\lambda_2$, the optimality of $\pi_{\lambda_1}$ and $\pi_{\lambda_2}$ implies
\begin{equation*}
    \bar P_{\pi_{\lambda_2}}
    \leq\bar P_{\pi_{\lambda_1}}.
\end{equation*}
Thus, increasing the Lagrange multiplier cannot increase the average transmit power of the resulting optimal policy. This monotonicity enables a bisection search for a dual-optimal multiplier based on the induced average power.

Let $\lambda^\star$ denote a dual-optimal multiplier. If a deterministic policy optimal at $\lambda^\star$ satisfies the average-power constraint and the complementary slackness condition
\begin{equation*}
    \lambda^\star
    (\bar P_{\pi_{\lambda^\star}}-P_{\mathrm{avg}})=0,
\end{equation*}
then it is optimal for \textnormal{(P1-CMDP)}.
However, the average power induced by a deterministic policy need not vary continuously with $\lambda$. When $\lambda^\star>0$ and no deterministic Lagrangian-optimal policy attains the power budget exactly, an optimal constrained policy can be recovered by combining the invariant occupation measures of two deterministic policies optimal at $\lambda^\star$ whose average powers bracket $P_{\mathrm{avg}}$. The resulting occupation measure induces an optimal stationary randomized policy satisfying the average-power constraint with equality.
The detailed arguments for multiplier selection and policy recovery are provided in Appendix~\ref{app:multiplier_policy_recovery}.

In the numerical experiments, the multiplier search and policy recovery are implemented on a truncated CMDP, as described in Section~\ref{sec:numerical_results}. For an AoI truncation $A_{\max}$ and $N_P$ discretized power levels, the computational complexity is $O(I_\lambda I_{\mathrm{RVI}}LA_{\max}N_P)$, where $I_{\mathrm{RVI}}$ denotes the number of relative-value-iteration iterations per multiplier evaluation and $I_\lambda$ denotes the number of multiplier-search iterations.

%% file: Input4_P1_L.tex
\section{Periodic Open-Loop Power Control}
\label{sec:P1_L}
The CMDP policy in Section~\ref{sec:mdp} adapts transmit power to both the temporal phase and the current AoI but may be computationally costly. We thus consider a randomized periodic open-loop policy that exploits predictable channel variation without requiring observations of the current AoI.

Rather than optimizing one mean-power variable per phase, we parameterize the period-$L$ mean-power profile by $\boldsymbol{\theta}=(\theta_0,\ldots,\theta_{M-1})\in\Theta_M$, where $1\leq M\leq L$ and $\Theta_M\subseteq\mathbb{R}^M$ is a prescribed parameter space. In phase $r$, the mean transmit power is given by $\bar P_r=f_r(\boldsymbol{\theta})$, where $f_r:\Theta_M\to[0,P_{\max}]$ is a prescribed, possibly nonlinear mapping. Thus, the optimization is performed only over the $M$ design variables in $\boldsymbol{\theta}$. Let $\mathbf{f}(\boldsymbol{\theta}):=(f_0(\boldsymbol{\theta}),\ldots,f_{L-1}(\boldsymbol{\theta}))^{\mathsf T}$ denote the resulting length-$L$ mean-power profile.

The mappings $\{f_r\}_{r=0}^{L-1}$ determine how the $M$ design variables generate the mean-power profile. For example, a block-constant parameterization partitions the temporal phases into $M$ disjoint groups $\{\mathcal{B}_m\}_{m=0}^{M-1}$ and sets $f_r(\boldsymbol{\theta})=\theta_m$ for $r\in\mathcal{B}_m$. A basis-based parameterization uses $\mathbf{f}(\boldsymbol{\theta})=\Pi_{[0,P_{\max}]^L}(\Phi\boldsymbol{\theta})$, where $\Phi\in\mathbb{R}^{L\times M}$ is a prescribed basis matrix and $\Pi_{[0,P_{\max}]^L}$ denotes projection onto the feasible power interval in each coordinate. An interpolation-based parameterization specifies mean powers at $M$ anchor phases and interpolates the remaining values.

In each slot of phase $r$, the sensor independently draws its transmit power from a phase-dependent distribution with mean $\bar P_r$ attaining $\widehat p_r(\bar P_r)$. The power randomization is independent across slots and independent of the fading realizations. The existence of such a distribution follows from the concave-envelope representation in \eqref{eq:concave_envelope}. The choice $M=L$ with $f_r(\boldsymbol{\theta})=\theta_r$ recovers the full phase-wise mean-power profile when $\Theta_L=[0,P_{\max}]^L$, whereas $M<L$ imposes a prescribed lower-dimensional parameterization.

Given $\boldsymbol{\theta}$, define the phase-dependent success and failure probabilities, respectively, as
\begin{align*}
    \eta_r(\boldsymbol{\theta})
    :=\widehat p_r(f_r(\boldsymbol{\theta})),
    \qquad q_r(\boldsymbol{\theta})
    :=1-\eta_r(\boldsymbol{\theta}).
\end{align*}
Let $a_t:=\mathbb{E}[A(t)]$ denote the expected AoI at the beginning of slot $t$. By the AoI dynamics and the independence of the current power randomization from the current AoI, we obtain
\begin{align*}
    a_{t+1}
    =\mathbb{E}\left[
        1+(1-p_{r(t)}(P(t)))A(t)
    \right]
    =1+q_{r(t)}(\boldsymbol{\theta})a_t.
\end{align*}
Hence, the expected AoI follows a deterministic recursion driven by the period-$L$ failure profile $\{q_r(\boldsymbol{\theta})\}_{r=0}^{L-1}$. For a given mean-power profile, attaining the concave envelope in each phase maximizes the corresponding success probability and therefore minimizes the expected AoI within this class of independently randomized open-loop policies.

\subsection{Average AoI Characterization}
We first characterize the long-term average AoI induced by an arbitrary $M$-dimensional period-$L$ open-loop policy.

\begin{proposition}
\label{prop:aoi_param_periodic}
Consider a period-$L$ open-loop policy specified by $\boldsymbol{\theta}\in\Theta_M$. If $\prod_{r=0}^{L-1}q_r(\boldsymbol{\theta})<1$, then the expected AoI converges to a unique period-$L$ steady-state profile $\{\bar a_r(\boldsymbol{\theta})\}_{r=0}^{L-1}$, i.e.,
\begin{equation*}
    \lim_{n\to\infty}a_{nL+r}
    =\bar a_r(\boldsymbol{\theta}),
    \quad r=0,\ldots,L-1.
\end{equation*}
The steady-state value at phase $0$ is given by
\begin{equation}
    \bar a_0(\boldsymbol{\theta})
    = \left(\displaystyle 1-\prod_{i=0}^{L-1}
        q_i(\boldsymbol{\theta})\right)^{-1}
        \sum_{j=0}^{L-1}
        \prod_{i=j+1}^{L-1}q_i(\boldsymbol{\theta}),
    \label{eq:param_periodic_a0}
\end{equation}
where an empty product is interpreted as one. The remaining values satisfy
\begin{equation*}
    \bar a_{r+1}(\boldsymbol{\theta})
    =1+q_r(\boldsymbol{\theta})
    \bar a_r(\boldsymbol{\theta}),
\end{equation*}
for $r=0,\ldots,L-1$, with $\bar a_L(\boldsymbol{\theta})=\bar a_0(\boldsymbol{\theta})$. The long-term average expected AoI is
\begin{equation}
    \bar A_{L,M}(\boldsymbol{\theta})
    =\frac{1}{L}\sum_{r=0}^{L-1}
    \bar a_r(\boldsymbol{\theta}).
    \label{eq:param_periodic_average_aoi}
\end{equation}
\end{proposition}

The detailed proof is provided in Appendix~\ref{app:aoi_param_periodic}.
The condition $\prod_{r=0}^{L-1}q_r(\boldsymbol{\theta})<1$ is equivalent to having a positive success probability in at least one temporal phase per period. Otherwise, every transmission fails almost surely, and the average AoI diverges. Proposition~\ref{prop:aoi_param_periodic} allows us to evaluate the long-term average AoI using only the phase-dependent failure probabilities, without explicitly computing the steady-state distribution of the AoI.

Using this characterization, we formulate average-AoI minimization over the $M$-dimensional parameterized period-$L$ open-loop policy class as follows.

\noindent\textbf{(P1-LM) $M$-Dimensional Periodic AoI Minimization:}
\begin{align*}
    \bar A_{L,M}^{\star}
    =\inf_{\boldsymbol{\theta}\in\Theta_M}\quad
    &\bar A_{L,M}(\boldsymbol{\theta})\\
    \text{s.t.}\quad
    &\mathbf{1}^{\mathsf T}\mathbf{f}(\boldsymbol{\theta})
    \leq LP_{\mathrm{avg}},\\
    &\mathbf{0}\preceq\mathbf{f}(\boldsymbol{\theta})
    \preceq P_{\max}\mathbf{1},\\
    &\prod_{r=0}^{L-1}q_r(\boldsymbol{\theta})<1.
\end{align*}
Here, $\preceq$ denotes componentwise inequality.

Problem \textnormal{(P1-LM)} minimizes the average AoI over an $M$-dimensional family of periodic open-loop policies. Given the phase-wise mean-power profile and the corresponding failure probabilities, the objective can be evaluated in $O(L)$ operations using \eqref{eq:param_periodic_a0} and the steady-state AoI recursion. If the parameterization and the phase-wise concave envelopes can also be evaluated in $O(L)$ operations, the total objective-evaluation complexity is $O(I_{\mathrm{opt}}(M)L)$, where $I_{\mathrm{opt}}(M)$ is the number of objective evaluations required by the $M$-dimensional optimization. The overall computational cost additionally depends on the optimization method and the chosen parameterization.

\subsection{Optimality Guarantee}
\label{subsec:open_loop_guarantee}
For $M=L$ with $f_r(\boldsymbol{\theta})=\theta_r$, \textnormal{(P1-LM)} reduces to the full phase-wise randomized periodic problem, denoted by \textnormal{(P1-LL)}, with optimal value $\bar A_{L,L}^\star$. Since $\bar A_{\mathrm{PLB}}\leq\bar A^\star$, any feasible open-loop policy with finite average AoI $\bar A_{\mathrm{OL}}$ satisfies
\begin{equation*}
    \frac{\bar A_{\mathrm{OL}}}{\bar A^\star}
    \leq
    \frac{\bar A_{\mathrm{OL}}}{\bar A_{\mathrm{PLB}}}.
\end{equation*}
Thus, the phase-aware lower bound provides a computable certificate of the optimality gap for any feasible open-loop policy, including those obtained using lower-dimensional parameterizations.

We next establish an explicit worst-case guarantee for the full phase-wise randomized periodic policy class. Define the set of serviceable phases as $\mathcal{R}_{\mathrm{ser}}:=\{r:p_r(P_{\max})>0\}$ and let $f_{\mathrm{s}}:=|\mathcal{R}_{\mathrm{ser}}|/L$ denote the fraction of serviceable phases. For $f_{\mathrm{s}}>0$ and $P_{\mathrm{avg}}>0$, define the power-slack factor as
\begin{equation*}
    \sigma:=\min\left\{
        1,\frac{P_{\mathrm{avg}}}{f_{\mathrm{s}}P_{\max}}
    \right\}.
\end{equation*}
Also, define the full-power and $\sigma$-thinned success probabilities, respectively, as
\begin{align*}
    \eta_r^{\max}:=p_r(P_{\max}),
    \quad \eta_r^\sigma:=\sigma\eta_r^{\max},
    \quad r=0,\ldots,L-1.
\end{align*}
The success profile $\boldsymbol{\eta}^{\max}$ corresponds to transmitting at maximum power in every serviceable phase, without imposing the average-power constraint. The success profile $\boldsymbol{\eta}^\sigma$ is induced by independently transmitting with power $P_{\max}$ with probability $\sigma$ in each serviceable phase and remaining silent otherwise. The latter policy is feasible since its average transmit power satisfies $f_{\mathrm{s}}\sigma P_{\max}\leq P_{\mathrm{avg}}$.

\begin{theorem}
\label{theorem:power_slack_ratio}
Suppose that $f_{\mathrm{s}}>0$ and $P_{\mathrm{avg}}>0$. The optimal value of \textnormal{(P1-LL)} satisfies
\begin{equation*}
    \frac{\bar A_{L,L}^\star}{\bar A^\star}
    \leq\frac{2-\sigma}{\sigma}.
\end{equation*}
\end{theorem}

The detailed proof is provided in Appendix~\ref{app:power_slack_ratio}.
Theorem~\ref{theorem:power_slack_ratio} shows that the approximation loss of the full-dimensional randomized periodic policy is controlled by the power-slack factor $\sigma$. For a fixed serving-link profile and peak-power constraint, increasing $P_{\mathrm{avg}}$ increases $\sigma$ and improves the worst-case approximation guarantee. In particular, if $P_{\mathrm{avg}}\geq f_{\mathrm{s}}P_{\max}$, then $\sigma=1$ and \textnormal{(P1-LL)} attains the globally optimal average AoI of \textnormal{(P1)}. If $P_{\mathrm{avg}}\geq f_{\mathrm{s}}P_{\max}/2$, then $\sigma\geq 1/2$, and its average AoI is within a factor of three of the optimum.

Thus, the approximation guarantee approaches one in the power-rich regime, where observing the current AoI becomes unnecessary for attaining optimal performance. As the power budget becomes more restrictive, the worst-case guarantee becomes weaker, reflecting the potential benefit of adapting power to the current AoI.

For $M<L$, \textnormal{(P1-LM)} may incur an additional approximation loss due to the prescribed lower-dimensional parameterization. Although this loss depends on the mappings $\{f_r\}_{r=0}^{L-1}$ and is not covered by Theorem~\ref{theorem:power_slack_ratio}, the phase-aware lower bound remains applicable for evaluating the performance of any feasible parameterized policy.

%% file: Input5_Virtual_Queue.tex
\section{$K$-Step Predictive Power Control}
\label{sec:predictive_vq}
In this section, we develop a receding-horizon $K$-step predictive power-control policy, denoted by $\mathrm{VQ}(K)$, that exploits the predictable evolution of future channel phases. Let $K\in\{1,\ldots,L\}$ denote the prediction-horizon length, where $K=1$ corresponds to a one-step policy and $K=L$ spans one complete channel period.

To enforce the average-power constraint online, we introduce a virtual queue that evolves according to
\begin{equation*}
    Z(t+1)=[Z(t)+P(t)-P_{\mathrm{avg}}]^+,
\end{equation*}
with $Z(0)=0$. The virtual queue accumulates power-budget excesses and acts as an adaptive power price. Define the quadratic Lyapunov function $\mathcal{L}(Z(t)):=Z(t)^2/2$ and let $c_P:=\max\{P_{\max}-P_{\mathrm{avg}},P_{\mathrm{avg}}\}$. The virtual-queue dynamics imply
\begin{align*}
    \mathcal{L}(Z(t+1))-\mathcal{L}(Z(t))
    \leq Z(t)(P(t)-P_{\mathrm{avg}})
    +\frac{c_P^2}{2}.
\end{align*}
Thus, the action-dependent component of the drift is $Z(t)P(t)$, motivating the use of the current virtual queue as a power price in the finite-horizon AoI optimization.

Recall the feasible benchmark policy from Section~\ref{subsec:open_loop_guarantee}, which induces the phase-wise success profile $\boldsymbol{\eta}^\sigma$. For forward cyclic indexing, define $r\oplus i:=(r+i)\bmod L$, and let $q_r^\sigma:=1-\eta_r^\sigma$. Let $w_r$ denote the expected number of slots, including the current slot, until the next successful update when the current phase is $r$ under the benchmark policy. A one-step decomposition gives
\begin{equation*}
    w_r=1+q_r^\sigma w_{r\oplus 1},
    \quad r=0,\ldots,L-1.
\end{equation*}
Since at least one component of $\boldsymbol{\eta}^\sigma$ is positive, these equations admit a unique finite positive solution. The coefficients $\{w_r\}_{r=0}^{L-1}$ can be computed offline and used to characterize the residual freshness cost beyond the prediction horizon.

\subsection{Policy Design}
At each slot with state $(r(t),A(t),Z(t))=(r,a,z)$, the controller computes a $K$-step lookahead policy using the current virtual-queue value $z$. It executes only the current power-control action and resolves the finite-horizon problem in the next slot after updating the AoI and virtual queue.

Let $A_0=a$ denote the initial AoI within the prediction horizon. For a control parameter $V>0$, consider the finite-horizon optimization problem
\begin{equation*}
    \inf_{\{\pi_i\}_{i=0}^{K-1}}
    \mathbb{E}\left[
        \sum_{i=0}^{K-1}
        \left(A_i+\frac{z}{V}P_i\right)
        +w_{r\oplus K}A_K
        \,\middle|\, A_0=a
    \right],
\end{equation*}
where $P_i=\pi_i(A_i)\in[0,P_{\max}]$ denotes the power decision at prediction stage $i$. The temporal phase at stage $i$ is $r\oplus i$, and the power price $z/V$ is held fixed throughout the prediction horizon. The parameter $V$ controls the relative importance of predicted AoI and virtual-queue pressure, while the terminal term accounts for the residual freshness cost beyond the prediction horizon under the feasible benchmark policy.

For fixed $(r,z)$, define the terminal value as $J_K(a):=w_{r\oplus K}a$. For $i=K-1,\ldots,0$, the finite-horizon value function satisfies the backward recursion
\begin{align}
    J_i(a)=a+\min_{0\leq P\leq P_{\max}}\Big\{
        &\frac{z}{V}P
        +p_{r\oplus i}(P)J_{i+1}(1)
        \label{eq:predictive_backward}\\
        &+(1-p_{r\oplus i}(P))
        J_{i+1}(a+1)
    \Big\}. \nonumber
\end{align}
Define the stage-dependent update value as $\Delta_{i+1}(a):=J_{i+1}(a+1)-J_{i+1}(1)$. Removing terms independent of $P$, an optimal stage-$i$ power decision satisfies
\begin{equation}
    P_i^\star(a)\in
    \argmax_{0\leq P\leq P_{\max}}
    \left\{
        V\Delta_{i+1}(a)p_{r\oplus i}(P)-zP
    \right\}.
    \label{eq:predictive_power_rule}
\end{equation}
At slot $t$, the controller executes only the first-stage action $P(t)=P_0^\star(A(t))$. After observing the transmission outcome, it updates $A(t+1)$ and $Z(t+1)$ and solves the $K$-step recursion again using the updated system state. This receding-horizon implementation incorporates both predictable future channel variation and real-time freshness and power-budget information.

Under Nakagami-$m$ fading with integer $m$, the stage-wise power decision in \eqref{eq:predictive_power_rule} has the same scalar structure as the Lagrangian power decision in \eqref{eq:statewise_power_optimization}. Hence, for $z>0$, Theorem~\ref{theorem:nakagami_power_rule} applies with phase $r\oplus i$, power-price parameter $\lambda=z/V$, and update value $\Delta_{i+1}(a)$. When $z=0$, an optimal action maximizes the instantaneous success probability.

Starting from AoI $a$, the set of reachable AoI states at prediction stage $i$ is contained in $\{1,\ldots,i\}\cup\{a+i\}$ and therefore contains at most $i+1$ elements. Consequently, the backward recursion evaluates $O(K^2)$ reachable state--stage pairs. Its per-slot computational complexity is $O(K^2N_P)$ with an $N_P$-point power grid, or $O(K^2)$ using the closed-form Nakagami-$m$ power rule when each scalar function evaluation is treated as a constant-cost operation.

\subsection{Performance Guarantee}
The following theorem establishes average-power feasibility and an explicit AoI performance guarantee for the proposed receding-horizon predictive policy.

\begin{theorem}
\label{thm:slot_predictive_dpp}
Suppose that $f_{\mathrm{s}}>0$ and $P_{\mathrm{avg}}>0$. For every $K\in\{1,\ldots,L\}$ and $V>0$, the $\mathrm{VQ}(K)$ policy satisfies the average-power constraint $\bar P_{\mathrm{VQ}(K)}\leq P_{\mathrm{avg}}$. Moreover, its average AoI satisfies
\begin{equation}
    \bar A_{\mathrm{VQ}(K)}
    \leq\bar A_L(\boldsymbol{\eta}^{\sigma})
    +\frac{(K+L/2-1)c_P^2}{V}.
    \label{eq:intermediate_slot_dpp_bound}
\end{equation}
Consequently, for any $\epsilon>0$, choosing
\begin{equation*}
    V=\frac{(3L/2-1)c_P^2}
    {\epsilon\bar A_{\mathrm{PLB}}}
\end{equation*}
ensures that
\begin{equation*}
    \frac{\bar A_{\mathrm{VQ}(K)}}{\bar A^\star}
    \leq\frac{2-\sigma}{\sigma}+\epsilon
\end{equation*}
simultaneously for all $K\in\{1,\ldots,L\}$.
\end{theorem}

The detailed proof is provided in Appendix~\ref{app:slot_predictive_dpp}.
Theorem~\ref{thm:slot_predictive_dpp} establishes that the proposed predictive policy satisfies the average-power constraint while achieving an explicit performance guarantee relative to the globally optimal age- and phase-aware policy. The approximation factor consists of the power-slack-dependent term $(2-\sigma)/\sigma$ and an additional term that can be made arbitrarily small by increasing $V$.

Although \eqref{eq:intermediate_slot_dpp_bound} explicitly depends on the prediction-horizon length $K$, this dependence arises from bounding the effect of changes in the virtual-queue price between consecutive receding-horizon optimizations. It does not characterize the potential performance improvement obtained from incorporating more future channel phases. The impact of the prediction-horizon length on the actual AoI performance is evaluated numerically in Section~\ref{sec:numerical_results}.

%% file: Input6_Simulation.tex
\section{Numerical Results} \label{sec:numerical_results}

We evaluate both the structural properties of the optimal power-control policy and the average-AoI performance of the proposed policies. Unless otherwise stated, we use a periodic channel profile with $L=10$ phases, where the channel difficulty is generated as $\kappa_r=\kappa_{\min} +\frac{\kappa_{\max}-\kappa_{\min}}{2} (1-\cos\frac{2\pi r}{L})$ for $r=0,\ldots,L-1$, with $\kappa_{\min}=1$, $\kappa_{\max}=10$, and $P_{\max}=5$. The success probability is $p_r(P)=\exp(-\kappa_r/P)$ for $P>0$ and $p_r(0)=0$.
For the CMDP benchmark, we truncate the state space to $\{0,\ldots,L-1\}\times\{1,\ldots,150\}$ with failures at $A_{\max}=150$ remaining there; larger truncations yield negligible changes. We solve the resulting finite-state penalized MDP by relative value iteration over discretized powers and search the multiplier, randomizing between bracketing stationary policies when needed.

\begin{figure}[t]
    \centering
    \includegraphics[width=\linewidth]{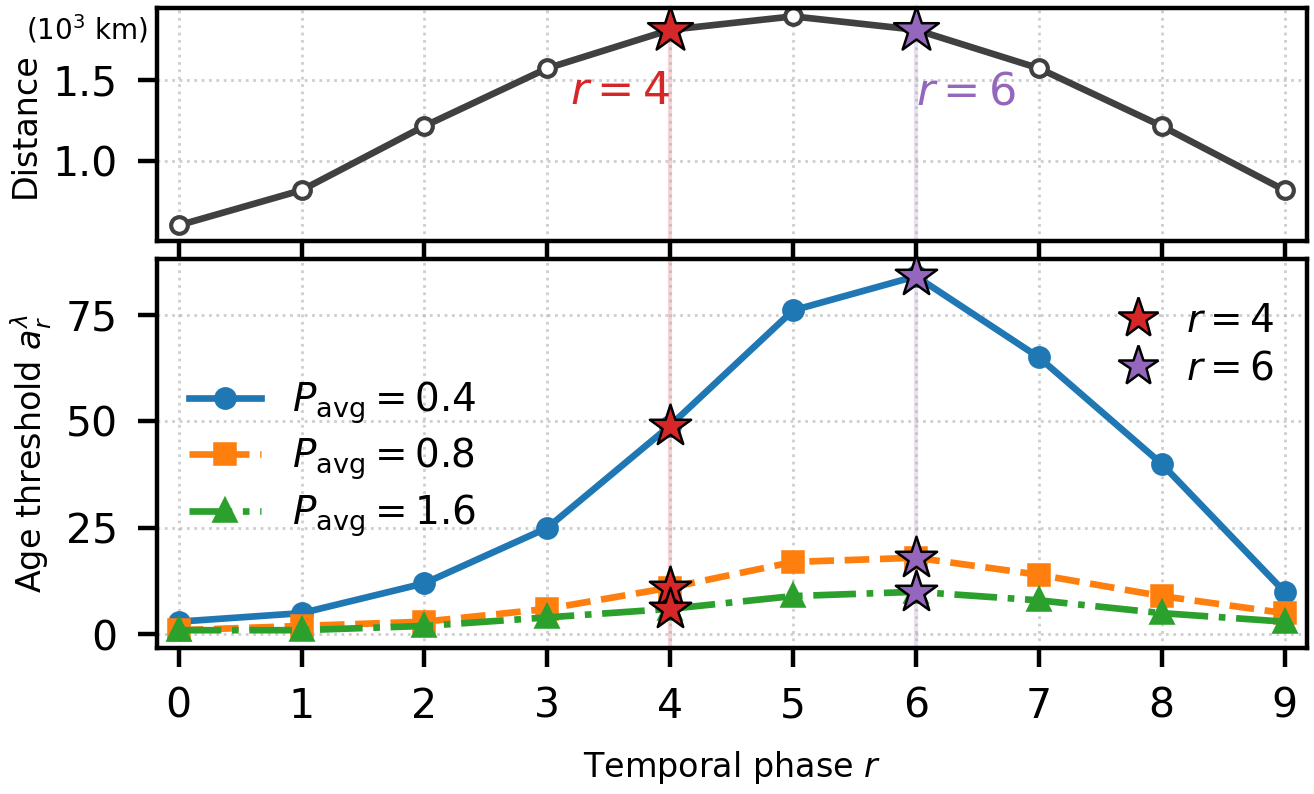}
    \caption{Serving-distance profile and phase-dependent age thresholds under different average-power budgets.
    \vspace{-3mm}
    }
    \label{fig:thr_structure}
\end{figure}

\begin{figure}[t]
    \centering
    \begin{subfigure}[t]{\linewidth}
        \centering
        \includegraphics[width=\linewidth]{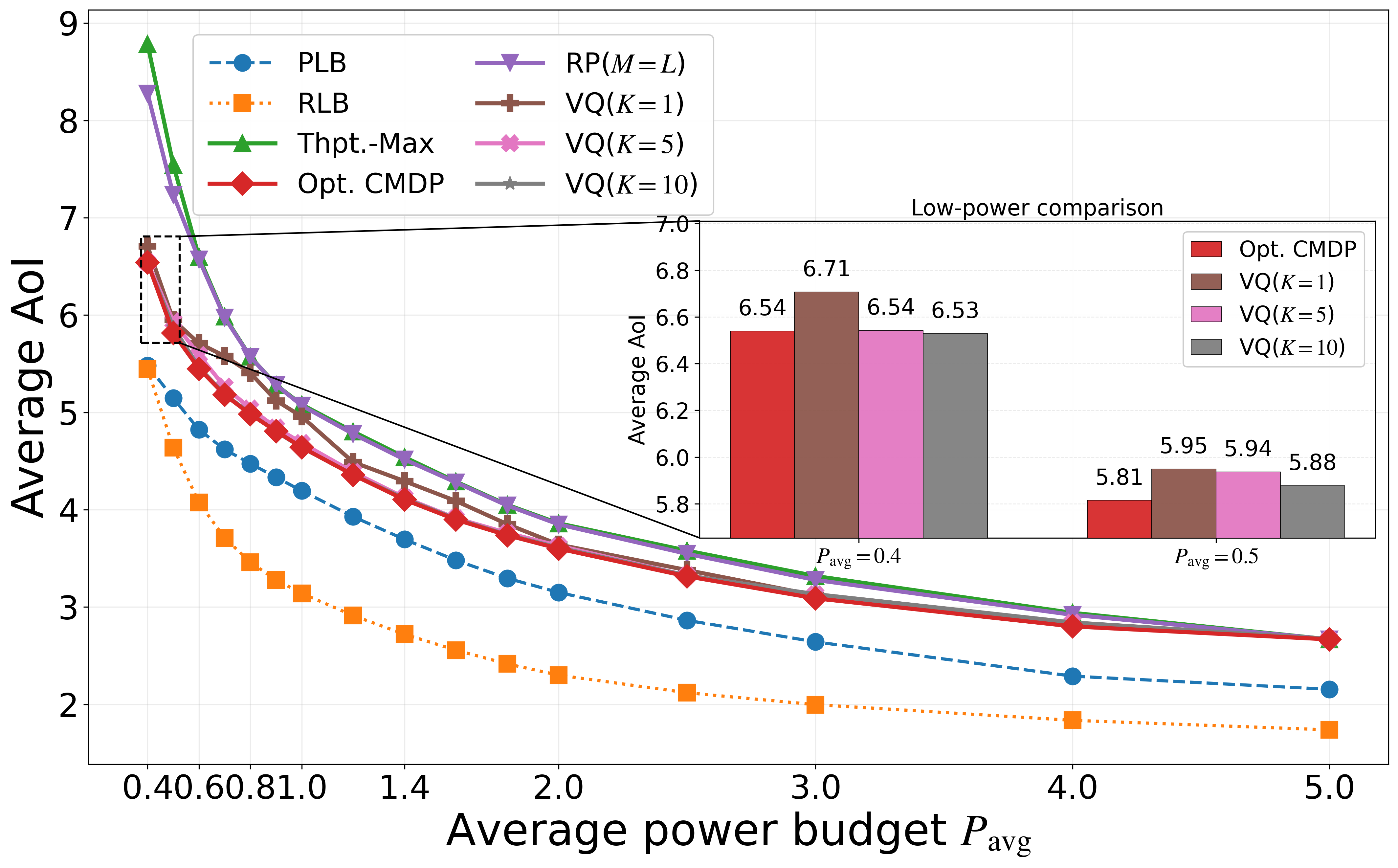}
        \caption{AoI versus average power budget for $L=10$.}
        \label{fig:aoi_vs_power}
    \end{subfigure}
    \hfill
    \begin{subfigure}[t]{\linewidth}
        \centering
        \includegraphics[width=\linewidth]{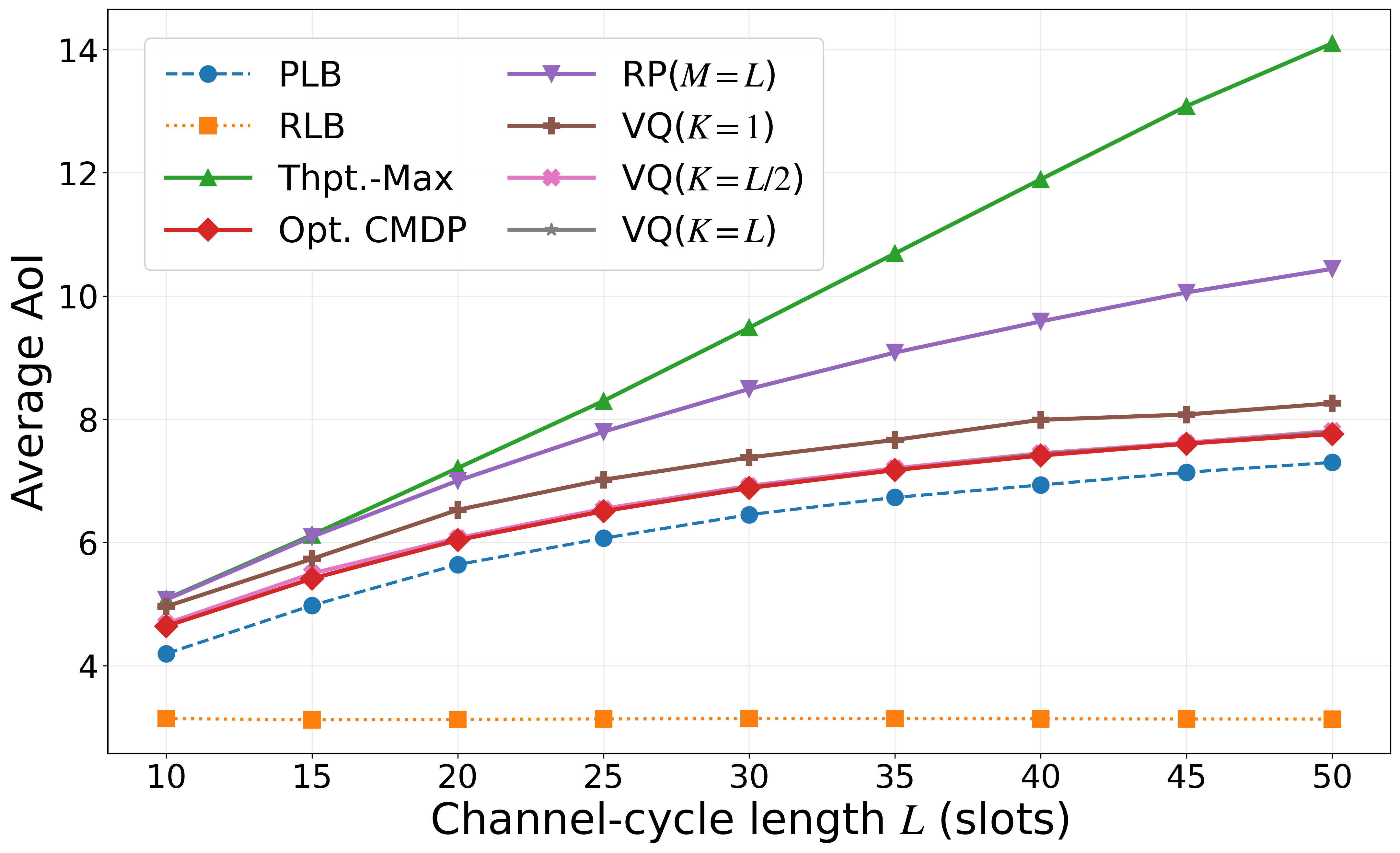}
        \caption{AoI versus the channel-cycle length $L$ for $P_{\text{avg}}=1$.}
        \label{fig:aoi_vs_L}
    \end{subfigure}
    \caption{AoI performance under varying system parameters.
    \vspace{-3mm}
    }
    \label{fig:aoi_results}
\end{figure}

\noindent{\bf Phase-dependent threshold structure.} 
For each average-power budget, we plot the thresholds
$a_r^\lambda$ of the deterministic fixed-$\lambda$ policy
selected by the multiplier search. For Fig.~\ref{fig:thr_structure}, we map the channel-difficulty
profile to a nominal distance profile using
$d_r=600(\kappa_r/\kappa_{\min})^{1/2}$ km.
Fig.~\ref{fig:thr_structure} illustrates the phase-dependent threshold structure in Theorem~\ref{theorem:nakagami_power_rule}. As $P_{\mathrm{avg}}$ increases, the threshold curves shift downward, meaning that the sensor begins transmitting at a smaller AoI.  The red and purple stars highlight phases $r=4$ and $r=6$, which have the same instantaneous serving distance. Nevertheless, $a_4^\lambda<a_6^\lambda$: the controller transmits earlier at $r=4$ before the channel further deteriorates, whereas it can wait longer at $r=6$ since more favorable phases are approaching. Thus, the age threshold depends on both the current link condition and its predictable future evolution.

\noindent{\bf Average-AoI performance.}
We next compare the proposed policies under variations in the average-power budget and the channel-cycle length.
Fig.~\ref{fig:aoi_results}(\subref{fig:aoi_vs_power}) shows that the average AoI decreases with $P_{\mathrm{avg}}$ for all policies. The proposed $\mathrm{VQ}(K)$ policies closely track the CMDP benchmark, with $K>1$ outperforming $K=1$ by exploiting multiple future channel phases in the current decision. In contrast, the randomized periodic policy $\mathrm{RP}(M=L)$ and the throughput-maximizing policy exhibit larger gaps under tight power budgets because they do not adapt to AoI. The differences among the policies diminish as $P_{\mathrm{avg}}$ approaches $P_{\max}$, where transmitting with $P_{\max}$ in every slot becomes feasible. 
Fig.~\ref{fig:aoi_results}(\subref{fig:aoi_vs_L}) shows the effect of the channel-cycle length under $P_{\mathrm{avg}}=1$. As $L$ increases, the proposed phase-aware lower bound remains tighter than the throughput-based lower bound. Meanwhile, the throughput-maximizing policy becomes increasingly suboptimal because it ignores the temporal spacing of successful updates.

\begin{figure}
    \centering
    \includegraphics[width=\linewidth]{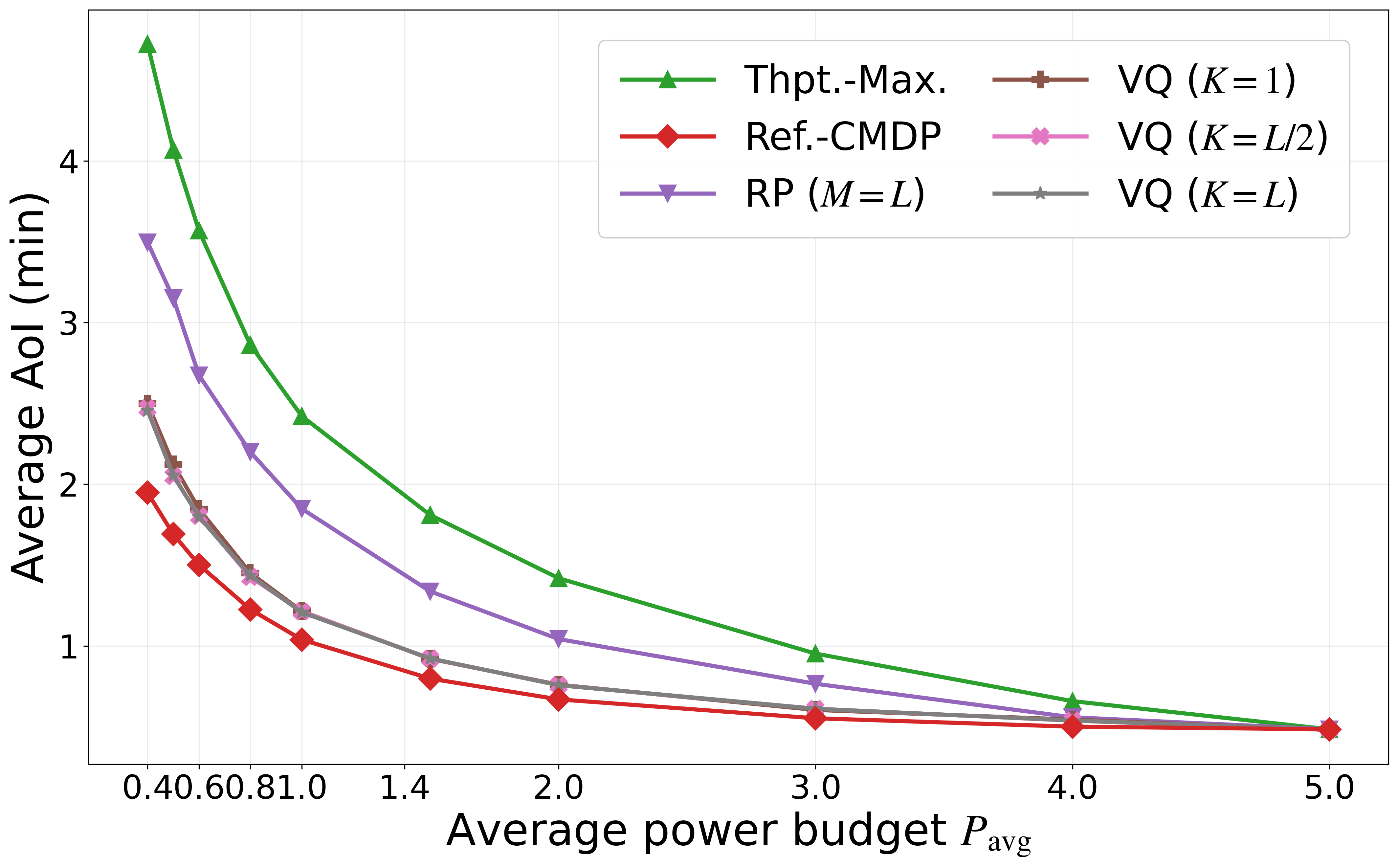}
    \caption{Average AoI on the Walker-Star trace.
    \vspace{-3mm}
    }
    \label{fig:walker-star}
\end{figure}

\noindent{\bf Robustness to Walker-Star geometry variations.}
We consider a Walker-Star constellation with $T/P/F=66/6/1$, where $T$, $P$, and $F$ denote the total number of satellites, the number of orbital planes, and the relative phasing parameter, respectively. The constellation has altitude $780$ km, inclination $86.4^\circ$, and a $10^\circ$ elevation mask, with $10$s control slots. We construct a nominal period-$L$ reference profile with Earth rotation disabled and design all policies solely from this profile. The fixed policies are then evaluated without re-optimization on an Earth-rotating trace with identical constellation parameters, with each observed serving-link geometry mapped to the corresponding phase of the nominal reference profile.
Fig.~\ref{fig:walker-star} demonstrates that the proposed $\mathrm{VQ}(K)$ policies remain effective under pass-to-pass geometry variations. They achieve performance close to Ref.-CMDP and lower AoI than $\mathrm{RP}(M=L)$ and the throughput-maximizing policy.

%% file: Input7_Conclusion.tex
\section{Conclusion} \label{sec:conclusion}

In this paper, we studied freshness-aware power control for LEO-IoT uplinks with predictable time-varying channels. We formulated average-AoI minimization under average and peak power constraints, derived a phase-aware lower bound, and characterized the age- and phase-dependent structure of the CMDP-optimal policy. We also developed lower-complexity alternatives, including randomized periodic power control and the virtual-queue-based predictive policy. Numerical results show that exploiting both the current AoI and predictable channel evolution substantially improves freshness over throughput-oriented and phase-only policies while closely approaching the CMDP benchmark. These results highlight the value of anticipating satellite-induced channel variation in freshness-critical LEO-IoT systems.

%% file: Input9_Appendix.tex
\appendices

\section{Proof of Lemma~\ref{lem:finite_window_aoi_lb}}
\label{app:finite_window_aoi_lb}
Fix an arbitrary feasible policy $\mu$, an integer $N\geq 1$, and a slot $t\geq N$. Recall that the AoI resets to one following a successful update and increases by one otherwise. For any $k\in\{1,\ldots,N+1\}$, if no successful update occurs during slots $t-k+1,\ldots,t-1$, then the AoI at the beginning of slot $t$ is at least $k$. Consequently,
\begin{equation*}
    \bigcap_{i=1}^{k-1}\mathcal{E}_{t-i}^{c}
    \subseteq \{A(t)\geq k\},
\end{equation*}
where $\mathcal{E}_{t-i}^{c}$ denotes the complement of $\mathcal{E}_{t-i}$. For $k=1$, the intersection is interpreted as the entire sample space, since $A(t)\geq 1$.

Taking probabilities on both sides and applying De Morgan's law, we obtain
\begin{align*}
    \mathbb{P}_\mu\{A(t)\geq k\}
    &\geq \mathbb{P}_\mu
    \left(\bigcap_{i=1}^{k-1}\mathcal{E}_{t-i}^{c}\right)
    =1-\mathbb{P}_\mu
    \left(\bigcup_{i=1}^{k-1}\mathcal{E}_{t-i}\right)\\
    &\geq 1-\sum_{i=1}^{k-1}
    \mathbb{P}_\mu(\mathcal{E}_{t-i})
    =1-\sum_{i=1}^{k-1}m_{t-i}^\mu,
\end{align*}
where the second inequality follows from the union bound. Importantly, this inequality holds regardless of the dependence structure among the success events. Since probabilities are nonnegative, it follows that
\begin{equation}
    \mathbb{P}_\mu\{A(t)\geq k\}
    \geq
    \left[1-\sum_{i=1}^{k-1}m_{t-i}^\mu\right]^+.
    \label{eq:app_aoi_tail_bound}
\end{equation}

Since $A(t)$ is a positive integer-valued random variable, its expectation admits the tail-sum representation
\begin{equation*}
    \mathbb{E}_\mu[A(t)]
    =\sum_{k=1}^{\infty}\mathbb{P}_\mu\{A(t)\geq k\}.
\end{equation*}
Restricting the summation to its first $N+1$ terms and applying \eqref{eq:app_aoi_tail_bound} yields
\begin{align*}
    \mathbb{E}_\mu[A(t)]
    &\geq \sum_{k=1}^{N+1}
    \mathbb{P}_\mu\{A(t)\geq k\}
    \geq \sum_{k=1}^{N+1}
    \left[1-\sum_{i=1}^{k-1}m_{t-i}^\mu\right]^+\\
    &=\sum_{j=0}^{N}
    \left[1-\sum_{i=1}^{j}m_{t-i}^\mu\right]^+
    =\Phi_N(m_{t-1}^\mu,\ldots,m_{t-N}^\mu),
\end{align*}
where the third step follows by setting $j=k-1$, and the last equality follows from \eqref{eq:finite_window_function}. This establishes the finite-window lower bound.

It remains to establish the continuity, joint convexity, and coordinatewise monotonicity of $\Phi_N$. For each $j\in\{0,\ldots,N\}$, define
\begin{equation*}
    \phi_j(\boldsymbol{u})
    :=\max\left\{0,1-\sum_{i=1}^{j}u_i\right\},
\end{equation*}
where $\boldsymbol{u}=(u_1,\ldots,u_N)$. Since $\phi_j$ is the pointwise maximum of two affine functions, it is continuous and jointly convex in $\boldsymbol{u}$. Therefore, their finite sum
\begin{equation*}
    \Phi_N(\boldsymbol{u})
    =\sum_{j=0}^{N}\phi_j(\boldsymbol{u})
\end{equation*}
is also continuous and jointly convex.

Finally, consider any two vectors $\boldsymbol{u},\boldsymbol{v}\in[0,1]^N$ satisfying $\boldsymbol{u}\preceq\boldsymbol{v}$, where $\preceq$ denotes componentwise inequality. For every $j\in\{0,\ldots,N\}$, we have
\begin{equation*}
    1-\sum_{i=1}^{j}u_i
    \geq 1-\sum_{i=1}^{j}v_i.
\end{equation*}
Since the positive-part operator is nondecreasing, it follows that $\phi_j(\boldsymbol{u})\geq\phi_j(\boldsymbol{v})$. Summing over $j$ gives $\Phi_N(\boldsymbol{u})\geq\Phi_N(\boldsymbol{v})$, establishing that $\Phi_N$ is coordinatewise nonincreasing. This completes the proof. \hfill$\square$

\section{Proof of Theorem~\ref{theorem:phase_aware_lower_bound}}
\label{app:phase_aware_lower_bound}
Consider an arbitrary feasible policy $\mu\in\mathcal{M}$. We first establish that $\bar A_\mu\geq\bar A_{\mathrm{PLB}}$. If $\bar A_\mu=+\infty$, the inequality holds immediately. Hence, throughout the following argument, we assume that $\bar A_\mu<+\infty$.

\subsection{Phase-Wise Averaging}

For each temporal phase $r\in\{0,\ldots,L-1\}$ and time horizon $T\geq L$, define the set of slots belonging to phase $r$ and its cardinality as
\begin{equation*}
    \mathcal{T}_r(T):=\{0\leq t<T:r(t)=r\},
    \quad N_r(T):=|\mathcal{T}_r(T)|.
\end{equation*}
Since $r(t)=t\bmod L$, the number of occurrences of each temporal phase differs from $T/L$ by at most one. Consequently,
\begin{equation*}
    \lim_{T\to\infty}\frac{N_r(T)}{T}=\frac{1}{L},
    \quad r=0,\ldots,L-1.
\end{equation*}

Recall that $m_t^\mu=\mathbb{E}_\mu[p_{r(t)}(P(t))]$ denotes the marginal success probability in slot $t$. Define the empirical phase-wise averages of the marginal success probabilities and expected transmit powers, respectively, as
\begin{align*}
    m_r^{(T)}
    &:=\frac{1}{N_r(T)}
    \sum_{t\in\mathcal{T}_r(T)}m_t^\mu,\\[0.3em]
    P_r^{(T)}
    &:=\frac{1}{N_r(T)}
    \sum_{t\in\mathcal{T}_r(T)}
    \mathbb{E}_\mu[P(t)].
\end{align*}
By construction, $m_r^{(T)}\in[0,1]$ and $P_r^{(T)}\in[0,P_{\max}]$ for all $r$ and $T\geq L$.

By the definition of $\bar A_\mu$ as a limit superior, there exists a subsequence $\{T_k\}_{k\geq 1}$ with $T_k\to\infty$ such that
\begin{equation*}
    \lim_{k\to\infty}
    \frac{1}{T_k}\sum_{t=0}^{T_k-1}
    \mathbb{E}_\mu[A(t)]
    =\bar A_\mu.
\end{equation*}
Since the vectors of empirical phase-wise averages belong to the compact set $[0,1]^L\times[0,P_{\max}]^L$, we can extract a further subsequence, still denoted by $\{T_k\}_{k\geq 1}$, along which
\begin{equation*}
    m_r^{(T_k)}\to\bar m_r^\mu,
    \qquad
    P_r^{(T_k)}\to\bar P_r^\mu,
\end{equation*}
simultaneously for all $r=0,\ldots,L-1$. Let $\bar{\boldsymbol m}^{\,\mu}=(\bar m_0^\mu,\ldots,\bar m_{L-1}^\mu)$ and $\bar{\boldsymbol P}^{\,\mu}=(\bar P_0^\mu,\ldots,\bar P_{L-1}^\mu)$ denote the resulting limiting vectors.

\subsection{From the Finite-Window Bound to the Phase-Aware Bound}

Fix an arbitrary integer $N\geq 1$. For each phase $r$, define the restricted set of phase-$r$ slots as
\begin{equation*}
    \mathcal{T}_{r,N}(T)
    :=\{t\in\mathcal{T}_r(T):t\geq N\},
\end{equation*}
and let $N_{r,N}(T):=|\mathcal{T}_{r,N}(T)|$. Since restricting the summation to slots $t\geq N$ removes at most $N$ slots, we have
\begin{equation*}
    \lim_{T\to\infty}\frac{N_{r,N}(T)}{T}
    =\frac{1}{L}.
\end{equation*}

Applying Lemma~\ref{lem:finite_window_aoi_lb} to every slot $t\geq N$ and using the nonnegativity of the AoI, we obtain
\begin{align*}
    &\frac{1}{T}\sum_{t=0}^{T-1}\mathbb{E}_\mu[A(t)]
    \geq
    \frac{1}{T}\sum_{t=N}^{T-1}
    \Phi_N(m_{t-1}^\mu,\ldots,m_{t-N}^\mu)\\
    &=
    \sum_{r=0}^{L-1}\frac{N_{r,N}(T)}{T}
    \frac{1}{N_{r,N}(T)}
    \sum_{t\in\mathcal{T}_{r,N}(T)}
    \Phi_N(m_{t-1}^\mu,\ldots,m_{t-N}^\mu),
\end{align*}
where the equality follows by grouping the slots according to their temporal phases, and we take $T$ sufficiently large that all $N_{r,N}(T)$ are positive.

Since $\Phi_N$ is jointly convex by Lemma~\ref{lem:finite_window_aoi_lb}, Jensen's inequality yields
\begin{align}
    &\frac{1}{T}\sum_{t=0}^{T-1}\mathbb{E}_\mu[A(t)]
    \geq
    \sum_{r=0}^{L-1}\frac{N_{r,N}(T)}{T}
    \Phi_N\left(
        \widetilde m_{r,1}^{(T,N)},\ldots,
        \widetilde m_{r,N}^{(T,N)}
    \right),
    \label{eq:app_phase_jensen_bound}
\end{align}
where, for each $i\in\{1,\ldots,N\}$,
\begin{equation*}
    \widetilde m_{r,i}^{(T,N)}
    :=\frac{1}{N_{r,N}(T)}
    \sum_{t\in\mathcal{T}_{r,N}(T)}m_{t-i}^\mu.
\end{equation*}

We next relate $\widetilde m_{r,i}^{(T,N)}$ to the empirical marginal success probability in phase $r\ominus i$. For every $t\in\mathcal{T}_{r,N}(T)$, the periodic phase evolution implies that $r(t-i)=r\ominus i$. Moreover,
\begin{align*}
    \{t-i:t\in\mathcal{T}_{r,N}(T)\}
    =\{s\in\mathcal{T}_{r\ominus i}(T):N-i\leq s<T-i\}.
\end{align*}
Thus, the shifted index set is obtained from $\mathcal{T}_{r\ominus i}(T)$ by removing only boundary slots. For fixed $N$ and $i$, the number of removed slots is bounded independently of $T$. Since $0\leq m_t^\mu\leq 1$ and both $N_{r,N}(T)$ and $N_{r\ominus i}(T)$ grow proportionally to $T$, the difference between the corresponding empirical averages vanishes as $T\to\infty$. In particular,
\begin{equation*}
    \lim_{T\to\infty}
    \left|
        \widetilde m_{r,i}^{(T,N)}
        -m_{r\ominus i}^{(T)}
    \right|=0.
\end{equation*}
It follows that, along the selected subsequence,
\begin{equation*}
    \lim_{k\to\infty}
    \widetilde m_{r,i}^{(T_k,N)}
    =\bar m_{r\ominus i}^\mu.
\end{equation*}

Taking $T=T_k$ in \eqref{eq:app_phase_jensen_bound} and letting $k\to\infty$, continuity of $\Phi_N$ gives
\begin{align*}
    \bar A_\mu
    &\geq\frac{1}{L}\sum_{r=0}^{L-1}
    \Phi_N(
        \bar m_{r\ominus 1}^\mu,\ldots,
        \bar m_{r\ominus N}^\mu
    )\\
    &=\frac{1}{L}\sum_{r=0}^{L-1}
    \sum_{j=0}^{N}
    \left[
        1-\sum_{i=1}^{j}\bar m_{r\ominus i}^\mu
    \right]^+.
\end{align*}
This inequality holds for every $N\geq 1$. Since all summands are nonnegative, the right-hand side is nondecreasing in $N$. Letting $N\to\infty$ yields
\begin{align}
    \bar A_\mu
    &\geq\frac{1}{L}\sum_{r=0}^{L-1}
    \sum_{j=0}^{\infty}
    \left[
        1-\sum_{i=1}^{j}\bar m_{r\ominus i}^\mu
    \right]^+
    =\mathcal{G}(\bar{\boldsymbol m}^{\,\mu}).
    \label{eq:app_phase_profile_lb}
\end{align}
This establishes a lower bound on the long-term average AoI in terms of the limiting phase-wise marginal success profile, without requiring the policy to be stationary or the success events to be independent.

\subsection{Incorporating the Power Constraints}

We now characterize the limiting marginal success profile using the concave envelopes of the phase-dependent packet-success functions.

Recall that $\widehat p_r$ is the least concave majorant of $p_r$ on $[0,P_{\max}]$. Its representation in \eqref{eq:concave_envelope} follows from the upper boundary of the convex hull of the graph of $p_r$: for any prescribed mean power, a point on this boundary can be represented by a convex combination of at most two points on the graph. Since $p_r$ is continuous and its domain is compact, this convex hull is compact. Consequently, $\widehat p_r$ is upper semicontinuous on $[0,P_{\max}]$. Together with concavity, this also implies continuity on the closed interval.

Since $p_r(P)\leq\widehat p_r(P)$ for every $P\in[0,P_{\max}]$, we have
\begin{align*}
    m_r^{(T)}
    &=\frac{1}{N_r(T)}
    \sum_{t\in\mathcal{T}_r(T)}
    \mathbb{E}_\mu[p_r(P(t))]\\
    &\leq\frac{1}{N_r(T)}
    \sum_{t\in\mathcal{T}_r(T)}
    \mathbb{E}_\mu[\widehat p_r(P(t))]\\
    &\leq\frac{1}{N_r(T)}
    \sum_{t\in\mathcal{T}_r(T)}
    \widehat p_r(\mathbb{E}_\mu[P(t)])\\
    &\leq\widehat p_r\left(
        \frac{1}{N_r(T)}
        \sum_{t\in\mathcal{T}_r(T)}
        \mathbb{E}_\mu[P(t)]
    \right)\\
    &=\widehat p_r(P_r^{(T)}),
\end{align*}
where the second and third inequalities follow from the concavity of $\widehat p_r$ and Jensen's inequality.

Taking the limit along the selected subsequence and using the continuity of $\widehat p_r$, we obtain
\begin{equation*}
    \bar m_r^\mu\leq\widehat p_r(\bar P_r^\mu),
    \quad r=0,\ldots,L-1.
\end{equation*}

Furthermore, since $\mu$ satisfies the long-term average-power constraint,
\begin{align*}
    P_{\mathrm{avg}}
    &\geq\limsup_{T\to\infty}
    \frac{1}{T}\sum_{t=0}^{T-1}
    \mathbb{E}_\mu[P(t)]\\
    &\geq\lim_{k\to\infty}
    \sum_{r=0}^{L-1}
    \frac{N_r(T_k)}{T_k}P_r^{(T_k)}
    =\frac{1}{L}\sum_{r=0}^{L-1}\bar P_r^\mu.
\end{align*}
The peak-power constraint also implies $0\leq\bar P_r^\mu\leq P_{\max}$ for all $r$. Therefore, $\bar{\boldsymbol P}^{\,\mu}$ is feasible for \textnormal{(P2)}.

Since $\mathcal{G}$ is coordinatewise nonincreasing, combining the componentwise inequalities $\bar m_r^\mu\leq\widehat p_r(\bar P_r^\mu)$ with \eqref{eq:app_phase_profile_lb} yields
\begin{align*}
    \bar A_\mu
    &\geq\mathcal{G}(\bar{\boldsymbol m}^{\,\mu})
    \geq\mathcal{G}\left(
        \widehat p_0(\bar P_0^\mu),\ldots,
        \widehat p_{L-1}(\bar P_{L-1}^\mu)
    \right)
    \geq\bar A_{\mathrm{PLB}},
\end{align*}
where the last inequality follows from the feasibility of $\bar{\boldsymbol P}^{\,\mu}$ for \textnormal{(P2)}.

Since the preceding inequality holds for every feasible policy $\mu$, taking the infimum over all feasible policies establishes $\bar A^\star\geq\bar A_{\mathrm{PLB}}$.

\subsection{Convexity and Existence of a Minimizer}

It remains to show that \textnormal{(P2)} is a convex optimization problem and that its minimum is attained. Let $\mathcal{P}$ denote its feasible set, i.e.,
\begin{equation*}
    \mathcal{P}:=
    \left\{
        \overline{\boldsymbol P}\in[0,P_{\max}]^L:
        \frac{1}{L}\sum_{r=0}^{L-1}\overline P_r
        \leq P_{\mathrm{avg}}
    \right\}.
\end{equation*}
For $P_{\mathrm{avg}}\geq 0$, this set is nonempty, compact, and convex.

For each phase $r$ and integer $j\geq 0$, define
\begin{equation*}
    h_{r,j}(\overline{\boldsymbol P})
    :=\left[
        1-\sum_{i=1}^{j}
        \widehat p_{r\ominus i}(\overline P_{r\ominus i})
    \right]^+.
\end{equation*}
Since each $\widehat p_r$ is concave and continuous, the function
\begin{equation*}
    1-\sum_{i=1}^{j}
    \widehat p_{r\ominus i}(\overline P_{r\ominus i})
\end{equation*}
is convex and continuous in $\overline{\boldsymbol P}$. Taking the pointwise maximum of this function and zero preserves convexity and continuity. Hence, $h_{r,j}$ is convex and continuous.

For an integer $N\geq 1$, define the finite partial-sum objective
\begin{equation*}
    F_N(\overline{\boldsymbol P})
    :=\frac{1}{L}\sum_{r=0}^{L-1}
    \sum_{j=0}^{N}h_{r,j}(\overline{\boldsymbol P}).
\end{equation*}
Each $F_N$ is convex and continuous, being a finite sum of convex and continuous functions. Moreover, since $h_{r,j}\geq 0$, the sequence $\{F_N\}_{N\geq 1}$ is pointwise nondecreasing.

The objective function of \textnormal{(P2)} can therefore be expressed as
\begin{align*}
    F(\overline{\boldsymbol P})
    &:=\mathcal{G}\left(
        \widehat p_0(\overline P_0),\ldots,
        \widehat p_{L-1}(\overline P_{L-1})
    \right)\\
    &=\lim_{N\to\infty}F_N(\overline{\boldsymbol P})
    =\sup_{N\geq 1}F_N(\overline{\boldsymbol P}).
\end{align*}
Since the pointwise supremum of convex and lower semicontinuous functions is convex and lower semicontinuous, $F$ possesses both properties.

If there exists at least one $\overline{\boldsymbol P}\in\mathcal{P}$ with $F(\overline{\boldsymbol P})<+\infty$, lower semicontinuity of $F$ and compactness of $\mathcal{P}$ ensure that the minimum is attained. Otherwise, $F(\overline{\boldsymbol P})=+\infty$ for every feasible power vector, and the optimal value is $+\infty$ in the extended-real sense.

Thus, \textnormal{(P2)} is a convex optimization problem whose minimum is attained. This completes the proof. \hfill$\square$

\section{Proof of Corollary~\ref{cor:phase_lb_dominates_rate_lb}}
\label{app:phase_lb_dominates_rate_lb}
Consider an arbitrary phase-wise marginal success profile $\boldsymbol{\eta}\in[0,1]^L$, and let $\bar\eta:=\frac{1}{L}\sum_{r=0}^{L-1}\eta_r$ denote its average success probability across the temporal phases. If $\bar\eta=0$, then $\boldsymbol{\eta}=\boldsymbol{0}$ and $\mathcal{G}(\boldsymbol{\eta})=+\infty$. Hence, we restrict attention to $\bar\eta>0$.

Recall that the phase-aware lower-bound function is given by
\begin{equation*}
    \mathcal{G}(\boldsymbol{\eta})
    =\frac{1}{L}\sum_{r=0}^{L-1}
    \sum_{j=0}^{\infty}
    \left[
        1-\sum_{i=1}^{j}\eta_{r\ominus i}
    \right]^+.
\end{equation*}
Since the summands are nonnegative, we may interchange the summations over $r$ and $j$. Applying Jensen's inequality to the convex function $x\mapsto[1-x]^+$ yields
\begin{align*}
    \mathcal{G}(\boldsymbol{\eta})
    &=\sum_{j=0}^{\infty}
    \frac{1}{L}\sum_{r=0}^{L-1}
    \left[
        1-\sum_{i=1}^{j}\eta_{r\ominus i}
    \right]^+\\
    &\geq\sum_{j=0}^{\infty}
    \left[
        1-\frac{1}{L}\sum_{r=0}^{L-1}
        \sum_{i=1}^{j}\eta_{r\ominus i}
    \right]^+.
\end{align*}

For any fixed integer $i\geq 1$, the mapping $r\mapsto r\ominus i$ is a permutation of the $L$ temporal phases. Consequently,
\begin{equation*}
    \sum_{r=0}^{L-1}\eta_{r\ominus i}
    =\sum_{r=0}^{L-1}\eta_r
    =L\bar\eta.
\end{equation*}
It follows that
\begin{align*}
    \frac{1}{L}\sum_{r=0}^{L-1}
    \sum_{i=1}^{j}\eta_{r\ominus i}
    &=\frac{1}{L}\sum_{i=1}^{j}
    \sum_{r=0}^{L-1}\eta_{r\ominus i}
    =j\bar\eta.
\end{align*}
Substituting this identity into the preceding inequality gives
\begin{equation}
    \mathcal{G}(\boldsymbol{\eta})
    \geq\sum_{j=0}^{\infty}[1-j\bar\eta]^+.
    \label{eq:app_rate_lb_jensen}
\end{equation}

We next evaluate the sum on the right-hand side. Let $n:=\lfloor 1/\bar\eta\rfloor$ and $\delta:=1/\bar\eta-n$, where $\delta\in[0,1)$. Since $1-j\bar\eta\leq 0$ for $j>n$, we have
\begin{align*}
    \sum_{j=0}^{\infty}[1-j\bar\eta]^+
    &=\sum_{j=0}^{n}(1-j\bar\eta)
    =(n+1)-\frac{\bar\eta n(n+1)}{2}\\
    &=\frac{1}{2}\left(\frac{1}{\bar\eta}+1\right)
    +\frac{\bar\eta}{2}\delta(1-\delta)
    \geq\frac{1}{2}\left(\frac{1}{\bar\eta}+1\right),
\end{align*}
where the last inequality follows from $\delta(1-\delta)\geq 0$.
Combining this result with \eqref{eq:app_rate_lb_jensen}, we obtain
\begin{equation*}
    \mathcal{G}(\boldsymbol{\eta})
    \geq\frac{1}{2}\left(\frac{1}{\bar\eta}+1\right).
\end{equation*}

Now consider any feasible mean-power vector $\overline{\boldsymbol P}$ for \textnormal{(P2)} and set $\eta_r=\widehat p_r(\overline P_r)$ for all $r=0,\ldots,L-1$. Since \textnormal{(P2)} and \textnormal{(P3)} have the same feasible set, the optimality of $\eta_{\max}$ for \textnormal{(P3)} implies
\begin{equation*}
    \bar\eta=\frac{1}{L}\sum_{r=0}^{L-1}
    \widehat p_r(\overline P_r)
    \leq\eta_{\max}.
\end{equation*}
When $\eta_{\max}>0$, the function $x\mapsto\frac{1}{2}(1/x+1)$ is decreasing on $(0,+\infty)$. Therefore,
\begin{align*}
    \mathcal{G}\left(
        \widehat p_0(\overline P_0),\ldots,
        \widehat p_{L-1}(\overline P_{L-1})
    \right)
    &\geq\frac{1}{2}\left(\frac{1}{\bar\eta}+1\right)\\
    &\geq\frac{1}{2}\left(\frac{1}{\eta_{\max}}+1\right),
\end{align*}
where the inequality also holds when $\bar\eta=0$ by interpreting the corresponding lower bound as $+\infty$.

Since the above inequality holds for every feasible mean-power vector, minimizing its left-hand side over the feasible set of \textnormal{(P2)} yields
\begin{equation*}
    \bar A_{\mathrm{PLB}}
    \geq\frac{1}{2}\left(\frac{1}{\eta_{\max}}+1\right).
\end{equation*}
Finally, if $\eta_{\max}=0$, every feasible mean-power vector induces a zero success profile, implying $\bar A_{\mathrm{PLB}}=+\infty$. Thus, the result also holds in this degenerate case. This completes the proof. \hfill$\square$

\section{Proof of Theorem~\ref{theorem:p3_bad_aoi}}
\label{app:p3_bad_aoi}
Let $B:=L/2$ denote the length of each of the favorable and unfavorable blocks. Without loss of generality, we index the phases such that $\mathcal{R}_g:=\{0,\ldots,B-1\}$ and $\mathcal{R}_b:=\{B,\ldots,L-1\}$ denote the sets of favorable and unfavorable phases, respectively. The phase-dependent link parameter is given by
\begin{equation*}
    \kappa_r=
    \begin{cases}
        \kappa_g, & r\in\mathcal{R}_g,\\
        \kappa_b, & r\in\mathcal{R}_b.
    \end{cases}
\end{equation*}

\subsection{Maximum Transmission Efficiency}

Under Rayleigh fading, the packet success probability in phase $r$ is $p_r(P)=e^{-\kappa_r/P}$ for $P>0$, with $p_r(0)=0$. To characterize the throughput-maximizing power allocation, consider the transmission efficiency, defined as the success probability per unit of transmit power:
\begin{equation*}
    \frac{p_r(P)}{P}=\frac{e^{-\kappa_r/P}}{P},
    \qquad P>0.
\end{equation*}
Differentiating with respect to $P$ yields
\begin{equation*}
    \frac{d}{dP}\left(\frac{p_r(P)}{P}\right)
    =\frac{e^{-\kappa_r/P}}{P^3}(\kappa_r-P).
\end{equation*}
Thus, the transmission efficiency is strictly increasing for $0<P<\kappa_r$ and strictly decreasing for $P>\kappa_r$. Since $\kappa_r\leq P_{\max}$, its maximum over the feasible positive power levels is attained at $P=\kappa_r$, with
\begin{equation*}
    \max_{0<P\leq P_{\max}}\frac{p_r(P)}{P}
    =\frac{1}{e\kappa_r}.
\end{equation*}
Consequently, for every $P\in[0,P_{\max}]$,
\begin{equation}
    p_r(P)\leq\frac{P}{e\kappa_r}.
    \label{eq:app_rayleigh_efficiency_bound}
\end{equation}
Equality holds at $P=0$ and $P=\kappa_r$.

For any mean transmit power $\overline P\in[0,\kappa_r]$, consider a randomized action that transmits with power $\kappa_r$ with probability $\overline P/\kappa_r$ and remains silent otherwise. Its mean transmit power is $\overline P$, and its average success probability is
\begin{equation*}
    \frac{\overline P}{\kappa_r}p_r(\kappa_r)
    =\frac{\overline P}{e\kappa_r}.
\end{equation*}
On the other hand, \eqref{eq:app_rayleigh_efficiency_bound} implies that no power distribution with mean $\overline P$ can achieve a larger average success probability. Therefore, the concave envelope satisfies
\begin{equation}
    \widehat p_r(\overline P)
    =\frac{\overline P}{e\kappa_r},
    \quad 0\leq\overline P\leq\kappa_r,
    \label{eq:app_rayleigh_envelope_linear}
\end{equation}
and $\widehat p_r(\overline P)\leq\overline P/(e\kappa_r)$ for every $\overline P\in[0,P_{\max}]$.

\subsection{Characterization of Throughput Maximization}

Consider any feasible mean-power vector $\overline{\boldsymbol P}$ for \textnormal{(P3)}. Define the contributions of the favorable and unfavorable phases to the average transmit power as
\begin{align*}
    \overline P_g :=\frac{1}{L}\sum_{r\in\mathcal{R}_g}\overline P_r,
    \quad \overline P_b :=\frac{1}{L}\sum_{r\in\mathcal{R}_b}\overline P_r.
\end{align*}
The average-power constraint implies $\overline P_g+\overline P_b\leq P_{\mathrm{avg}}$. Using \eqref{eq:app_rayleigh_efficiency_bound}, the corresponding average success probability satisfies
\begin{align*}
    &\frac{1}{L}\sum_{r=0}^{L-1}
    \widehat p_r(\overline P_r)
    \leq\frac{1}{L}
    \sum_{r\in\mathcal{R}_g}
    \frac{\overline P_r}{e\kappa_g}
    +\frac{1}{L}
    \sum_{r\in\mathcal{R}_b}
    \frac{\overline P_r}{e\kappa_b}\\
    &\quad=\frac{\overline P_g}{e\kappa_g}
    +\frac{\overline P_b}{e\kappa_b}
    =\frac{\overline P_g+\overline P_b}{e\kappa_g}
    -\frac{\overline P_b}{e}
    \left(\frac{1}{\kappa_g}-\frac{1}{\kappa_b}\right)\\
    &\quad\leq\frac{P_{\mathrm{avg}}}{e\kappa_g}
    -\frac{\overline P_b}{e}
    \left(\frac{1}{\kappa_g}-\frac{1}{\kappa_b}\right)
    \leq\frac{P_{\mathrm{avg}}}{e\kappa_g},
\end{align*}
where the last inequality follows from $\kappa_g<\kappa_b$ and $\overline P_b\geq 0$.

We next show that this upper bound is achievable. Consider the mean-power allocation
\begin{equation*}
    \overline P_r=
    \begin{cases}
        2P_{\mathrm{avg}}, & r\in\mathcal{R}_g,\\
        0, & r\in\mathcal{R}_b.
    \end{cases}
\end{equation*}
Since $2P_{\mathrm{avg}}<\kappa_g\leq P_{\max}$, this allocation satisfies both the average- and peak-power constraints. Moreover, by \eqref{eq:app_rayleigh_envelope_linear}, the resulting average success probability is
\begin{align*}
    \frac{1}{L}\sum_{r=0}^{L-1}
    \widehat p_r(\overline P_r)
    =\frac{B}{L}\frac{2P_{\mathrm{avg}}}{e\kappa_g}
    =\frac{P_{\mathrm{avg}}}{e\kappa_g}.
\end{align*}
Therefore, the optimal value of \textnormal{(P3)} is
\begin{equation}
    \eta_{\max}=\frac{P_{\mathrm{avg}}}{e\kappa_g}.
    \label{eq:app_p3_optimal_throughput}
\end{equation}

Furthermore, since $1/\kappa_g-1/\kappa_b>0$, any allocation with $\overline P_b>0$ achieves an average success probability strictly smaller than $\eta_{\max}$. Hence, every optimal solution of \textnormal{(P3)} must satisfy $\overline P_b=0$ and $\overline P_g=P_{\mathrm{avg}}$. By the nonnegativity of transmit power, this implies that $\overline P_r=0$ for every $r\in\mathcal{R}_b$.

\subsection{Average AoI Under Throughput-Optimal Policies}

We now establish an average-AoI lower bound that applies to arbitrary feasible policies achieving the maximum long-term expected update throughput, without requiring stationarity or a periodic power-allocation rule.

For a feasible policy $\mu$, define the finite-horizon average expected transmit power and update throughput, respectively, as
\begin{align*}
    P_\mu^{(T)}:=\frac{1}{T}\sum_{t=0}^{T-1}\mathbb{E}_\mu[P(t)],
    \quad \eta_\mu^{(T)}:=\frac{1}{T}\sum_{t=0}^{T-1}m_t^\mu,
\end{align*}
where $m_t^\mu=\mathbb{E}_\mu[p_{r(t)}(P(t))]$. Also, define the contribution of the unfavorable phases to the finite-horizon average expected power as
\begin{equation*}
    P_{\mu,b}^{(T)}
    :=\frac{1}{T}
    \sum_{\substack{0\leq t<T\\r(t)\in\mathcal{R}_b}}
    \mathbb{E}_\mu[P(t)].
\end{equation*}
Applying \eqref{eq:app_rayleigh_efficiency_bound} separately to the favorable and unfavorable phases yields
\begin{equation}
\begin{aligned}
    \eta_\mu^{(T)}
    \leq\frac{P_\mu^{(T)}}{e\kappa_g}
    -\frac{P_{\mu,b}^{(T)}}{e}
    \left(\frac{1}{\kappa_g}-\frac{1}{\kappa_b}\right).
\end{aligned}
\label{eq:app_finite_horizon_throughput}
\end{equation}

Suppose that $\mu$ achieves the maximum long-term expected update throughput, i.e., $\limsup_{T\to\infty}\eta_\mu^{(T)}=\eta_{\max}$. Then there exists a subsequence $\{T_n\}_{n\geq1}$ with $T_n\to\infty$ such that $\eta_\mu^{(T_n)}\to\eta_{\max}$. Without loss of generality, each $T_n$ can be chosen as an integer multiple of $L$, since removing fewer than $L$ slots from a time horizon changes the average success probability by a vanishing amount.

Since $\mu$ satisfies the average-power constraint, $\limsup_{T\to\infty}P_\mu^{(T)}\leq P_{\mathrm{avg}}$. Rearranging \eqref{eq:app_finite_horizon_throughput} gives
\begin{align*}
    0\leq\frac{P_{\mu,b}^{(T_n)}}{e}
    \left(\frac{1}{\kappa_g}-\frac{1}{\kappa_b}\right)
    \leq\frac{P_\mu^{(T_n)}}{e\kappa_g}
    -\eta_\mu^{(T_n)}.
\end{align*}
Taking the limit superior as $n\to\infty$ and using \eqref{eq:app_p3_optimal_throughput}, we obtain
\begin{align*}
    \limsup_{n\to\infty} \frac{P_{\mu,b}^{(T_n)}}{e}
    \left(\frac{1}{\kappa_g}-\frac{1}{\kappa_b}\right)
    \leq\frac{P_{\mathrm{avg}}}{e\kappa_g}-\eta_{\max}=0.
\end{align*}
Since the coefficient of $P_{\mu,b}^{(T_n)}$ is strictly positive, it follows that
\begin{equation*}
    \lim_{n\to\infty}P_{\mu,b}^{(T_n)}=0.
\end{equation*}

Let $\eta_{\mu,b}^{(T)}$ denote the contribution of the unfavorable phases to the finite-horizon update throughput, i.e.,
\begin{equation*}
    \eta_{\mu,b}^{(T)}
    :=\frac{1}{T}
    \sum_{\substack{0\leq t<T\\r(t)\in\mathcal{R}_b}}
    m_t^\mu.
\end{equation*}
By \eqref{eq:app_rayleigh_efficiency_bound},
\begin{equation*}
    0\leq\eta_{\mu,b}^{(T)}
    \leq\frac{P_{\mu,b}^{(T)}}{e\kappa_b}.
\end{equation*}
Consequently,
\begin{equation}
    \lim_{n\to\infty}\eta_{\mu,b}^{(T_n)}=0.
    \label{eq:app_zero_bad_throughput}
\end{equation}

We next use this property to lower-bound the average AoI. For each period $\ell\geq 0$, let $s_\ell:=\ell L+B$ denote the first slot of its unfavorable block, and let $\mathcal{B}_\ell:=\{s_\ell,\ldots,s_\ell+B-1\}$ denote the set of slots in that block. Define the event that no successful update occurs throughout the unfavorable block as
\begin{equation*}
    \mathcal{F}_\ell
    :=\bigcap_{t\in\mathcal{B}_\ell}\mathcal{E}_t^c.
\end{equation*}
On the event $\mathcal{F}_\ell$, the AoI increases by one in each slot of the unfavorable block. Since $A(s_\ell)\geq 1$, we have
\begin{equation*}
    A(s_\ell+j)\geq j+1,
    \quad j=0,\ldots,B-1,
\end{equation*}
on $\mathcal{F}_\ell$. Therefore,
\begin{equation*}
    \sum_{t\in\mathcal{B}_\ell}A(t)
    \geq\frac{B(B+1)}{2}\mathbf{1}_{\mathcal{F}_\ell},
\end{equation*}
where $\mathbf{1}_{\mathcal{F}_\ell}$ denotes the indicator of $\mathcal{F}_\ell$.

Taking expectations and applying the union bound gives
\begin{align*}
    \sum_{t\in\mathcal{B}_\ell}\mathbb{E}_\mu[A(t)]
    &\geq\frac{B(B+1)}{2}
    \mathbb{P}_\mu(\mathcal{F}_\ell)\\
    &\geq\frac{B(B+1)}{2}
    \left(1-\sum_{t\in\mathcal{B}_\ell}m_t^\mu\right).
\end{align*}
This inequality does not require independence among the success events.

Recall that $T_n$ is an integer multiple of $L$. Summing the preceding inequality over all unfavorable blocks within the horizon $T_n$ and using the nonnegativity of the AoI in the favorable phases, we obtain
\begin{align*}
    \frac{1}{T_n}\sum_{t=0}^{T_n-1}
    \mathbb{E}_\mu[A(t)]
    &\geq\frac{B(B+1)}{2T_n}
    \sum_{\ell=0}^{T_n/L-1}
    \left(1-\sum_{t\in\mathcal{B}_\ell}m_t^\mu\right)\\
    &=\frac{B(B+1)}{2L}
    -\frac{B(B+1)}{2}\eta_{\mu,b}^{(T_n)}.
\end{align*}
Taking the limit inferior along this subsequence and using \eqref{eq:app_zero_bad_throughput} yields
\begin{equation*}
    \bar A_\mu\geq\frac{B(B+1)}{2L}.
\end{equation*}
Substituting $B=L/2$, we conclude that the time-average AoI under any throughput-optimal policy satisfies
\begin{equation}
    \bar A_{\mathrm{P3}}\geq\frac{L}{8}+\frac{1}{4}.
    \label{eq:app_p3_aoi_lower_bound}
\end{equation}
Thus, the average AoI under throughput maximization grows at least linearly with the channel-cycle length $L$.

\subsection{An Upper Bound on the Optimal Average AoI}

To establish an upper bound on $\bar A^\star$, consider a randomized periodic policy that transmits with power $\kappa_r$ in phase $r$ with probability $\alpha:=P_{\mathrm{avg}}/\kappa_b$ and remains silent otherwise. The randomization is independent across slots and independent of the fading realizations. Since $0<P_{\mathrm{avg}}<\kappa_g/2<\kappa_b$, we have $\alpha\in(0,1)$.

The average transmit power of this policy is
\begin{align*}
    \frac{1}{L}\sum_{r=0}^{L-1}\alpha\kappa_r
    =\frac{\alpha}{2}(\kappa_g+\kappa_b)
    =\frac{P_{\mathrm{avg}}}{2\kappa_b}
    (\kappa_g+\kappa_b)
    \leq P_{\mathrm{avg}},
\end{align*}
where the inequality follows from $\kappa_g<\kappa_b$. Moreover, since $\kappa_r\leq\kappa_b\leq P_{\max}$ for every phase $r$, the peak-power constraint is also satisfied. Hence, the proposed randomized policy is feasible for \textnormal{(P1)}.

Under this policy, the success probability in every slot is
\begin{equation*}
    \eta_0:=\alpha p_r(\kappa_r)
    =\frac{\alpha}{e}
    =\frac{P_{\mathrm{avg}}}{e\kappa_b}.
\end{equation*}
In particular, the success probability is identical across all temporal phases, despite their different channel conditions. Since the power randomization and fading realizations are independent across slots, the resulting success events are i.i.d. Bernoulli events with success probability $\eta_0$.

Let $a_t:=\mathbb{E}[A(t)]$ denote the expected AoI under this policy. By the AoI dynamics,
\begin{equation*}
    a_{t+1}=1+(1-\eta_0)a_t.
\end{equation*}
Since $\eta_0>0$, this recursion converges to the unique fixed point $a_\infty=1/\eta_0$. Therefore, the long-term average AoI under the proposed randomized policy is
\begin{equation*}
    \lim_{T\to\infty}\frac{1}{T}
    \sum_{t=0}^{T-1}a_t
    =\frac{1}{\eta_0}
    =\frac{e\kappa_b}{P_{\mathrm{avg}}}.
\end{equation*}
Since this policy is feasible for \textnormal{(P1)}, we obtain
\begin{equation}
    \bar A^\star\leq\frac{e\kappa_b}{P_{\mathrm{avg}}}.
    \label{eq:app_optimal_aoi_upper_bound}
\end{equation}
Importantly, this upper bound is independent of the channel-cycle length $L$.

\subsection{Asymptotic Performance Gap}

Combining \eqref{eq:app_p3_aoi_lower_bound} and \eqref{eq:app_optimal_aoi_upper_bound}, we obtain
\begin{align*}
    \frac{\bar A_{\mathrm{P3}}}{\bar A^\star}
    \geq\frac{P_{\mathrm{avg}}}{e\kappa_b}
    \left(\frac{L}{8}+\frac{1}{4}\right)
    \geq\frac{P_{\mathrm{avg}}}{8e\kappa_b}L.
\end{align*}
Since $P_{\mathrm{avg}}$ and $\kappa_b$ are positive constants independent of $L$, it follows that
\begin{equation*}
    \frac{\bar A_{\mathrm{P3}}}{\bar A^\star}
    =\Omega(L).
\end{equation*}
This completes the proof. \hfill$\square$

\section{Proof of Theorem~\ref{thm:cmdp_stationary_policy}}
\label{app:cmdp_stationary_policy}
We establish the existence of an optimal stationary randomized policy through the occupation-measure formulation of \textnormal{(P1-CMDP)}. We first construct a strictly feasible policy with finite average AoI, establish the existence of an optimal invariant occupation measure, and then prove strong duality and the realizability of the optimal occupation measure by a stationary randomized policy.

\subsection{Strict Feasibility with Finite Average AoI}

By the nondegeneracy conditions, there exist a temporal phase $r_0$ and a power level $P_0\in(0,P_{\max}]$ such that $p_{r_0}(P_0)>0$. Consider a stationary randomized policy that transmits with power $P_0$ with probability $\rho$ whenever phase $r_0$ occurs and remains silent otherwise, where
\begin{equation*}
    0<\rho<\min\left\{1,\frac{LP_{\mathrm{avg}}}{P_0}\right\}.
\end{equation*}
The randomization is independent across visits to phase $r_0$ and independent of the fading realizations. Since phase $r_0$ occurs once every $L$ slots, the average transmit power under this policy is
\begin{equation*}
    \bar P=\frac{\rho P_0}{L}<P_{\mathrm{avg}}.
\end{equation*}
Thus, the policy strictly satisfies the average-power constraint and also satisfies the peak-power constraint.

Under this policy, each visit to phase $r_0$ produces a successful update with probability $q_0:=\rho p_{r_0}(P_0)>0$, independently across visits. Consequently, the inter-success time $X$ has the distribution
\begin{equation*}
    \mathbb{P}\{X=kL\}=(1-q_0)^{k-1}q_0,
    \quad k=1,2,\ldots.
\end{equation*}
Its first and second moments are given by
\begin{equation*}
    \mathbb{E}[X]=\frac{L}{q_0},
    \qquad
    \mathbb{E}[X^2]=\frac{L^2(2-q_0)}{q_0^2}.
\end{equation*}
Since an inter-success interval of length $X$ contributes $X(X+1)/2$ to the cumulative AoI, the renewal-reward theorem yields
\begin{equation*}
    \bar A
    =\frac{\mathbb{E}[X^2]+\mathbb{E}[X]}
    {2\mathbb{E}[X]}
    =\frac{L(2-q_0)}{2q_0}+\frac{1}{2}
    <\infty.
\end{equation*}
The initial transient has finite expected accumulated cost and therefore does not affect the long-term average. Hence, a strictly feasible stationary randomized policy with finite average AoI exists.

\subsection{Occupation-Measure Formulation}

Let $Q(s'\mid s,P)$ denote the transition probability from state $s$ to state $s'$ under transmit power $P$. For an arbitrary non-anticipative policy $\mu\in\mathcal{M}$ and a time horizon $T$, define the expected occupation measure $\nu_T^\mu$ on $\mathcal{S}\times\mathcal{A}$ by
\begin{equation*}
    \nu_T^\mu(s,B)
    :=\frac{1}{T}\sum_{t=0}^{T-1}
    \mathbb{P}_\mu\{S(t)=s,P(t)\in B\},
\end{equation*}
where $B$ is a Borel subset of $\mathcal{A}=[0,P_{\max}]$. The measure $\nu_T^\mu$ is a probability measure and satisfies
\begin{align*}
    \int_{\mathcal{S}\times\mathcal{A}}a\,d\nu_T^\mu
    &=\frac{1}{T}\sum_{t=0}^{T-1}\mathbb{E}_\mu[A(t)],\\
    \int_{\mathcal{S}\times\mathcal{A}}P\,d\nu_T^\mu
    &=\frac{1}{T}\sum_{t=0}^{T-1}\mathbb{E}_\mu[P(t)].
\end{align*}

Let $\nu_{T,S}^\mu$ denote the state marginal of $\nu_T^\mu$. For every state $s'\in\mathcal{S}$, the transition dynamics imply
\begin{align*}
    &\nu_{T,S}^\mu(s')
    -\int_{\mathcal{S}\times\mathcal{A}}
    Q(s'\mid s,P)\,d\nu_T^\mu\\
    &\quad=\frac{1}{T}
    \left(\mathbb{P}_\mu\{S(0)=s'\}
    -\mathbb{P}_\mu\{S(T)=s'\}\right).
\end{align*}
The right-hand side converges to zero as $T\to\infty$.

Define $\mathcal{D}$ as the set of probability measures $\nu$ on $\mathcal{S}\times\mathcal{A}$ satisfying the invariant occupation-measure balance equations
\begin{equation}
    \nu_S(s')
    =\int_{\mathcal{S}\times\mathcal{A}}
    Q(s'\mid s,P)\,d\nu,
    \quad s'\in\mathcal{S},
    \label{eq:app_cmdp_balance}
\end{equation}
where $\nu_S$ denotes the state marginal of $\nu$. For $\nu\in\mathcal{D}$, define the average AoI and power functionals as
\begin{equation*}
    C_A(\nu):=\int a\,d\nu,
    \qquad
    C_P(\nu):=\int P\,d\nu.
\end{equation*}

We consider the following occupation-measure relaxation of \textnormal{(P1-CMDP)}:
\begin{align*}
    J^\star:=\inf_{\nu\in\mathcal{D}}\quad
    &C_A(\nu)\\
    \text{s.t.}\quad
    &C_P(\nu)\leq P_{\mathrm{avg}}.
\end{align*}
The strictly feasible policy constructed above induces an invariant occupation measure with finite $C_A$ and average power strictly smaller than $P_{\mathrm{avg}}$. Hence, this optimization problem has a nonempty feasible set and a finite optimal value.

To see that $J^\star\leq\bar A^\star$, consider any feasible policy $\mu$ with $\bar A_\mu<\infty$. Choose a sequence of horizons $\{T_k\}$ along which the finite-horizon average AoI converges to $\bar A_\mu$. The corresponding occupation measures have uniformly bounded AoI costs. For any integer $M\geq 1$, Markov's inequality gives
\begin{equation*}
    \nu_{T_k}^\mu
    \big(\{(r,a,P):a>M\}\big)
    \leq\frac{C_A(\nu_{T_k}^\mu)}{M}.
\end{equation*}
Since the number of temporal phases is finite and the action space is compact, this uniform tail bound implies tightness of the occupation measures. We may therefore extract a weakly convergent subsequence with limit $\nu$.

For every fixed $s'$, the function $Q(s'\mid s,P)$ is bounded and continuous on the state-action space equipped with the discrete topology on $\mathcal{S}$ and the usual topology on $\mathcal{A}$. Thus, the balance equations are preserved under weak convergence, implying $\nu\in\mathcal{D}$. Moreover, since the power cost is bounded and continuous, feasibility of $\mu$ implies $C_P(\nu)\leq P_{\mathrm{avg}}$. The nonnegative AoI cost is lower semicontinuous, so
\begin{equation*}
    C_A(\nu)
    \leq\liminf_{k\to\infty}C_A(\nu_{T_k}^\mu)
    =\bar A_\mu.
\end{equation*}
Consequently, $J^\star\leq\bar A_\mu$ for every feasible policy $\mu$. Taking the infimum over such policies yields $J^\star\leq\bar A^\star$.

\subsection{Existence of an Optimal Occupation Measure}

Let $\{\nu_n\}_{n\geq 1}$ be a minimizing sequence of feasible invariant occupation measures such that $C_A(\nu_n)\to J^\star$. Since $J^\star<\infty$, we may choose the sequence such that
\begin{equation*}
    \sup_{n\geq 1}C_A(\nu_n)<\infty.
\end{equation*}
As in the preceding argument, for every integer $M\geq 1$,
\begin{equation*}
    \sup_{n\geq 1}
    \nu_n\big(\{(r,a,P):a>M\}\big)
    \leq\frac{\sup_{n\geq 1}C_A(\nu_n)}{M}.
\end{equation*}
The right-hand side converges to zero as $M\to\infty$. Together with the finite phase space and compact action space, this establishes tightness.

By Prokhorov's theorem, there exists a subsequence, still denoted by $\{\nu_n\}$, converging weakly to a probability measure $\nu^\star$. Since the transition kernel is continuous in the action, the balance equations in \eqref{eq:app_cmdp_balance} are preserved under weak convergence. Hence, $\nu^\star\in\mathcal{D}$. Furthermore, boundedness and continuity of the power cost imply
\begin{equation*}
    C_P(\nu^\star)
    =\lim_{n\to\infty}C_P(\nu_n)
    \leq P_{\mathrm{avg}}.
\end{equation*}
By lower semicontinuity of the AoI cost,
\begin{equation*}
    C_A(\nu^\star)
    \leq\liminf_{n\to\infty}C_A(\nu_n)
    =J^\star.
\end{equation*}
Since $\nu^\star$ is feasible, its objective value cannot be strictly smaller than $J^\star$. Therefore,
\begin{equation*}
    C_A(\nu^\star)=J^\star,
\end{equation*}
which establishes the existence of an optimal invariant occupation measure.

\subsection{Strong Duality and Multiplier Attainment}

The occupation-measure problem has a convex feasible set, since the balance equations and the average-power constraint are linear in $\nu$. Its objective is also linear on the set of occupation measures with finite AoI cost.

To establish strong duality, define the optimal value as a function of the available average-power budget $b$:
\begin{equation*}
    J(b):=\inf_{\substack{
        \nu\in\mathcal{D}\\
        C_P(\nu)\leq b}}
    C_A(\nu),
\end{equation*}
with $J(b)=+\infty$ when no finite-cost feasible occupation measure exists. By construction, $J(P_{\mathrm{avg}})=J^\star$. Convexity of $\mathcal{D}$ and linearity of the cost functionals imply that $J(b)$ is convex. Moreover, $J(b)$ is nonincreasing in $b$.

The strict-feasibility construction can be applied to every positive power budget by choosing a sufficiently small transmission probability. Thus, $J(b)$ is finite for all $b>0$. Since $P_{\mathrm{avg}}>0$, it lies in the interior of the domain on which $J$ is finite. Consequently, there exists a subgradient of $J$ at $P_{\mathrm{avg}}$. Since $J$ is nonincreasing, this subgradient can be written as $-\lambda^\star$ for some $\lambda^\star\geq 0$. The subgradient inequality gives
\begin{equation*}
    J(b)\geq J^\star
    -\lambda^\star(b-P_{\mathrm{avg}}).
\end{equation*}

For any $\nu\in\mathcal{D}$ with finite AoI cost, setting $b=C_P(\nu)$ and using $C_A(\nu)\geq J(C_P(\nu))$ yields
\begin{equation*}
    C_A(\nu)+\lambda^\star
    (C_P(\nu)-P_{\mathrm{avg}})
    \geq J^\star.
\end{equation*}
On the other hand, feasibility and optimality of $\nu^\star$ imply
\begin{equation*}
    C_A(\nu^\star)+\lambda^\star
    (C_P(\nu^\star)-P_{\mathrm{avg}})
    \leq J^\star.
\end{equation*}
Combining the preceding inequalities, we obtain
\begin{equation}
\begin{aligned}
    J^\star
    &=\inf_{\nu\in\mathcal{D}}
    \left\{
        C_A(\nu)+\lambda^\star
        (C_P(\nu)-P_{\mathrm{avg}})
    \right\}.
\end{aligned}
\label{eq:app_cmdp_strong_duality}
\end{equation}
In addition, the optimal occupation measure satisfies the complementary slackness condition
\begin{equation}
    \lambda^\star
    (C_P(\nu^\star)-P_{\mathrm{avg}})=0.
    \label{eq:app_cmdp_complementary_slackness}
\end{equation}

Weak duality holds for every $\lambda\geq 0$. Since equality is achieved at $\lambda^\star$, the occupation-measure formulation has zero duality gap, and the dual optimum is attained. This establishes strong duality without requiring a finite AoI state space; see also~\cite{altman2021constrained,hernandez2003constrained}.

\subsection{Realization by a Stationary Randomized Policy}

It remains to show that the optimal occupation measure $\nu^\star$ can be realized by a stationary randomized policy that achieves its average costs from any fixed initial state.

As established independently in Appendix~\ref{app:average_cost_bellman}, for each $\lambda\geq 0$, the average-cost optimality equation admits a differential value function $V^\lambda(s)$ that is bounded below and grows at most linearly with the AoI. In particular, for suitable finite constants $C_\lambda$ and $D_\lambda$,
\begin{equation*}
    |V^\lambda(r,a)|\leq C_\lambda+D_\lambda a,
    \quad (r,a)\in\mathcal{S}.
\end{equation*}
Moreover, the optimal average Lagrangian cost satisfies
\begin{equation*}
    g_\lambda=\inf_{\nu\in\mathcal{D}}
    \left\{C_A(\nu)+\lambda C_P(\nu)\right\}.
\end{equation*}
Combining this identity with \eqref{eq:app_cmdp_strong_duality}, we obtain
\begin{equation}
    J^\star=g_{\lambda^\star}
    -\lambda^\star P_{\mathrm{avg}}.
    \label{eq:app_cmdp_dual_value}
\end{equation}
Furthermore, $\nu^\star$ minimizes $C_A(\nu)+\lambda^\star C_P(\nu)$ over $\mathcal{D}$.

Define the Bellman residual associated with the fixed-$\lambda$ MDP as
\begin{align*}
    D^\lambda(s,P)
    :=&\,c_\lambda(s,P)
    +\sum_{s'\in\mathcal{S}}
    Q(s'\mid s,P)V^\lambda(s')\\
    &-g_\lambda-V^\lambda(s).
\end{align*}
By the Bellman optimality equation, $D^\lambda(s,P)\geq 0$ for every state-action pair, with equality precisely for actions attaining the Bellman minimum.
Since $C_A(\nu^\star)<\infty$ and $V^{\lambda^\star}$ grows at most linearly with the AoI, the differential value function is integrable with respect to the state marginal of $\nu^\star$. Integrating the Bellman residual with respect to $\nu^\star$ and using the balance equations yields
\begin{align*}
    \int D^{\lambda^\star}(s,P)\,d\nu^\star
    &=C_A(\nu^\star)
    +\lambda^\star C_P(\nu^\star)
    -g_{\lambda^\star}
    =0.
\end{align*}
Since the residual is nonnegative, it follows that
\begin{equation*}
    D^{\lambda^\star}(s,P)=0,
    \quad \nu^\star\text{-a.e.}
\end{equation*}
Hence, the optimal occupation measure is supported on Lagrangian-optimal state-action pairs.

For each state $s$ with $\nu_S^\star(s)>0$, define the stationary randomized policy $\mu^\star$ by
\begin{equation*}
    \mu^\star(B\mid s)
    :=\frac{\nu^\star(s,B)}{\nu_S^\star(s)},
    \qquad B\subseteq\mathcal{A},
\end{equation*}
for every Borel set $B$. At states with $\nu_S^\star(s)=0$, choose any action attaining the Bellman minimum for $\lambda^\star$. By construction, $\nu^\star$ is an invariant occupation measure of $\mu^\star$, and $\mu^\star$ selects only Lagrangian-optimal actions in every state.

Appendix~\ref{app:average_cost_bellman} further establishes that any stationary policy selecting only Bellman-minimizing actions has a unique invariant occupation measure and achieves its invariant average AoI and power costs from any fixed initial state. Applying this result to $\mu^\star$ gives
\begin{equation*}
    \bar A_{\mu^\star}=C_A(\nu^\star)=J^\star,
    \qquad
    \bar P_{\mu^\star}=C_P(\nu^\star)
    \leq P_{\mathrm{avg}}.
\end{equation*}
Hence, $\mu^\star$ is feasible for \textnormal{(P1-CMDP)}, implying $\bar A^\star\leq J^\star$. Together with the reverse inequality established above, we conclude that
\begin{equation*}
    \bar A^\star=J^\star=\bar A_{\mu^\star}.
\end{equation*}
Therefore, $\mu^\star$ is an optimal stationary randomized policy for \textnormal{(P1-CMDP)}. Moreover, weak duality and \eqref{eq:app_cmdp_dual_value} imply
\begin{equation*}
    \bar A^\star
    =\max_{\lambda\geq 0}
    \left\{g_\lambda-\lambda P_{\mathrm{avg}}\right\},
\end{equation*}
where the maximum is attained at $\lambda^\star$. This completes the proof. \hfill$\square$

\section{Derivation of the Average-Cost Optimality Equation}
\label{app:average_cost_bellman}
Fix a Lagrange multiplier $\lambda\geq 0$ and consider the unconstrained average-cost MDP with one-slot cost $c_\lambda(r,a,P)=a+\lambda P$. We establish the average-cost optimality equation through the vanishing-discount approach and characterize the long-term behavior of policies attaining the Bellman minimum.

\subsection{Discounted Optimality Equation}

For a discount factor $\beta\in[0,1)$, define the optimal discounted cost starting from state $(r,a)$ as
\begin{equation*}
    v_{\beta,\lambda}(r,a)
    :=\inf_{\mu\in\mathcal{M}}
    \mathbb{E}_{r,a}^{\mu}\left[
        \sum_{t=0}^{\infty}\beta^t
        (A(t)+\lambda P(t))
    \right].
\end{equation*}
The one-slot cost is nonnegative, the action space is compact, and the transition probabilities are continuous in the action. Furthermore, for each fixed initial state and each $\beta<1$, the discounted cost is finite because $A(t)\leq a+t$ and $P(t)\leq P_{\max}$.

The discounted value function therefore satisfies the discounted Bellman optimality equation
\begin{align}
    v_{\beta,\lambda}(r,a)
    =\min_{0\leq P\leq P_{\max}}\Big\{
        &a+\lambda P
        +\beta p_r(P)v_{\beta,\lambda}(r^+,1)\label{eq:app_discounted_bellman}\\
        &+\beta(1-p_r(P)) v_{\beta,\lambda}(r^+,a+1) \Big\}. \nonumber
\end{align}
The minimum is attained because the expression inside the minimization is continuous in $P$.

We first establish a monotonicity property of the discounted value function. Consider discounted value iteration initialized with the zero function. If the value function at a given iteration is nondecreasing in the AoI for every temporal phase, then its Bellman update preserves this property: the immediate AoI cost increases with $a$, the success-state value is independent of $a$, and the failure-state value is nondecreasing in $a$. Minimization over the common action space preserves the ordering. By induction and convergence of discounted value iteration, $v_{\beta,\lambda}(r,a)$ is nondecreasing in $a$ for every $r$.

In fact, comparing the Bellman equations at two AoI states $a'\geq a$ and using this monotonicity gives
\begin{equation}
    v_{\beta,\lambda}(r,a')
    -v_{\beta,\lambda}(r,a)
    \geq a'-a.
    \label{eq:app_discounted_value_monotonicity}
\end{equation}
This stronger property follows because, for every common action $P$, the immediate cost increases by $a'-a$, while the expected continuation cost cannot decrease.

\subsection{Reference Policy and Hitting-Time Bounds}

By the nondegeneracy conditions, choose a temporal phase $r_0$ and a power level $P_0\in(0,P_{\max}]$ such that $p_{r_0}(P_0)>0$. Let $\pi_0$ denote the stationary deterministic reference policy that transmits with power $P_0$ whenever phase $r_0$ occurs and remains silent otherwise.

Define the post-success reference state as $s_0=(r_0^+,1)$, and let $\tau_0$ denote the first hitting time of $s_0$ under $\pi_0$. Since each visit to phase $r_0$ produces a successful update with probability $p_{r_0}(P_0)>0$, the hitting time has a geometric tail. In particular, its first and second moments are uniformly bounded over the initial states because the time until the next visit to phase $r_0$ is at most $L$ slots.

Starting from state $(r,a)$, the AoI before reaching $s_0$ satisfies $A(t)\leq a+t$. Moreover, the number of transmissions before $\tau_0$ is at most $\lceil\tau_0/L\rceil+1$. Consequently,
\begin{align}
    &\mathbb{E}_{r,a}^{\pi_0}
    \left[
        \sum_{t=0}^{\tau_0-1}(A(t)+\lambda P(t))
    \right]
    \nonumber\\
    &\quad\leq a\mathbb{E}_{r,a}^{\pi_0}[\tau_0]
    +\frac{1}{2}
    \mathbb{E}_{r,a}^{\pi_0}[\tau_0(\tau_0-1)]
    +\lambda P_0\mathbb{E}_{r,a}^{\pi_0}
    \left[\left\lceil\frac{\tau_0}{L}\right\rceil+1\right]
    \nonumber\\
    &\quad\leq C_1a+C_2<\infty,
    \label{eq:standard_policy_cost}
\end{align}
where $C_1$ and $C_2$ are finite constants independent of the initial state $(r,a)$ and the discount factor $\beta$.

Consider a policy that follows $\pi_0$ until reaching $s_0$ and then follows a discounted-optimal policy. By optimality of $v_{\beta,\lambda}$,
\begin{align*}
    &v_{\beta,\lambda}(r,a)\\
    &\quad\leq\mathbb{E}_{r,a}^{\pi_0}
    \left[
        \sum_{t=0}^{\tau_0-1}\beta^t
        (A(t)+\lambda P(t))
    \right]
    +\mathbb{E}_{r,a}^{\pi_0}[\beta^{\tau_0}]
    v_{\beta,\lambda}(s_0)\\
    &\quad\leq C_1a+C_2+v_{\beta,\lambda}(s_0),
\end{align*}
where the last inequality follows from nonnegativity of the costs and \eqref{eq:standard_policy_cost}.

Define the discounted relative value function with respect to $s_0$ as
\begin{equation*}
    u_{\beta,\lambda}(r,a)
    :=v_{\beta,\lambda}(r,a)
    -v_{\beta,\lambda}(s_0).
\end{equation*}
The preceding argument establishes the uniform upper bound
\begin{equation}
    u_{\beta,\lambda}(r,a)\leq C_1a+C_2.
    \label{eq:app_relative_value_upper_bound}
\end{equation}

\subsection{Uniform Lower Bound on Relative Values}

We next establish a uniform lower bound on $u_{\beta,\lambda}(r,a)$. This step requires accounting for the possibility that some temporal phases are unavailable for successful transmissions.

Let $\mathcal{R}_{\mathrm{ser}}:=\{r:p_r(P_{\max})>0\}$ denote the set of serviceable phases. For each temporal phase $r$, define
\begin{equation*}
    b_r:=\min\left\{
        j\in\{1,\ldots,L\}:
        r\ominus j\in\mathcal{R}_{\mathrm{ser}}
    \right\}.
\end{equation*}
Since $\mathcal{R}_{\mathrm{ser}}$ is nonempty, $b_r$ is well defined and satisfies $1\leq b_r\leq L$. The quantity $b_r$ represents the smallest AoI attainable in phase $r$ once at least one complete channel period has elapsed.

Starting from any state $(r,a)$, after $L$ slots the temporal phase returns to $r$. If a successful update has occurred during these slots, the most recent successful transmission must have occurred in a serviceable phase, and hence $A(L)\geq b_r$. If no successful update has occurred, then $A(L)=a+L\geq b_r$. Thus, under every policy, $A(L)\geq b_r$.

By nonnegativity of the costs, the discounted dynamic programming principle, and monotonicity of the value function in the AoI, we obtain
\begin{equation*}
    v_{\beta,\lambda}(r,a)
    \geq\beta^L v_{\beta,\lambda}(r,b_r).
\end{equation*}

For each $r$, the state $(r,b_r)$ can be reached from $s_0$ using a policy that transmits with power $P_{\max}$ at phase $r\ominus b_r$ until a successful update occurs and then remains silent for $b_r-1$ slots. Because $r\ominus b_r$ is serviceable, the time required to reach $(r,b_r)$ has a geometric tail, and the expected accumulated cost is finite.

Applying the same hitting-time comparison as above gives
\begin{equation*}
    v_{\beta,\lambda}(s_0)
    \leq K_r+v_{\beta,\lambda}(r,b_r),
\end{equation*}
where $K_r<\infty$ is independent of $\beta$. Since there are finitely many temporal phases, $K:=\max_r K_r<\infty$.
Combining these inequalities yields
\begin{align*}
    v_{\beta,\lambda}(r,a)
    &\geq\beta^L
    \left(v_{\beta,\lambda}(s_0)-K\right).
\end{align*}
Therefore,
\begin{equation*}
    u_{\beta,\lambda}(r,a)
    \geq-(1-\beta^L)v_{\beta,\lambda}(s_0)
    -\beta^L K.
\end{equation*}

Under the reference policy $\pi_0$, successful updates occur with geometrically bounded inter-success times. Consequently, starting from $s_0$, the expected one-slot Lagrangian cost is uniformly bounded over time. Thus, for some finite constant $C_0$ independent of $\beta$,
\begin{equation*}
    (1-\beta)v_{\beta,\lambda}(s_0)\leq C_0.
\end{equation*}
Using the identity $(1-\beta^L)/(1-\beta)=\sum_{i=0}^{L-1}\beta^i\leq L$, we obtain
\begin{equation}
    u_{\beta,\lambda}(r,a)\geq-LC_0-K.
    \label{eq:app_relative_value_lower_bound}
\end{equation}

Combining \eqref{eq:app_relative_value_upper_bound} and \eqref{eq:app_relative_value_lower_bound}, we conclude that there exist finite constants $C_3$, $C_4$, and $C_5$, independent of $\beta$, such that
\begin{equation}
    -C_3\leq u_{\beta,\lambda}(r,a)
    \leq C_4a+C_5,
    \quad (r,a)\in\mathcal{S}.
    \label{eq:app_uniform_relative_value_bound}
\end{equation}
In particular, for each fixed state, the discounted relative values are uniformly bounded as $\beta\uparrow 1$.

\subsection{Vanishing-Discount Limit}

Define $g_{\beta,\lambda}:=(1-\beta)v_{\beta,\lambda}(s_0)$. By nonnegativity of the costs and the reference-policy bound, we have $0\leq g_{\beta,\lambda}\leq C_0$.

Since the state space is countable and \eqref{eq:app_uniform_relative_value_bound} provides a uniform bound for every fixed state, a diagonal subsequence argument yields a sequence $\{\beta_n\}$ with $\beta_n\uparrow 1$ such that
\begin{align*}
    g_{\beta_n,\lambda}&\to g_\lambda,\\
    u_{\beta_n,\lambda}(r,a)&\to V_r^\lambda(a),
    \quad (r,a)\in\mathcal{S}.
\end{align*}
By construction, $V^\lambda(s_0)=0$. Furthermore, the limiting differential value function inherits the bounds in \eqref{eq:app_uniform_relative_value_bound}. Thus, it is bounded below and grows at most linearly with the AoI.

Subtracting $\beta v_{\beta,\lambda}(s_0)$ from both sides of \eqref{eq:app_discounted_bellman} yields
\begin{align*}
    &g_{\beta,\lambda}+u_{\beta,\lambda}(r,a)\\
    &\quad=\min_{0\leq P\leq P_{\max}}\Big\{
        a+\lambda P
        +\beta p_r(P)u_{\beta,\lambda}(r^+,1)\\
        &\hspace{3cm}+\beta(1-p_r(P))
        u_{\beta,\lambda}(r^+,a+1)
    \Big\}.
\end{align*}
For each fixed state $(r,a)$, the transition kernel has only two possible next states. Consequently, convergence of the relative values at these two states implies uniform convergence of the expression inside the minimization over $P\in[0,P_{\max}]$. We may therefore interchange the limit and minimization.

Taking $\beta=\beta_n$ and letting $n\to\infty$ gives
\begin{align*}
    g_\lambda+V_r^\lambda(a)
    =\min_{0\leq P\leq P_{\max}}\Big\{
        &a+\lambda P
        +p_r(P)V_{r^+}^\lambda(1)\\
        &+(1-p_r(P))V_{r^+}^\lambda(a+1)
    \Big\},
\end{align*}
which is precisely the average-cost optimality equation in \eqref{eq:bellman_lagrangian}.

Moreover, taking the limit in \eqref{eq:app_discounted_value_monotonicity} gives
\begin{equation}
    V_r^\lambda(a')-V_r^\lambda(a)
    \geq a'-a,
    \quad a'\geq a.
    \label{eq:app_strong_value_monotonicity}
\end{equation}
In particular, the differential value function is nondecreasing in the AoI.

\subsection{Average-Cost Optimality}

We now verify that $g_\lambda$ is the optimal average Lagrangian cost for every fixed initial state.
For any policy $\mu\in\mathcal{M}$ and initial state $s$, optimality of the discounted value function implies
\begin{equation*}
    v_{\beta,\lambda}(s)
    \leq\mathbb{E}_s^\mu
    \left[
        \sum_{t=0}^{\infty}\beta^t
        c_\lambda(S(t),P(t))
    \right].
\end{equation*}
Multiplying both sides by $1-\beta$ and applying the Abel--Ces\`aro inequality for nonnegative cost sequences gives
\begin{align*}
    g_\lambda
    &=\lim_{n\to\infty}
    (1-\beta_n)v_{\beta_n,\lambda}(s)\\
    &\leq\limsup_{T\to\infty}
    \frac{1}{T}\mathbb{E}_s^\mu
    \left[
        \sum_{t=0}^{T-1}c_\lambda(S(t),P(t))
    \right],
\end{align*}
where the first equality follows from the uniform relative-value bound in \eqref{eq:app_uniform_relative_value_bound}. Hence, $g_\lambda$ lower-bounds the average Lagrangian cost of every admissible policy.

Let $\pi_\lambda$ be a stationary deterministic policy selecting an action attaining the Bellman minimum at each state. Such an action exists because the action space is compact and the Bellman objective is continuous in the action. Under $\pi_\lambda$, the Bellman optimality equation yields
\begin{align*}
    g_\lambda+V^\lambda(S(t))
    &=c_\lambda(S(t),P(t))
    +\mathbb{E}_{\pi_\lambda}
    [V^\lambda(S(t+1))\!\mid\! S(t)].
\end{align*}
Taking expectations and summing over $t=0,\ldots,T-1$, we obtain
\begin{align*}
    &\frac{1}{T}\mathbb{E}_s^{\pi_\lambda}
    \!\!\left[
        \sum_{t=0}^{T-1}c_\lambda(S(t),P(t))
    \right]
    \!=g_\lambda\!+\!
    \frac{V^\lambda(s)
    -\mathbb{E}_s^{\pi_\lambda}[V^\lambda(S(T))]}{T}.
\end{align*}
Since $V^\lambda$ is bounded below, the last term has a limit superior no greater than zero. Consequently,
\begin{equation*}
    \limsup_{T\to\infty}
    \frac{1}{T}\mathbb{E}_s^{\pi_\lambda}
    \left[
        \sum_{t=0}^{T-1}c_\lambda(S(t),P(t))
    \right]
    \leq g_\lambda.
\end{equation*}
Together with the lower bound for arbitrary policies, this establishes that $\pi_\lambda$ is average-cost optimal and that $g_\lambda$ is the optimal average cost in \eqref{eq:lagrangian_mdp}.

The same argument applies to any stationary randomized policy supported on actions attaining the Bellman minimum.

\subsection{Recurrence and Realization of Invariant Costs}

We further establish that any stationary policy selecting only Bellman-minimizing actions has a unique invariant occupation measure and achieves its invariant average AoI and power costs from every fixed initial state.
Recall that $\Delta_{r^+}^\lambda(a)=V_{r^+}^\lambda(a+1)-V_{r^+}^\lambda(1)$. By \eqref{eq:app_strong_value_monotonicity},
\begin{equation*}
    \Delta_{r^+}^\lambda(a)\geq a.
\end{equation*}

Let $P^\star$ be any action attaining the Bellman minimum at state $(r,a)$. Comparing its state-wise objective with that of the action $P_{\max}$ in \eqref{eq:statewise_power_optimization} gives
\begin{align*}
    &\Delta_{r^+}^\lambda(a)p_r(P^\star)
    -\lambda P^\star
    \geq
    \Delta_{r^+}^\lambda(a)p_r(P_{\max})
    -\lambda P_{\max}.
\end{align*}
Rearranging this inequality yields
\begin{equation*}
    p_r(P^\star)
    \geq p_r(P_{\max})
    -\frac{\lambda P_{\max}}
    {\Delta_{r^+}^\lambda(a)}
    \geq p_r(P_{\max})
    -\frac{\lambda P_{\max}}{a}.
\end{equation*}

Let $p_{\min}:=\min_{r\in\mathcal{R}_{\mathrm{ser}}}p_r(P_{\max})>0$. Choose an integer
\begin{equation*}
    a_0:=\max\left\{
        1,\left\lceil
        \frac{2\lambda P_{\max}}{p_{\min}}
        \right\rceil
    \right\}.
\end{equation*}
Then, whenever $a\geq a_0$ and $r\in\mathcal{R}_{\mathrm{ser}}$, every Bellman-minimizing action satisfies
\begin{equation}
    p_r(P^\star)\geq\frac{p_{\min}}{2}>0.
    \label{eq:app_high_age_success_bound}
\end{equation}
Thus, sufficiently large AoI guarantees a uniformly positive success probability in every serviceable phase.

Under the Nakagami-$m$ reliability model with finite peak power and positive link parameters, $p_r(P_{\max})<1$ for every temporal phase. Since the number of phases is finite, the failure probabilities admit a uniform positive lower bound
\begin{equation*}
    q_{\min}:=\min_r\{1-p_r(P_{\max})\}>0.
\end{equation*}

Starting from an arbitrary state, consider a sequence of consecutive failures until the AoI is at least $a_0$ and the temporal phase reaches $r_0$. This requires at most $a_0+L-1$ slots. At that visit to phase $r_0$, a successful transmission occurs with conditional probability at least $p_{\min}/2$ by \eqref{eq:app_high_age_success_bound}. Such a success brings the system to the reference state $s_0=(r_0^+,1)$.

Since every preceding failure has conditional probability at least $q_{\min}$, the probability of reaching $s_0$ through this sequence is uniformly bounded below by
\begin{equation*}
    \epsilon_0:=q_{\min}^{a_0+L-1}
    \frac{p_{\min}}{2}>0.
\end{equation*}
Let $M_0:=a_0+L$. Then, from any initial state, the probability of reaching $s_0$ within the next $M_0$ slots is at least $\epsilon_0$.

Applying this argument over successive blocks of $M_0$ slots yields
\begin{equation*}
    \mathbb{P}_s\{\tau_{s_0}>kM_0\}
    \leq(1-\epsilon_0)^k,
    \quad k=0,1,\ldots,
\end{equation*}
where $\tau_{s_0}$ denotes the first hitting time of $s_0$. The same construction applies to the positive return time when the initial state is $s_0$. Hence, the return time to $s_0$ has finite moments of all orders.

Therefore, $s_0$ belongs to a positive recurrent communicating class that is accessible from every state. All states reachable from $s_0$ communicate with $s_0$, and no other recurrent class can exist. Consequently, the induced Markov chain admits a unique invariant state distribution and, under the given stationary policy, a unique invariant occupation measure.

To establish convergence of average AoI costs, we must additionally account for the unboundedness of the AoI cost. Let $D(t)$ denote the number of consecutive failed transmission slots immediately preceding slot $t$, truncated at $t$ if no successful update has occurred since initialization. The preceding hitting-time argument implies a uniform geometric tail bound for $D(t)$:
\begin{equation*}
    \mathbb{P}_s\{D(t)\geq k\}
    \leq(1-\epsilon_0)^{\lfloor k/M_0\rfloor},
    \quad k=0,\ldots,t.
\end{equation*}
Since $A(t)\leq A(0)+D(t)$, this bound implies
\begin{equation*}
    \sup_{t\geq 0}\mathbb{E}_s[A(t)^2]<\infty
\end{equation*}
for every fixed initial state $s$.

It follows that the AoI costs are uniformly integrable. Standard Ces\`aro convergence for a countable-state Markov chain with a unique positive recurrent class, together with uniform integrability, therefore yields
\begin{equation*}
    \lim_{T\to\infty}\frac{1}{T}
    \sum_{t=0}^{T-1}\mathbb{E}_s[A(t)]
    =\int a\,d\nu,
\end{equation*}
where $\nu$ is the unique invariant occupation measure. Since the power cost is bounded, we also have
\begin{equation*}
    \lim_{T\to\infty}\frac{1}{T}
    \sum_{t=0}^{T-1}\mathbb{E}_s[P(t)]
    =\int P\,d\nu.
\end{equation*}
Thus, both invariant average costs are achieved from every fixed initial state, even though the phase process is periodic.

\subsection{Connection to the Occupation-Measure Formulation}

Finally, consider any invariant occupation measure $\nu\in\mathcal{D}$ with finite AoI cost. The Bellman optimality equation implies
\begin{align*}
    g_\lambda+V^\lambda(s)
    \leq c_\lambda(s,P)
    +\sum_{s'\in\mathcal{S}}
    Q(s'\mid s,P)V^\lambda(s')
\end{align*}
for every state-action pair $(s,P)$. Since $V^\lambda$ grows at most linearly with the AoI, it is integrable under $\nu$. Integrating the preceding inequality and applying the invariant balance equations gives
\begin{equation*}
    g_\lambda\leq C_A(\nu)+\lambda C_P(\nu).
\end{equation*}

On the other hand, a stationary deterministic policy attaining the Bellman minimum has a unique invariant occupation measure $\nu_\lambda$ with finite AoI cost. Integrating the Bellman equality under this occupation measure yields
\begin{equation*}
    g_\lambda=C_A(\nu_\lambda)+\lambda C_P(\nu_\lambda).
\end{equation*}
Consequently,
\begin{equation*}
    g_\lambda=\min_{\nu\in\mathcal{D}}
    \left\{C_A(\nu)+\lambda C_P(\nu)\right\}.
\end{equation*}
This establishes the connection between the average-cost optimality equation and the occupation-measure formulation used in Appendix~\ref{app:cmdp_stationary_policy}. \hfill$\square$

\section{Proof of Lemma~\ref{lemma:general_transmission_structure}}
\label{app:general_transmission_structure}
Fix $\lambda>0$ and a state $(r,a)\in\mathcal{S}$. Recall from \eqref{eq:statewise_power_optimization} that an optimal transmit-power decision maximizes the expected reduction in future cost minus the associated power cost. For notational convenience, define
\begin{equation*}
    F_{r,a}^\lambda(P)
    :=\Delta_{r^+}^\lambda(a)p_r(P)-\lambda P,
    \quad P\in[0,P_{\max}].
\end{equation*}
Since $p_r(0)=0$, remaining silent yields $F_{r,a}^\lambda(0)=0$. Therefore, a positive transmit power strictly outperforms silence if and only if it yields a strictly positive value of $F_{r,a}^\lambda(P)$.

\subsection{Characterization of the Transmission Decision}

Consider first a serviceable phase $r$. Under the Nakagami-$m$ reliability model, $p_r(P)>0$ for every $P>0$. For any positive feasible transmit power, we can rewrite the objective as
\begin{equation*}
    F_{r,a}^\lambda(P)
    =p_r(P)\left(
        \Delta_{r^+}^\lambda(a)
        -\lambda\frac{P}{p_r(P)}
    \right).
\end{equation*}
Since $p_r(P)>0$, the sign of $F_{r,a}^\lambda(P)$ is determined by the expression inside the parentheses. In particular,
\begin{equation*}
    F_{r,a}^\lambda(P)>0
    \quad\Longleftrightarrow\quad
    \Delta_{r^+}^\lambda(a)>
    \lambda\frac{P}{p_r(P)}.
\end{equation*}

Recall that $\tau_r=\min_{0<P\leq P_{\max}}P/p_r(P)$. The minimum is attained because $P/p_r(P)$ is continuous on $(0,P_{\max}]$ and diverges as $P\downarrow 0$. Let $P_r^{\mathrm{eff}}$ denote a power level attaining this minimum, i.e.,
\begin{equation*}
    P_r^{\mathrm{eff}}
    \in\argmin_{0<P\leq P_{\max}}
    \frac{P}{p_r(P)}.
\end{equation*}
We distinguish three cases according to the relationship between $\Delta_{r^+}^\lambda(a)$ and $\lambda\tau_r$.

\noindent\textit{Case 1: $\Delta_{r^+}^\lambda(a)<\lambda\tau_r$.}
For every $P>0$, we have
\begin{equation*}
    \Delta_{r^+}^\lambda(a)
    <\lambda\tau_r
    \leq\lambda\frac{P}{p_r(P)}.
\end{equation*}
Consequently, $F_{r,a}^\lambda(P)<0$ for every positive transmit power. Since $F_{r,a}^\lambda(0)=0$, silence is the unique optimal action.

\noindent\textit{Case 2: $\Delta_{r^+}^\lambda(a)=\lambda\tau_r$.}
For every $P>0$, we have
\begin{equation*}
    \Delta_{r^+}^\lambda(a)
    \leq\lambda\frac{P}{p_r(P)},
\end{equation*}
which implies $F_{r,a}^\lambda(P)\leq 0$. Thus, silence remains optimal. Moreover, since $P_r^{\mathrm{eff}}$ attains the minimum defining $\tau_r$,
\begin{align*}
    F_{r,a}^\lambda(P_r^{\mathrm{eff}})
    &=p_r(P_r^{\mathrm{eff}})
    \left(
        \Delta_{r^+}^\lambda(a)-\lambda\tau_r
    \right)=0.
\end{align*}
Hence, silence and the efficiency-maximizing positive power are both optimal at equality.

\noindent\textit{Case 3: $\Delta_{r^+}^\lambda(a)>\lambda\tau_r$.}
Evaluating the objective at $P_r^{\mathrm{eff}}$ gives
\begin{equation*}
    F_{r,a}^\lambda(P_r^{\mathrm{eff}})
    =p_r(P_r^{\mathrm{eff}})
    \left(
        \Delta_{r^+}^\lambda(a)-\lambda\tau_r
    \right)>0.
\end{equation*}
Since remaining silent yields zero objective value, silence cannot be optimal. Therefore, every optimal action must be strictly positive.

Combining the three cases establishes the claimed characterization of the optimal transmission decision.

\subsection{Existence and Finiteness of the Age Threshold}

By Lemma~\ref{lemma:value_monotonicity}, the update value satisfies
\begin{equation*}
    \Delta_{r^+}^\lambda(a+1)
    \geq\Delta_{r^+}^\lambda(a)+1.
\end{equation*}
Thus, $\Delta_{r^+}^\lambda(a)$ is strictly increasing in the AoI. Since $\lambda\tau_r$ does not depend on $a$, the set of AoI states for which transmission strictly outperforms silence is an upper interval of the positive integers.

Furthermore, Lemma~\ref{lemma:value_monotonicity} gives $\Delta_{r^+}^\lambda(a)\geq a$ for every $a\geq 1$. Therefore, for any integer $a>\lambda\tau_r$,
\begin{equation*}
    \Delta_{r^+}^\lambda(a)
    \geq a>\lambda\tau_r.
\end{equation*}
Since $\tau_r<\infty$ for every serviceable phase, the set
\begin{equation*}
    \left\{
        a\in\{1,2,\ldots\}:
        \Delta_{r^+}^\lambda(a)>\lambda\tau_r
    \right\}
\end{equation*}
is nonempty. Consequently, its smallest element,
\begin{equation*}
    a_r^\lambda:=\min\left\{
        a\geq 1:\Delta_{r^+}^\lambda(a)>\lambda\tau_r
    \right\},
\end{equation*}
is well defined and finite.

In particular, setting $a=\lfloor\lambda\tau_r\rfloor+1$ yields
\begin{equation*}
    \Delta_{r^+}^\lambda(a)
    \geq\lfloor\lambda\tau_r\rfloor+1
    >\lambda\tau_r.
\end{equation*}
Hence, the age threshold satisfies
\begin{equation*}
    a_r^\lambda
    \leq\lfloor\lambda\tau_r\rfloor+1.
\end{equation*}

By the definition of $a_r^\lambda$, we have $\Delta_{r^+}^\lambda(a)\leq\lambda\tau_r$ whenever $a<a_r^\lambda$. Conversely, monotonicity of $\Delta_{r^+}^\lambda(a)$ implies that $\Delta_{r^+}^\lambda(a)>\lambda\tau_r$ for every $a\geq a_r^\lambda$. The characterization established above therefore implies that silence is optimal below the threshold, whereas every optimal action is positive at or above the threshold.

Finally, consider an unavailable phase $r$. Since $p_r(P)=0$ for every feasible transmit power, the state-wise objective reduces to $F_{r,a}^\lambda(P)=-\lambda P$. Because $\lambda>0$, this objective is uniquely maximized at $P=0$, regardless of the current AoI. This completes the proof. \hfill$\square$

\section{Proof of Theorem~\ref{theorem:nakagami_power_rule}}
\label{app:nakagami_power_rule}
Fix $\lambda>0$ and a state $(r,a)$ in a serviceable phase $r$. For notational convenience, let $D:=\Delta_{r^+}^\lambda(a)$ and define
\begin{equation*}
    F(P):=Dp_r(P)-\lambda P,
    \quad P\in[0,P_{\max}].
\end{equation*}
By Lemma~\ref{lemma:general_transmission_structure}, silence is optimal if $D\leq\lambda\tau_r$, whereas every optimal action is positive if $D>\lambda\tau_r$. We first characterize the efficiency threshold $\tau_r$ and then derive the optimal positive transmit power.

\subsection{Characterization of the Efficiency-Maximizing Power}

Under the Nakagami-$m$ reliability model, $p_r(P)=Q_m(\kappa_r/P)$ for $P>0$. Introducing the change of variable $x=\kappa_r/P$, we obtain
\begin{equation*}
    \frac{p_r(P)}{P}
    =\frac{xQ_m(x)}{\kappa_r}.
\end{equation*}
Therefore, maximizing the success probability per unit of transmit power is equivalent to maximizing $h_m(x):=xQ_m(x)$ over $x>0$.

Differentiating $Q_m(x)$ gives
\begin{align*}
    Q_m'(x)
    &=e^{-x}\left(
        \sum_{i=1}^{m-1}\frac{x^{i-1}}{(i-1)!}
        -\sum_{i=0}^{m-1}\frac{x^i}{i!}
    \right)
    =-\frac{x^{m-1}e^{-x}}{(m-1)!}.
\end{align*}
Consequently, the derivative of $h_m(x)$ is
\begin{align*}
    h_m'(x)
    =Q_m(x)+xQ_m'(x)
    =e^{-x}\left(
        \sum_{i=0}^{m-1}\frac{x^i}{i!}
        -\frac{x^m}{(m-1)!}
    \right).
\end{align*}
Thus, the stationary points of $h_m(x)$ satisfy
\begin{equation*}
    \sum_{i=0}^{m-1}\frac{x^i}{i!}
    =\frac{x^m}{(m-1)!},
\end{equation*}
which is precisely \eqref{eq:xm_threshold_equation}.

To establish the uniqueness of the positive solution, define
\begin{equation*}
    R_m(x):=
    \frac{(m-1)!}{x^m}
    \sum_{i=0}^{m-1}\frac{x^i}{i!}
    =\sum_{i=0}^{m-1}
    \frac{(m-1)!}{i!}x^{i-m}.
\end{equation*}
Since $i-m<0$ for every $i\in\{0,\ldots,m-1\}$, each summand is strictly decreasing on $(0,\infty)$. Hence, $R_m(x)$ is continuous and strictly decreasing, with
\begin{equation*}
    \lim_{x\downarrow 0}R_m(x)=+\infty,
    \qquad
    \lim_{x\to\infty}R_m(x)=0.
\end{equation*}
It follows that there exists a unique positive solution $x_m^\star$ to $R_m(x)=1$.

Moreover, the derivative of $h_m(x)$ can be written as
\begin{equation*}
    h_m'(x)=
    \frac{x^me^{-x}}{(m-1)!}
    \bigl(R_m(x)-1\bigr).
\end{equation*}
Therefore, $h_m'(x)>0$ for $x<x_m^\star$ and $h_m'(x)<0$ for $x>x_m^\star$. This establishes that $x_m^\star$ is the unique global maximizer of $h_m(x)$ over $x>0$.

We also note that $x_m^\star<m+1$. Indeed, at $x=m+1$, the terms $x^i/i!$ are increasing in $i$ for $i=0,\ldots,m-1$, so
\begin{equation*}
    \sum_{i=0}^{m-1}\frac{x^i}{i!}
    \leq m\frac{x^{m-1}}{(m-1)!}
    <\frac{x^m}{(m-1)!}.
\end{equation*}
Thus, $R_m(m+1)<1$, and the strict monotonicity of $R_m$ implies $x_m^\star<m+1$.

Returning to the transmit-power variable, the unique unconstrained efficiency-maximizing power is
\begin{equation*}
    P_{r,\mathrm{th}}=\frac{\kappa_r}{x_m^\star}.
\end{equation*}
Since $x=\kappa_r/P$ is strictly decreasing in $P$, the efficiency $p_r(P)/P$ is strictly increasing for $0<P<P_{r,\mathrm{th}}$ and strictly decreasing for $P>P_{r,\mathrm{th}}$.

Consequently, under the peak-power constraint, the unique efficiency-maximizing power is
\begin{equation*}
    P_r^{\mathrm{eff}}
    =\min\{P_{r,\mathrm{th}},P_{\max}\}.
\end{equation*}
Recalling the definition of $\tau_r$, we obtain
\begin{equation*}
    \tau_r=
    \begin{cases}
        \displaystyle
        \frac{\kappa_r}{x_m^\star Q_m(x_m^\star)},
        & P_{r,\mathrm{th}}\leq P_{\max},\\[1em]
        \displaystyle
        \frac{P_{\max}}{p_r(P_{\max})},
        & P_{r,\mathrm{th}}>P_{\max}.
    \end{cases}
\end{equation*}

\subsection{Stationary Points of the State-Wise Objective}

We next characterize the optimal positive transmit power when $D>\lambda\tau_r$. For $P>0$, differentiating the success probability gives
\begin{align*}
    p_r'(P)
    =Q_m'\left(\frac{\kappa_r}{P}\right)
    \left(-\frac{\kappa_r}{P^2}\right)
    =\frac{\kappa_r^m}
    {(m-1)!P^{m+1}}
    e^{-\kappa_r/P}.
\end{align*}
Differentiating once more yields
\begin{equation}
    p_r''(P)=
    \frac{\kappa_r^m e^{-\kappa_r/P}}
    {(m-1)!P^{m+3}}
    \bigl(\kappa_r-(m+1)P\bigr).
    \label{eq:app_nakagami_second_derivative}
\end{equation}
It follows that $p_r(P)$ is strictly convex for $0<P<\kappa_r/(m+1)$ and strictly concave for $P>\kappa_r/(m+1)$. In particular, $p_r'(P)$ is strictly increasing up to $P=\kappa_r/(m+1)$ and strictly decreasing thereafter.

The first-order condition for an interior stationary point of $F(P)$ is
\begin{equation*}
    F'(P)=Dp_r'(P)-\lambda=0.
\end{equation*}
Substituting the expression for $p_r'(P)$ gives
\begin{equation*}
    \frac{D\kappa_r^m}
    {(m-1)!P^{m+1}}
    e^{-\kappa_r/P}
    =\lambda.
\end{equation*}
Using the change of variable $x=\kappa_r/P$, this equation becomes
\begin{equation*}
    x^{m+1}e^{-x}
    =\frac{\lambda(m-1)!\kappa_r}{D}.
\end{equation*}
Taking the $(m+1)$th root of both sides and rearranging, we obtain
\begin{equation*}
    -\frac{x}{m+1}e^{-x/(m+1)}
    =-\frac{1}{m+1}
    \left(
        \frac{\lambda(m-1)!\kappa_r}{D}
    \right)^{\frac{1}{m+1}}.
\end{equation*}
Define
\begin{equation*}
    \xi:=
    \frac{1}{m+1}
    \left(
        \frac{\lambda(m-1)!\kappa_r}{D}
    \right)^{\frac{1}{m+1}}.
\end{equation*}
By the defining identity $W(z)e^{W(z)}=z$ of the Lambert $W$ function, the positive stationary powers are given by
\begin{equation*}
    P_j=-\frac{\kappa_r}{(m+1)W_j(-\xi)},
    \quad j\in\{0,-1\},
\end{equation*}
whenever the corresponding real branches exist.

For $0<\xi<1/e$, the principal branch satisfies $-1<W_0(-\xi)<0$, whereas the lower branch satisfies $W_{-1}(-\xi)<-1$. Therefore,
\begin{equation*}
    0<P_{-1}<\frac{\kappa_r}{m+1}<P_0.
\end{equation*}
Since $F''(P)=Dp_r''(P)$, \eqref{eq:app_nakagami_second_derivative} implies that $P_{-1}$ is a strict local minimum and $P_0$ is a strict local maximum of $F(P)$. Thus, the principal branch $W_0$ yields the positive local maximizer
\begin{equation*}
    \widetilde P_\lambda(r,a)
    =-\frac{\kappa_r}{(m+1)W_0(-\xi)}.
\end{equation*}

\subsection{Case A: Feasible Efficiency-Maximizing Power}

Suppose that $P_{r,\mathrm{th}}\leq P_{\max}$. In this case, we have $\tau_r=P_{r,\mathrm{th}}/p_r(P_{r,\mathrm{th}})$. If $D\leq\lambda\tau_r$, Lemma~\ref{lemma:general_transmission_structure} establishes that silence is optimal.
Now suppose that $D>\lambda\tau_r$. Evaluating $F(P)$ at the efficiency-maximizing power gives
\begin{align*}
    F(P_{r,\mathrm{th}})
    =Dp_r(P_{r,\mathrm{th}})
    -\lambda P_{r,\mathrm{th}}
    =p_r(P_{r,\mathrm{th}})
    (D-\lambda\tau_r)>0.
\end{align*}
Since $P_{r,\mathrm{th}}$ maximizes $p_r(P)/P$ over positive powers, its first-order condition is
\begin{equation*}
    P_{r,\mathrm{th}}p_r'(P_{r,\mathrm{th}})
    =p_r(P_{r,\mathrm{th}}).
\end{equation*}
Consequently,
\begin{align*}
    F'(P_{r,\mathrm{th}})
    =D\frac{p_r(P_{r,\mathrm{th}})}
    {P_{r,\mathrm{th}}}-\lambda
    =\frac{D}{\tau_r}-\lambda>0.
\end{align*}
Furthermore, since $x_m^\star<m+1$, we have
\begin{equation*}
    P_{r,\mathrm{th}}
    =\frac{\kappa_r}{x_m^\star}
    >\frac{\kappa_r}{m+1}.
\end{equation*}
Thus, $P_{r,\mathrm{th}}$ lies in the strictly concave region of $F(P)$.

As established above, $p_r'(P)$ first increases and then decreases, with $p_r'(P)\to 0$ as either $P\downarrow 0$ or $P\to\infty$. Since $F'(P_{r,\mathrm{th}})>0$, the equation $F'(P)=0$ has exactly two positive solutions. Equivalently, the Lambert $W$ argument satisfies $-\xi\in(-1/e,0)$, so both real branches are well defined.

The smaller stationary power corresponds to a strict local minimum, whereas the larger stationary power $\widetilde P_\lambda(r,a)$ corresponds to a strict local maximum. Since $F'(P_{r,\mathrm{th}})>0$ and $F$ is strictly concave for $P>\kappa_r/(m+1)$, we further obtain
\begin{equation*}
    \widetilde P_\lambda(r,a)>P_{r,\mathrm{th}}.
\end{equation*}

The objective $F(P)$ decreases from $F(0)=0$ to its local minimum, increases up to $\widetilde P_\lambda(r,a)$, and then decreases thereafter. Since $F(P_{r,\mathrm{th}})>0$, the local maximum at $\widetilde P_\lambda(r,a)$ is also the unique global maximizer over $P\geq 0$.

Under the peak-power constraint, if $\widetilde P_\lambda(r,a)\leq P_{\max}$, this maximizer is feasible. Otherwise, since $P_{\max}\geq P_{r,\mathrm{th}}$ and $F(P)$ is increasing between $P_{r,\mathrm{th}}$ and $\widetilde P_\lambda(r,a)$, the constrained global maximum is attained at $P_{\max}$. Therefore, the optimal action when $D>\lambda\tau_r$ is
\begin{equation*}
    P_\lambda^\star(r,a)
    =\min\{P_{\max},\widetilde P_\lambda(r,a)\}.
\end{equation*}
This establishes the optimal power-control rule in Case A.

\subsection{Case B: Infeasible Efficiency-Maximizing Power}

Suppose that $P_{r,\mathrm{th}}>P_{\max}$. Since $p_r(P)/P$ is strictly increasing for $0<P<P_{r,\mathrm{th}}$, its maximum over the feasible positive powers is attained at $P_{\max}$. Thus,
\begin{equation*}
    \tau_r=\frac{P_{\max}}{p_r(P_{\max})}.
\end{equation*}
If $D\leq\lambda\tau_r$, silence is optimal by Lemma~\ref{lemma:general_transmission_structure}.

Now suppose that $D>\lambda\tau_r$. Then,
\begin{equation*}
    F(P_{\max})
    =p_r(P_{\max})(D-\lambda\tau_r)>0.
\end{equation*}
For any $0<P<P_{\max}$, the strict monotonicity of $p_r(P)/P$ gives
\begin{equation*}
    \frac{p_r(P)}{P}
    <\frac{p_r(P_{\max})}{P_{\max}}.
\end{equation*}
Consequently,
\begin{align*}
    F(P)
    &=P\left(D\frac{p_r(P)}{P}-\lambda\right)
    <P\left(
        D\frac{p_r(P_{\max})}{P_{\max}}
        -\lambda
    \right)\\
    &=\frac{P}{P_{\max}}F(P_{\max})
    <F(P_{\max}),
\end{align*}
where the last inequality follows from $P<P_{\max}$ and $F(P_{\max})>0$. Hence, $P_{\max}$ strictly outperforms every other feasible action and is the unique optimal action when $D>\lambda\tau_r$.
This establishes the on-off power-control structure in Case B.

\subsection{Optimal Actions at the Transmission Threshold}

Finally, consider the equality case $D=\lambda\tau_r$. For any positive feasible power,
\begin{equation*}
    F(P)=\lambda p_r(P)
    \left(\tau_r-\frac{P}{p_r(P)}\right)
    \leq 0.
\end{equation*}
Equality holds at the unique feasible efficiency-maximizing power $P_r^{\mathrm{eff}}=\min\{P_{r,\mathrm{th}},P_{\max}\}$. Since $F(0)=0$, both $P=0$ and $P=P_r^{\mathrm{eff}}$ are optimal. This completes the proof. \hfill$\square$

\section{Multiplier Selection and Policy Recovery}
\label{app:multiplier_policy_recovery}
We establish the monotonicity of the average transmit power with respect to the Lagrange multiplier and characterize the recovery of an optimal stationary randomized policy for the constrained problem.

\subsection{Concavity of the Dual Function and Power Monotonicity}

By the occupation-measure characterization established in Appendix~\ref{app:average_cost_bellman}, the optimal average Lagrangian cost is
\begin{equation*}
    g_\lambda=\min_{\nu\in\mathcal{D}}
    \{C_A(\nu)+\lambda C_P(\nu)\}.
\end{equation*}
Hence, $g_\lambda$ is the pointwise infimum of affine functions of $\lambda$ and is therefore concave. Since subtracting the affine function $\lambda P_{\mathrm{avg}}$ preserves concavity, the dual function $d(\lambda)=g_\lambda-\lambda P_{\mathrm{avg}}$ is also concave.

Let $\pi_\lambda$ denote a stationary deterministic policy attaining the Bellman minimum for a given multiplier $\lambda$. By Appendix~\ref{app:average_cost_bellman}, its average AoI and transmit power exist, and
\begin{equation*}
    g_\lambda
    =\bar A_{\pi_\lambda}
    +\lambda\bar P_{\pi_\lambda}.
\end{equation*}
For any other multiplier $\lambda'\geq 0$, the optimality of $g_{\lambda'}$ implies
\begin{align*}
    g_{\lambda'}
    &\leq\bar A_{\pi_\lambda}
    +\lambda'\bar P_{\pi_\lambda}
    =g_\lambda
    +(\lambda'-\lambda)\bar P_{\pi_\lambda}.
\end{align*}
Subtracting $\lambda'P_{\mathrm{avg}}$ from both sides gives
\begin{equation}
\begin{aligned}
    d(\lambda')
    \leq d(\lambda)
    +(\lambda'-\lambda)
    (\bar P_{\pi_\lambda}-P_{\mathrm{avg}}).
\end{aligned}
\label{eq:app_dual_supergradient}
\end{equation}
Thus, $\bar P_{\pi_\lambda}-P_{\mathrm{avg}}$ is a supergradient of the concave dual function at $\lambda$.

We next establish the monotonicity of the induced average transmit power. Consider two multipliers $0\leq\lambda_1<\lambda_2$ and their corresponding optimal policies $\pi_{\lambda_1}$ and $\pi_{\lambda_2}$. Optimality of $\pi_{\lambda_1}$ for the fixed-$\lambda_1$ problem gives
\begin{equation*}
    \bar A_{\pi_{\lambda_1}}
    +\lambda_1\bar P_{\pi_{\lambda_1}}
    \leq
    \bar A_{\pi_{\lambda_2}}
    +\lambda_1\bar P_{\pi_{\lambda_2}}.
\end{equation*}
Similarly, optimality of $\pi_{\lambda_2}$ gives
\begin{equation*}
    \bar A_{\pi_{\lambda_2}}
    +\lambda_2\bar P_{\pi_{\lambda_2}}
    \leq
    \bar A_{\pi_{\lambda_1}}
    +\lambda_2\bar P_{\pi_{\lambda_1}}.
\end{equation*}
Adding these inequalities and canceling the average-AoI terms yields
\begin{equation*}
    (\lambda_2-\lambda_1)
    (\bar P_{\pi_{\lambda_2}}
    -\bar P_{\pi_{\lambda_1}})
    \leq 0.
\end{equation*}
Since $\lambda_2-\lambda_1>0$, it follows that
\begin{equation*}
    \bar P_{\pi_{\lambda_2}}
    \leq\bar P_{\pi_{\lambda_1}}.
\end{equation*}
Hence, the induced average transmit power is nonincreasing in the Lagrange multiplier.

\subsection{Multiplier Search}

The supergradient characterization in \eqref{eq:app_dual_supergradient} provides a search direction for the Lagrange multiplier. If $\bar P_{\pi_\lambda}>P_{\mathrm{avg}}$, no multiplier strictly smaller than $\lambda$ can maximize $d$. Conversely, if $\bar P_{\pi_\lambda}<P_{\mathrm{avg}}$, no multiplier strictly larger than $\lambda$ can maximize $d$.

A finite upper endpoint for the multiplier search can always be obtained from the strictly feasible policy constructed in Appendix~\ref{app:cmdp_stationary_policy}. Let $\mu_0$ denote such a policy, with $\bar A_{\mu_0}<\infty$ and $\bar P_{\mu_0}<P_{\mathrm{avg}}$. By Lagrangian optimality,
\begin{equation*}
    \bar A_{\pi_\lambda}
    +\lambda\bar P_{\pi_\lambda}
    \leq\bar A_{\mu_0}
    +\lambda\bar P_{\mu_0}.
\end{equation*}
Since $\bar A_{\pi_\lambda}\geq 1$, for $\lambda>0$ we obtain
\begin{equation*}
    \bar P_{\pi_\lambda}
    \leq\bar P_{\mu_0}
    +\frac{\bar A_{\mu_0}-1}{\lambda}.
\end{equation*}
Consequently, $\bar P_{\pi_\lambda}<P_{\mathrm{avg}}$ for all sufficiently large $\lambda$. Together with the nonnegativity of $\lambda$, this provides a finite search interval containing a dual-optimal multiplier.

If $\bar P_{\pi_0}\leq P_{\mathrm{avg}}$, the unconstrained AoI-optimal policy is feasible, and $\lambda^\star=0$ is dual optimal. Otherwise, the monotonicity of $\bar P_{\pi_\lambda}$ enables bisection over the multiplier interval to locate a dual-optimal multiplier to a prescribed numerical accuracy.

Importantly, the average transmit power induced by a deterministic policy may exhibit discontinuities as the multiplier varies. Therefore, bisection need not produce a deterministic policy whose average power exactly equals $P_{\mathrm{avg}}$.

\subsection{Existence of Bracketing Optimal Policies}

Consider a dual-optimal multiplier $\lambda^\star>0$. For any $\lambda<\lambda^\star$, \eqref{eq:app_dual_supergradient} and the optimality of $\lambda^\star$ imply
\begin{equation*}
    0\leq d(\lambda^\star)-d(\lambda)
    \leq(\lambda^\star-\lambda)
    (\bar P_{\pi_\lambda}-P_{\mathrm{avg}}).
\end{equation*}
Hence, $\bar P_{\pi_\lambda}\geq P_{\mathrm{avg}}$. Similarly, for any $\lambda>\lambda^\star$, we obtain $\bar P_{\pi_\lambda}\leq P_{\mathrm{avg}}$.

Choose two sequences of multipliers $\{\lambda_n^-\}$ and $\{\lambda_n^+\}$ such that $\lambda_n^-\uparrow\lambda^\star$ and $\lambda_n^+\downarrow\lambda^\star$. For each multiplier, select a stationary deterministic policy attaining the Bellman minimum. Let $\nu_n^-$ and $\nu_n^+$ denote the respective invariant occupation measures. By the preceding inequalities,
\begin{equation*}
    C_P(\nu_n^-)\geq P_{\mathrm{avg}},
    \qquad
    C_P(\nu_n^+)\leq P_{\mathrm{avg}}.
\end{equation*}

We show that each sequence admits a limiting invariant occupation measure optimal for the fixed-$\lambda^\star$ problem. Since the power cost is bounded by $P_{\max}$, the occupation-measure representation of $g_\lambda$ implies
\begin{equation*}
    |g_{\lambda'}-g_\lambda|
    \leq P_{\max}|\lambda'-\lambda|.
\end{equation*}
Thus, $g_\lambda$ is continuous in $\lambda$.

For either multiplier sequence, denoted generically by $\{\lambda_n\}$, its invariant occupation measures $\{\nu_n\}$ satisfy
\begin{equation*}
    C_A(\nu_n)+\lambda_n C_P(\nu_n)
    =g_{\lambda_n}.
\end{equation*}
Since $\lambda_n\to\lambda^\star$ and $C_P(\nu_n)$ is uniformly bounded, the AoI costs $C_A(\nu_n)$ are uniformly bounded. The tightness argument in Appendix~\ref{app:cmdp_stationary_policy} therefore yields a weakly convergent subsequence with limit $\nu$. The invariant balance equations are preserved under weak convergence, and hence $\nu\in\mathcal{D}$.

By continuity of the power cost, lower semicontinuity of the AoI cost, and continuity of $g_\lambda$,
\begin{align*}
    C_A(\nu)+\lambda^\star C_P(\nu)
    &\leq\liminf_{n\to\infty}
    \{C_A(\nu_n)+\lambda_n C_P(\nu_n)\}
    =g_{\lambda^\star}.
\end{align*}
The reverse inequality follows from the definition of $g_{\lambda^\star}$. Thus, $\nu$ is an optimal invariant occupation measure for the fixed-$\lambda^\star$ problem.

Furthermore, since the policies inducing $\nu_n$ are deterministic, compactness of the action space and countability of the state space allow us to extract a further diagonal subsequence along which the selected actions converge at every state. The limiting occupation measure is consequently concentrated on a single action at each state with positive invariant probability. Since it is Lagrangian optimal, these actions attain the Bellman minimum almost everywhere with respect to its state marginal. Choosing Bellman-minimizing actions at the remaining states yields a stationary deterministic policy realizing $\nu$, as established in Appendix~\ref{app:average_cost_bellman}.

Applying this argument to both multiplier sequences yields two stationary deterministic policies $\pi_H$ and $\pi_L$, optimal for the fixed-$\lambda^\star$ problem, whose average powers satisfy
\begin{equation*}
    \bar P_{\pi_H}\geq P_{\mathrm{avg}}
    \geq\bar P_{\pi_L}.
\end{equation*}
If either inequality holds with equality, the corresponding deterministic policy satisfies the complementary slackness condition and is optimal for the constrained problem.

For the boundary case $\lambda^\star=0$, the same argument using a sequence $\lambda_n^+\downarrow 0$ establishes the existence of a feasible deterministic policy optimal for the fixed-$\lambda^\star$ problem.

\subsection{Recovery of a Stationary Randomized Policy}

Suppose that $\lambda^\star>0$ and that the two Lagrangian-optimal deterministic policies satisfy $\bar P_{\pi_L}<P_{\mathrm{avg}}<\bar P_{\pi_H}$. Let $\nu_L$ and $\nu_H$ denote their invariant occupation measures, respectively.

Define the mixing coefficient
\begin{equation*}
    \omega:=
    \frac{P_{\mathrm{avg}}-\bar P_{\pi_L}}
    {\bar P_{\pi_H}-\bar P_{\pi_L}}
    \in(0,1),
\end{equation*}
and construct the occupation measure
\begin{equation}
    \nu^\star
    :=\omega\nu_H+(1-\omega)\nu_L.
    \label{eq:app_policy_recovery_mixture}
\end{equation}
Since $\mathcal{D}$ is convex, $\nu^\star$ satisfies the invariant occupation-measure balance equations. Moreover, by linearity of the power cost,
\begin{align*}
    C_P(\nu^\star)
    &=\omega\bar P_{\pi_H}
    +(1-\omega)\bar P_{\pi_L}
    =P_{\mathrm{avg}}.
\end{align*}
Thus, the constructed occupation measure satisfies the average-power constraint with equality.

Since both $\nu_H$ and $\nu_L$ are optimal for the fixed-$\lambda^\star$ problem, we have
\begin{align*}
    C_A(\nu^\star)+\lambda^\star C_P(\nu^\star)
    &=\omega g_{\lambda^\star}
    +(1-\omega)g_{\lambda^\star}\\
    &=g_{\lambda^\star}.
\end{align*}
Using $C_P(\nu^\star)=P_{\mathrm{avg}}$ and strong duality, we obtain
\begin{equation*}
    C_A(\nu^\star)
    =g_{\lambda^\star}-\lambda^\star P_{\mathrm{avg}}
    =\bar A^\star.
\end{equation*}

To realize the occupation measure in \eqref{eq:app_policy_recovery_mixture}, let $\nu_{H,S}$ and $\nu_{L,S}$ denote the state marginals of $\nu_H$ and $\nu_L$, respectively. At each state $s$ with positive invariant probability under $\nu^\star$, define the stationary randomized policy
\begin{equation}
\begin{aligned}
    \mu^\star(\cdot\mid s)
    &=\omega_s\delta_{\pi_H(s)}(\cdot)
    +(1-\omega_s)\delta_{\pi_L(s)}(\cdot),
\end{aligned}
\label{eq:app_recovered_randomized_policy}
\end{equation}
where $\delta_P$ denotes the Dirac measure concentrated at power $P$, and
\begin{equation*}
    \omega_s:=
    \frac{\omega\nu_{H,S}(s)}
    {\omega\nu_{H,S}(s)+(1-\omega)\nu_{L,S}(s)}.
\end{equation*}
At states with zero invariant probability, choose any Bellman-minimizing action for $\lambda^\star$.

By construction, $\nu^\star$ is an invariant occupation measure of $\mu^\star$. Furthermore, $\mu^\star$ selects only Bellman-minimizing actions. The recurrence and invariant-cost realization results established in Appendix~\ref{app:average_cost_bellman} therefore imply
\begin{equation*}
    \bar P_{\mu^\star}=P_{\mathrm{avg}},
    \qquad
    \bar A_{\mu^\star}=\bar A^\star.
\end{equation*}
Hence, $\mu^\star$ is an optimal stationary randomized policy for \textnormal{(P1-CMDP)}. \hfill$\square$

\section{Proof of Proposition~\ref{prop:aoi_param_periodic}}
\label{app:aoi_param_periodic}
Fix an arbitrary parameter vector $\boldsymbol{\theta}\in\Theta_M$. For notational convenience, we suppress the dependence on $\boldsymbol{\theta}$ and write $q_r=q_r(\boldsymbol{\theta})$ and $\bar a_r=\bar a_r(\boldsymbol{\theta})$ throughout the proof.
Recall that the expected AoI evolves according to
\begin{equation*}
    a_{t+1}=1+q_{r(t)}a_t,
\end{equation*}
where $r(t)=t\bmod L$. We assume that the initial expected AoI is finite.

Iterating the recursion over the first period gives
\begin{align*}
    a_1&=1+q_0a_0,\\
    a_2&=1+q_1+q_1q_0a_0,\\
    a_3&=1+q_2+q_2q_1+q_2q_1q_0a_0.
\end{align*}
More generally, after $L$ slots, we obtain
\begin{equation*}
    a_L
    =\sum_{j=0}^{L-1}\prod_{i=j+1}^{L-1}q_i
    +\left(\prod_{i=0}^{L-1}q_i\right)a_0,
\end{equation*}
where an empty product is interpreted as one.

Define the constants
\begin{align*}
    C:=\sum_{j=0}^{L-1}\prod_{i=j+1}^{L-1}q_i,
    \qquad Q:=\prod_{i=0}^{L-1}q_i.
\end{align*}
Since the failure probabilities repeat every $L$ slots, the same recursion applies to every complete period. Hence,
\begin{equation}
    a_{(n+1)L}=C+Qa_{nL},
    \quad n=0,1,\ldots.
    \label{eq:app_periodic_affine_map}
\end{equation}
Under the condition $Q<1$, the affine mapping $x\mapsto C+Qx$ is a contraction and admits a unique fixed point $\bar a_0$ satisfying
\begin{equation*}
    \bar a_0=C+Q\bar a_0.
\end{equation*}
Solving this equation yields
\begin{equation*}
    \bar a_0
    =\frac{C}{1-Q}
    =\left(1-\prod_{i=0}^{L-1}q_i\right)^{-1}
        \sum_{j=0}^{L-1}\prod_{i=j+1}^{L-1}q_i,
\end{equation*}
which establishes \eqref{eq:param_periodic_a0}.

Subtracting the fixed-point equation from \eqref{eq:app_periodic_affine_map}, we obtain
\begin{equation*}
    a_{(n+1)L}-\bar a_0
    =Q(a_{nL}-\bar a_0).
\end{equation*}
Iterating this relation gives
\begin{equation*}
    a_{nL}-\bar a_0
    =Q^n(a_0-\bar a_0).
\end{equation*}
Since $0\leq Q<1$, it follows that $a_{nL}\to\bar a_0$ geometrically as $n\to\infty$, independently of the initial expected AoI.

We next establish convergence at every temporal phase. Starting from $\bar a_0$, define the remaining steady-state values recursively as
\begin{equation*}
    \bar a_{r+1}=1+q_r\bar a_r,
    \quad r=0,\ldots,L-1.
\end{equation*}
By the fixed-point property of $\bar a_0$, this recursion satisfies $\bar a_L=\bar a_0$. Thus, $\{\bar a_r\}_{r=0}^{L-1}$ forms a period-$L$ steady-state profile. Its uniqueness follows from the uniqueness of $\bar a_0$ and the deterministic recursion determining the remaining phase-wise values.

For any $r\in\{0,\ldots,L-1\}$, subtracting the steady-state recursion from the corresponding expected AoI recursion gives
\begin{align*}
    a_{nL+r}-\bar a_r
    &=\left(\prod_{i=0}^{r-1}q_i\right)
    (a_{nL}-\bar a_0)\\
    &=\left(\prod_{i=0}^{r-1}q_i\right)
    Q^n(a_0-\bar a_0).
\end{align*}
Since $q_i\in[0,1]$ for every phase, we have
\begin{equation*}
    |a_{nL+r}-\bar a_r|
    \leq Q^n|a_0-\bar a_0|.
\end{equation*}
Therefore, $a_{nL+r}\to\bar a_r$ for every $r=0,\ldots,L-1$.

Finally, we characterize the long-term average expected AoI. Over $N$ complete periods, the average expected AoI can be expressed as
\begin{align*}
    \frac{1}{NL}\sum_{t=0}^{NL-1}a_t
    &=\frac{1}{NL}\sum_{n=0}^{N-1}
    \sum_{r=0}^{L-1}a_{nL+r}\\
    &=\frac{1}{L}\sum_{r=0}^{L-1}
    \left(\frac{1}{N}\sum_{n=0}^{N-1}a_{nL+r}\right).
\end{align*}
Since $a_{nL+r}\to\bar a_r$ for every phase, Ces\`aro convergence implies
\begin{equation*}
    \lim_{N\to\infty}
    \frac{1}{N}\sum_{n=0}^{N-1}a_{nL+r}
    =\bar a_r.
\end{equation*}
Consequently,
\begin{equation*}
    \lim_{N\to\infty}
    \frac{1}{NL}\sum_{t=0}^{NL-1}a_t
    =\frac{1}{L}\sum_{r=0}^{L-1}\bar a_r.
\end{equation*}

Moreover, the geometric convergence established above implies that $\{a_t\}_{t\geq 0}$ is uniformly bounded. For an arbitrary time horizon $T=NL+\ell$, where $0\leq\ell<L$, the contribution of the remaining $\ell$ slots to the time average vanishes as $T\to\infty$. Therefore,
\begin{equation*}
    \lim_{T\to\infty}\frac{1}{T}
    \sum_{t=0}^{T-1}a_t
    =\frac{1}{L}\sum_{r=0}^{L-1}\bar a_r.
\end{equation*}
Restoring the dependence on $\boldsymbol{\theta}$ yields
\begin{equation*}
    \bar A_{L,M}(\boldsymbol{\theta})
    =\frac{1}{L}\sum_{r=0}^{L-1}
    \bar a_r(\boldsymbol{\theta}),
\end{equation*}
which establishes \eqref{eq:param_periodic_average_aoi}.

If $Q=1$, then $q_r=1$ for every phase because $q_r\in[0,1]$. In this case, the expected AoI evolves as $a_t=a_0+t$, and its long-term average diverges. This completes the proof. \hfill$\square$

\section{Proof of Theorem~\ref{theorem:power_slack_ratio}}
\label{app:power_slack_ratio}
For a success profile $\boldsymbol{\eta}\in[0,1]^L$, let $\bar A_L(\boldsymbol{\eta})$ denote the long-term average expected AoI under independent periodic Bernoulli successes with success probability $\eta_{r(t)}$ in slot $t$. Whenever at least one component of $\boldsymbol{\eta}$ is positive, Proposition~\ref{prop:aoi_param_periodic} ensures that $\bar A_L(\boldsymbol{\eta})$ is finite and independent of the initial AoI. We first establish a lower bound on $\bar A^\star$ using the full-power benchmark and then characterize the effect of independently thinning its successful updates.

\subsection{Full-Power Benchmark}

Consider an arbitrary feasible non-anticipative policy $\mu\in\mathcal{M}$ and couple its successful updates with those of the full-power benchmark using common i.i.d. random variables $U(t)\sim\mathrm{Unif}[0,1]$. Specifically, define their success indicators as
\begin{align*}
    I_\mu(t)
    &:=\mathbf{1}\{U(t)\leq p_{r(t)}(P(t))\},\\
    I_{\max}(t)
    &:=\mathbf{1}\{U(t)\leq p_{r(t)}(P_{\max})\}.
\end{align*}
Here, $U(t)$ is independent of the information available to the policy when selecting $P(t)$, so the coupled process preserves the conditional success probability of policy $\mu$.

Since $p_r(P)$ is nondecreasing in $P$ and $P(t)\leq P_{\max}$, we have
\begin{equation*}
    I_\mu(t)\leq I_{\max}(t),
    \quad t\geq 0.
\end{equation*}
Thus, every successful update under policy $\mu$ is also a successful update under the full-power benchmark.

Starting from the same initial AoI, their AoI dynamics are given by
\begin{align*}
    A_\mu(t+1)
    &=1+(1-I_\mu(t))A_\mu(t),\\
    A_{\max}(t+1)
    &=1+(1-I_{\max}(t))A_{\max}(t).
\end{align*}
By induction, $A_{\max}(t)\leq A_\mu(t)$ for all $t\geq 0$ on every sample path.

Taking expectations and long-term averages yields
\begin{equation*}
    \bar A_L(\boldsymbol{\eta}^{\max})
    \leq\bar A_\mu.
\end{equation*}
Since this inequality holds for every feasible policy $\mu$, taking the infimum over all feasible policies gives
\begin{equation}
    \bar A_L(\boldsymbol{\eta}^{\max})
    \leq\bar A^\star.
    \label{eq:app_full_power_benchmark}
\end{equation}
The full-power benchmark therefore provides a lower bound on the globally optimal average AoI, even when it violates the average-power constraint.

\subsection{AoI Increase under Independent Thinning}

Consider an arbitrary periodic success profile $\boldsymbol{\eta}\in[0,1]^L$ with at least one positive component. Let $I(t)$ denote its independent Bernoulli success indicator in slot $t$. For a thinning probability $\zeta\in(0,1]$, let $\{B(t)\}_{t\geq 0}$ be i.i.d. Bernoulli random variables with parameter $\zeta$, independent of the original success process. Define the thinned success indicators as
\begin{equation*}
    I_\zeta(t):=I(t)B(t).
\end{equation*}
The resulting success process consists of independent Bernoulli events with phase-dependent success probabilities $\zeta\eta_r$. Thus, its long-term average expected AoI is $\bar A_L(\zeta\boldsymbol{\eta})$.

We now compare the cumulative AoI of the original and thinned processes over a finite horizon of $T$ slots. Since their long-term average AoI values are independent of the initial AoI, we initialize both processes with AoI one.

For a realization of the original success process, partition the interval $[0,T)$ at every internal AoI reset time. Specifically, a successful transmission in slot $t$ creates a partition boundary at time $t+1$ whenever $0<t+1<T$. We also include the deterministic endpoints $0$ and $T$. Let $X_1,\ldots,X_N$ denote the lengths of the resulting intervals, where $N$ depends on the original success realization. By construction,
\begin{equation*}
    \sum_{i=1}^{N}X_i=T.
\end{equation*}

Within each interval of length $X_i$, the AoI takes the successive values $1,2,\ldots,X_i$. Therefore, the cumulative AoI of the original process over the finite horizon is exactly
\begin{equation}
    C_T
    :=\sum_{t=0}^{T-1}A(t)
    =\frac{1}{2}\sum_{i=1}^{N}(X_i^2+X_i).
    \label{eq:app_original_cumulative_aoi}
\end{equation}

Under independent thinning, each internal partition boundary is independently retained with probability $\zeta$ or removed with probability $1-\zeta$, while the deterministic endpoints $0$ and $T$ are always retained. Removing a boundary merges two adjacent original intervals. Thus, the thinned process partitions the original intervals into consecutive blocks.

Let $\mathcal{I}_1,\ldots,\mathcal{I}_K$ denote the resulting blocks of interval indices, and define their lengths as
\begin{equation*}
    Y_k:=\sum_{i\in\mathcal{I}_k}X_i,
    \quad k=1,\ldots,K.
\end{equation*}
Since the blocks form a partition of the original intervals,
\begin{equation*}
    \sum_{k=1}^{K}Y_k
    =\sum_{i=1}^{N}X_i=T.
\end{equation*}
The cumulative AoI of the thinned process is therefore
\begin{equation}
    C_T^\zeta
    :=\sum_{t=0}^{T-1}A_\zeta(t)
    =\frac{1}{2}\sum_{k=1}^{K}(Y_k^2+Y_k).
    \label{eq:app_thinned_cumulative_aoi}
\end{equation}

For each block $\mathcal{I}_k$, the Cauchy--Schwarz inequality gives
\begin{equation*}
    Y_k^2
    =\left(\sum_{i\in\mathcal{I}_k}X_i\right)^2
    \leq|\mathcal{I}_k|
    \sum_{i\in\mathcal{I}_k}X_i^2.
\end{equation*}
For each original interval $i$, let $B_i$ denote the number of original intervals in the block containing interval $i$. Summing the preceding inequality over all blocks gives
\begin{equation}
    \sum_{k=1}^{K}Y_k^2
    \leq\sum_{i=1}^{N}B_iX_i^2.
    \label{eq:app_thinning_cauchy_schwarz}
\end{equation}

We next bound the conditional expected block size $B_i$ given the original interval partition. Let $\mathcal{H}_T$ denote the information generated by the original success process over the finite horizon. Conditional on $\mathcal{H}_T$, the number of original intervals $N$ and their lengths $X_1,\ldots,X_N$ are fixed, while the thinning decisions remain independent.

Let $G_i^-$ and $G_i^+$ denote the numbers of consecutive original intervals merged into the block containing interval $i$ from the left and right, respectively. Then,
\begin{equation*}
    B_i=1+G_i^-+G_i^+.
\end{equation*}
For $1\leq j\leq i-1$, the event $G_i^-\geq j$ occurs if and only if the $j$ consecutive partition boundaries immediately to the left of interval $i$ are all removed. Consequently,
\begin{equation*}
    \mathbb{P}\{G_i^-\geq j\mid\mathcal{H}_T\}
    =(1-\zeta)^j.
\end{equation*}
Similarly, for $1\leq j\leq N-i$,
\begin{equation*}
    \mathbb{P}\{G_i^+\geq j\mid\mathcal{H}_T\}
    =(1-\zeta)^j.
\end{equation*}
Using the tail-sum representation of the expectation, we obtain
\begin{align*}
    \mathbb{E}[G_i^-\mid\mathcal{H}_T]
    =\sum_{j=1}^{i-1}(1-\zeta)^j
    \leq\frac{1-\zeta}{\zeta},
\end{align*}
and, similarly,
\begin{equation*}
    \mathbb{E}[G_i^+\mid\mathcal{H}_T]
    \leq\frac{1-\zeta}{\zeta}.
\end{equation*}
The expected size of the block containing any original interval is therefore bounded as
\begin{align}
    \mathbb{E}[B_i\mid\mathcal{H}_T]
    \leq1+2\frac{1-\zeta}{\zeta}
    =\frac{2-\zeta}{\zeta}.
    \label{eq:app_expected_thinning_block_size}
\end{align}
This bound holds for every original interval, including the intervals adjacent to the deterministic endpoints.

Taking the conditional expectation of \eqref{eq:app_thinning_cauchy_schwarz} and using \eqref{eq:app_expected_thinning_block_size}, we obtain
\begin{align*}
    \mathbb{E}\left[
        \sum_{k=1}^{K}Y_k^2
        \,\middle|\,\mathcal{H}_T
    \right]
    &\leq\sum_{i=1}^{N}X_i^2
    \mathbb{E}[B_i\mid\mathcal{H}_T]
    \leq\frac{2-\zeta}{\zeta}
    \sum_{i=1}^{N}X_i^2.
\end{align*}
Since the thinning operation preserves the total interval length, \eqref{eq:app_thinned_cumulative_aoi} yields
\begin{align*}
    \mathbb{E}[C_T^\zeta\mid\mathcal{H}_T]
    &\leq\frac{1}{2}
    \left(
        \frac{2-\zeta}{\zeta}
        \sum_{i=1}^{N}X_i^2+T
    \right)\\
    &\leq\frac{2-\zeta}{2\zeta}
    \left(\sum_{i=1}^{N}X_i^2+T\right)
    =\frac{2-\zeta}{\zeta}C_T,
\end{align*}
where the second inequality follows from $(2-\zeta)/\zeta\geq 1$, and the equality follows from \eqref{eq:app_original_cumulative_aoi}.

Taking the expectation with respect to the original success process and dividing by $T$ gives
\begin{equation*}
    \frac{1}{T}\sum_{t=0}^{T-1}
    \mathbb{E}[A_\zeta(t)]
    \leq\frac{2-\zeta}{\zeta}
    \frac{1}{T}\sum_{t=0}^{T-1}
    \mathbb{E}[A(t)].
\end{equation*}
This inequality holds for every finite time horizon $T$.

Since $\zeta>0$ and at least one component of $\boldsymbol{\eta}$ is positive, both the original and thinned processes have finite long-term average AoI by Proposition~\ref{prop:aoi_param_periodic}. Letting $T\to\infty$, we obtain
\begin{equation}
    \bar A_L(\zeta\boldsymbol{\eta})
    \leq\frac{2-\zeta}{\zeta}
    \bar A_L(\boldsymbol{\eta}).
    \label{eq:app_independent_thinning_bound}
\end{equation}
Importantly, this argument does not require the original inter-success times to be independent or identically distributed. Moreover, because the finite-horizon partition accounts exactly for the initial and terminal intervals, no separate asymptotic boundary-term argument is required.

\subsection{Approximation Guarantee}

Consider the randomized periodic policy that transmits with power $P_{\max}$ with probability $\sigma$ in every serviceable phase and remains silent otherwise, independently across slots. Its average transmit power is
\begin{equation*}
    \frac{1}{L}\sum_{r\in\mathcal{R}_{\mathrm{ser}}}
    \sigma P_{\max}
    =f_{\mathrm{s}}\sigma P_{\max}
    \leq P_{\mathrm{avg}}.
\end{equation*}
Since the policy also satisfies the peak-power constraint, it is feasible for \textnormal{(P1)}. Its phase-dependent success profile is $\boldsymbol{\eta}^\sigma=\sigma\boldsymbol{\eta}^{\max}$.

To relate this policy to \textnormal{(P1-LL)}, consider the corresponding phase-wise mean-power profile
\begin{equation*}
    \overline P_r^\sigma=
    \begin{cases}
        \sigma P_{\max},
        & r\in\mathcal{R}_{\mathrm{ser}},\\
        0,
        & r\notin\mathcal{R}_{\mathrm{ser}}.
    \end{cases}
\end{equation*}
By the definition of the concave envelope, for every serviceable phase,
\begin{align*}
    \widehat p_r(\overline P_r^\sigma)
    \geq\sigma p_r(P_{\max})
    +(1-\sigma)p_r(0)
    =\sigma\eta_r^{\max}.
\end{align*}
For unavailable phases, both success probabilities are zero. Consequently, the concave-envelope-achieving policy associated with this mean-power profile has a success probability no smaller than $\eta_r^\sigma$ in every phase. By the monotonicity of the expected AoI recursion with respect to the failure probabilities, its average AoI is no greater than $\bar A_L(\boldsymbol{\eta}^\sigma)$.

Since this mean-power profile is feasible for \textnormal{(P1-LL)}, we obtain
\begin{equation*}
    \bar A_{L,L}^\star
    \leq\bar A_L(\sigma\boldsymbol{\eta}^{\max}).
\end{equation*}
Applying the independent thinning bound in \eqref{eq:app_independent_thinning_bound} with $\zeta=\sigma$ and $\boldsymbol{\eta}=\boldsymbol{\eta}^{\max}$ gives
\begin{align*}
    \bar A_{L,L}^\star
    &\leq\bar A_L(\sigma\boldsymbol{\eta}^{\max})
    \leq\frac{2-\sigma}{\sigma}
    \bar A_L(\boldsymbol{\eta}^{\max})
    \leq\frac{2-\sigma}{\sigma}\bar A^\star,
\end{align*}
where the last inequality follows from \eqref{eq:app_full_power_benchmark}.

Since $\bar A^\star\geq 1$, dividing both sides by $\bar A^\star$ yields
\begin{equation*}
    \frac{\bar A_{L,L}^\star}{\bar A^\star}
    \leq\frac{2-\sigma}{\sigma}.
\end{equation*}
This completes the proof. \hfill$\square$

\section{Proof of Theorem~\ref{thm:slot_predictive_dpp}}
\label{app:slot_predictive_dpp}
We establish the performance guarantee by constructing a composite Lyapunov function that combines the quadratic virtual-queue potential with a centered finite-horizon value function. We first characterize the differential value function of the feasible benchmark policy and then derive a one-slot drift inequality for the receding-horizon policy.

\subsection{Differential Value Function of the Benchmark Policy}

Recall that the feasible benchmark policy independently transmits with power $P_{\max}$ with probability $\sigma$ in each serviceable phase and remains silent otherwise. Let its phase-dependent mean transmit power be
\begin{equation*}
    P_r^\sigma
    :=\sigma P_{\max}
    \mathbf{1}\{r\in\mathcal{R}_{\mathrm{ser}}\}.
\end{equation*}
Define the corresponding phase-dependent power-budget excess as $\delta_r^\sigma:=P_r^\sigma-P_{\mathrm{avg}}$. By the definition of $\sigma$,
\begin{align}
    \sum_{r=0}^{L-1}\delta_r^\sigma
    &=L(f_{\mathrm{s}}\sigma P_{\max}
    -P_{\mathrm{avg}})
    \leq 0.
    \label{eq:app_benchmark_power_feasibility}
\end{align}
Moreover, since $P_r^\sigma\in[0,P_{\max}]$, we have $|\delta_r^\sigma|\leq c_P$ for every phase.

Let $g^\sigma:=\bar A_L(\boldsymbol{\eta}^\sigma)$ denote the long-term average AoI of the benchmark policy. Recall that $w_r$ is the expected number of slots until the next successful update, satisfying
\begin{equation*}
    w_r=1+q_r^\sigma w_{r\oplus 1}.
\end{equation*}
Since the benchmark policy has a positive success probability in at least one temporal phase, the waiting time until the next success has a geometric tail. Consequently, $w_r$ is finite for every phase.

Let $\{\bar a_r^\sigma\}_{r=0}^{L-1}$ denote the periodic steady-state expected AoI profile of the benchmark policy. By Proposition~\ref{prop:aoi_param_periodic},
\begin{equation*}
    \bar a_{r\oplus 1}^\sigma
    =1+q_r^\sigma\bar a_r^\sigma.
\end{equation*}
Combining this recursion with the recursion for $w_r$ yields
\begin{align*}
    w_r\bar a_r^\sigma
    &=\bar a_r^\sigma
    +q_r^\sigma w_{r\oplus 1}\bar a_r^\sigma
    =\bar a_r^\sigma
    +w_{r\oplus 1}
    (\bar a_{r\oplus 1}^\sigma-1).
\end{align*}
Rearranging, we obtain
\begin{equation*}
    w_r\bar a_r^\sigma
    -w_{r\oplus 1}\bar a_{r\oplus 1}^\sigma
    =\bar a_r^\sigma-w_{r\oplus 1}.
\end{equation*}
Summing over one complete period, the left-hand side telescopes by periodicity. Therefore,
\begin{equation}
    g^\sigma
    =\frac{1}{L}\sum_{r=0}^{L-1}\bar a_r^\sigma
    =\frac{1}{L}\sum_{r=0}^{L-1}w_r.
    \label{eq:app_benchmark_waiting_identity}
\end{equation}

We next construct a differential value function for the benchmark policy. Define
\begin{equation*}
    h_r(a):=w_ra+b_r,
\end{equation*}
where the phase-dependent constants $\{b_r\}_{r=0}^{L-1}$ satisfy
\begin{equation*}
    b_{r\oplus 1}-b_r
    =g^\sigma-w_{r\oplus 1}.
\end{equation*}
By \eqref{eq:app_benchmark_waiting_identity}, the right-hand side sums to zero over one period. Hence, a periodic solution $\{b_r\}_{r=0}^{L-1}$ exists. Since adding a common constant does not affect the differential value function's defining equation, we normalize the constants such that $b_r\geq 0$ for every phase.

Under the benchmark policy, the next-slot expected AoI starting from state $(r,a)$ is $1+q_r^\sigma a$. Thus,
\begin{align*}
    &a+\mathbb{E}_\sigma[
        h_{r\oplus 1}(A(t+1))
        \mid S(t)=(r,a)]\\
    &\quad=a+w_{r\oplus 1}
        (1+q_r^\sigma a)+b_{r\oplus 1}\\
    &\quad=(1+q_r^\sigma w_{r\oplus 1})a
        +w_{r\oplus 1}+b_{r\oplus 1}\\
    &\quad=w_ra+b_r+g^\sigma
    =h_r(a)+g^\sigma.
\end{align*}
Consequently, the benchmark differential value function satisfies the policy evaluation equation
\begin{equation}
    g^\sigma+h_r(a)
    =a+\mathbb{E}_\sigma[
        h_{r\oplus 1}(A(t+1))
        \mid S(t)=(r,a)].
    \label{eq:app_benchmark_policy_evaluation}
\end{equation}
This identity provides the phase-dependent terminal potential used in the subsequent drift analysis.

\subsection{Centered Finite-Horizon Value Functions}

Fix a starting phase $r$, initial AoI $a$, and virtual-queue price $z\geq 0$. For a prediction horizon of $k\geq 0$ slots, define the centered finite-horizon value function as
\begin{align}
    H_{k,r}(a,z)
    :=\inf_{\{\pi_i\}_{i=0}^{k-1}}
    \mathbb{E}\Bigg[
        &\sum_{i=0}^{k-1}
        \left(A_i-g^\sigma
        +\frac{z}{V}(P_i-P_{\mathrm{avg}})\right)
        \nonumber\\
        &+h_{r\oplus k}(A_k)
        \,\Bigg|\, A_0=a
    \Bigg].
    \label{eq:app_centered_horizon_value}
\end{align}
For $k=0$, the value function reduces to $H_{0,r}(a,z)=h_r(a)$.

Compared with the original finite-horizon objective in Section~\ref{sec:predictive_vq}, the centered objective differs only by the action-independent quantity
\begin{equation*}
    -kg^\sigma
    -\frac{kzP_{\mathrm{avg}}}{V}
    +b_{r\oplus k}.
\end{equation*}
Therefore, both objectives yield exactly the same minimizing power-control actions. In particular, the first-stage minimizer associated with $H_{K,r}(a,z)$ is the action selected by the $\mathrm{VQ}(K)$ policy.

For any function $u$ of the next-slot AoI, define the centered Bellman operator
\begin{align*}
    (\mathcal{T}_{r,z}u)(a)
    &:=a-g^\sigma+\min_{0\leq P\leq P_{\max}}\Big\{
        \frac{z}{V}(P-P_{\mathrm{avg}})\\
    &\hspace{1cm}+p_r(P)u(1)
        +(1-p_r(P))u(a+1)
    \Big\}.
\end{align*}
The centered finite-horizon value functions satisfy
\begin{equation}
    H_{k,r}(\cdot,z)
    =\mathcal{T}_{r,z}
    H_{k-1,r\oplus 1}(\cdot,z),
    \quad k\geq 1.
    \label{eq:app_centered_bellman_recursion}
\end{equation}

The operator $\mathcal{T}_{r,z}$ is monotone: if $u(a)\leq v(a)$ for every $a$, then $(\mathcal{T}_{r,z}u)(a)\leq(\mathcal{T}_{r,z}v)(a)$ for every $a$. It also preserves additive constants, i.e., $\mathcal{T}_{r,z}(u+c)=\mathcal{T}_{r,z}u+c$ for any constant $c$ independent of the AoI.

We now compare the one-stage Bellman minimization with the randomized benchmark action. Since the minimum over deterministic actions is no greater than the expected value under any randomized action, \eqref{eq:app_benchmark_policy_evaluation} gives
\begin{align*}
    &(\mathcal{T}_{r,z}h_{r\oplus 1})(a)
    \leq a-g^\sigma
    +\frac{z}{V}\delta_r^\sigma\\
    &\qquad+\mathbb{E}_\sigma[
        h_{r\oplus 1}(A(t+1))
        \mid S(t)=(r,a)]
    =h_r(a)+\frac{z}{V}\delta_r^\sigma.
\end{align*}
Thus,
\begin{equation}
    H_{1,r}(a,z)
    \leq h_r(a)+\frac{z}{V}\delta_r^\sigma.
    \label{eq:app_one_stage_benchmark_comparison}
\end{equation}

For a general horizon $k\geq 1$, repeated application of \eqref{eq:app_centered_bellman_recursion} gives
\begin{align*}
    H_{k,r}(\cdot,z)
    =\mathcal{T}_{r,z}
    \cdots
    \mathcal{T}_{r\oplus(k-1),z}
    h_{r\oplus k}.
\end{align*}
Applying \eqref{eq:app_one_stage_benchmark_comparison} to the final Bellman operator and using monotonicity and preservation of additive constants for the preceding operators yields
\begin{align*}
    H_{k,r}(\cdot,z)
    &\leq\mathcal{T}_{r,z}\cdots
    \mathcal{T}_{r\oplus(k-2),z}
    \left(
        h_{r\oplus(k-1)}
        +\frac{z}{V}\delta_{r\oplus(k-1)}^\sigma
    \right)\\
    &=H_{k-1,r}(\cdot,z)
    +\frac{z}{V}\delta_{r\oplus(k-1)}^\sigma,
\end{align*}
where an empty composition of Bellman operators is interpreted as the identity operator. Consequently,
\begin{equation}
    H_{k,r}(a,z)-H_{k-1,r}(a,z)
    \leq\frac{z}{V}\delta_{r\oplus(k-1)}^\sigma.
    \label{eq:app_predictive_horizon_comparison}
\end{equation}
This inequality is the key comparison between two consecutive prediction horizons.

\subsection{Lipschitz Continuity in the Virtual-Queue Price}

We next characterize the sensitivity of the centered finite-horizon value function to changes in the virtual-queue value.

Consider two nonnegative queue values $z$ and $z'$. For any fixed admissible finite-horizon policy, the corresponding centered objectives differ only through the accumulated power-price term. The absolute difference between their expected costs is bounded by
\begin{align*}
    \left|
        \frac{z'-z}{V}
        \mathbb{E}\left[
            \sum_{i=0}^{k-1}(P_i-P_{\mathrm{avg}})
        \right]
    \right|
    &\leq\frac{|z'-z|}{V}
    \sum_{i=0}^{k-1}
    \mathbb{E}[|P_i-P_{\mathrm{avg}}|]\\
    &\leq\frac{kc_P}{V}|z'-z|.
\end{align*}
Since this bound holds uniformly over all admissible finite-horizon policies, taking the infimum over these policies gives
\begin{equation}
    |H_{k,r}(a,z')-H_{k,r}(a,z)|
    \leq\frac{kc_P}{V}|z'-z|.
    \label{eq:app_predictive_queue_lipschitz}
\end{equation}
In particular, the $(K-1)$-step continuation value is $(K-1)c_P/V$-Lipschitz in the virtual-queue value.

The virtual-queue dynamics also imply
\begin{equation*}
    |Z(t+1)-Z(t)|\leq c_P.
\end{equation*}
Combining this bound with \eqref{eq:app_predictive_queue_lipschitz}, we obtain
\begin{align}
    &H_{K-1,r}(a,Z(t+1))
    -H_{K-1,r}(a,Z(t))
    \leq\frac{(K-1)c_P^2}{V}.
    \label{eq:app_predictive_price_change}
\end{align}
This inequality bounds the effect of updating the virtual-queue price between two consecutive receding-horizon optimizations.

\subsection{Composite Lyapunov Function and One-Slot Drift}

Let $\mathcal{F}_t$ denote the system history available at the beginning of slot $t$, including the current phase, AoI, and virtual-queue value. For notational convenience, write $(r,a,z)=(r(t),A(t),Z(t))$ and let $A'=A(t+1)$ and $z'=Z(t+1)$.

By construction, the action selected by the $\mathrm{VQ}(K)$ policy attains the Bellman minimum associated with $H_{K,r}(a,z)$. Therefore, \eqref{eq:app_centered_bellman_recursion} gives
\begin{align*}
    H_{K,r}(a,z)
    &=a-g^\sigma
    +\frac{z}{V}(P(t)-P_{\mathrm{avg}})\\
    &\quad+\mathbb{E}[
        H_{K-1,r\oplus 1}(A',z)
        \mid\mathcal{F}_t].
\end{align*}
Combining this identity with \eqref{eq:app_predictive_horizon_comparison} for $k=K$ yields
\begin{align}
    &V(a-g^\sigma)
    +z(P(t)-P_{\mathrm{avg}})
    \nonumber\\
    &\quad+V\mathbb{E}[
        H_{K-1,r\oplus 1}(A',z)
        \mid\mathcal{F}_t]
    -VH_{K-1,r}(a,z)
    \nonumber\\
    &\quad\leq z\delta_{r\oplus(K-1)}^\sigma.
    \label{eq:app_predictive_centered_inequality}
\end{align}

We now define the composite Lyapunov function as
\begin{equation}
    \Psi(t):=
    \frac{Z(t)^2}{2}
    +VH_{K-1,r(t)}(A(t),Z(t))
    +C,
    \label{eq:app_predictive_composite_lyapunov}
\end{equation}
where $C$ is a finite constant chosen below to ensure nonnegativity and a quadratic lower bound in the virtual-queue value.

The quadratic virtual-queue drift satisfies
\begin{equation*}
    \frac{(z')^2-z^2}{2}
    \leq z(P(t)-P_{\mathrm{avg}})
    +\frac{c_P^2}{2}.
\end{equation*}
Using this inequality together with \eqref{eq:app_predictive_price_change}, we obtain
\begin{align*}
    &\mathbb{E}[\Psi(t+1)-\Psi(t)
    \mid\mathcal{F}_t]\\
    &\quad\leq z(P(t)-P_{\mathrm{avg}})
    +\frac{c_P^2}{2}\\
    &\qquad+V\mathbb{E}[
        H_{K-1,r\oplus 1}(A',z')
        \mid\mathcal{F}_t]\\
    &\qquad-VH_{K-1,r}(a,z)\\
    &\quad\leq z(P(t)-P_{\mathrm{avg}})
    +\left(K-\frac{1}{2}\right)c_P^2\\
    &\qquad+V\mathbb{E}[
        H_{K-1,r\oplus 1}(A',z)
        \mid\mathcal{F}_t]\\
    &\qquad-VH_{K-1,r}(a,z).
\end{align*}
Adding $V(a-g^\sigma)$ to both sides and applying \eqref{eq:app_predictive_centered_inequality} gives
\begin{align}
    &\mathbb{E}\left[
        \Psi(t+1)-\Psi(t)
        +V(A(t)-g^\sigma)
        \mid\mathcal{F}_t
    \right]
    \nonumber\\
    &\quad\leq
    \left(K-\frac{1}{2}\right)c_P^2
    +Z(t)\delta_{r(t)\oplus(K-1)}^\sigma.
    \label{eq:slot_predictive_drift}
\end{align}
This establishes the desired one-slot predictive drift inequality.

\subsection{Lower Bound on the Composite Lyapunov Function}

To telescope \eqref{eq:slot_predictive_drift}, we must establish a uniform lower bound on $\Psi(t)$. This bound is also needed to prove mean-rate stability of the virtual queue.

Recall that the benchmark differential value function is normalized such that $h_r(a)\geq 0$. Moreover, $A_i\geq 1$ and $P_i\geq 0$ for every prediction stage. Hence, every stage cost in \eqref{eq:app_centered_horizon_value} satisfies
\begin{equation*}
    A_i-g^\sigma
    +\frac{z}{V}(P_i-P_{\mathrm{avg}})
    \geq-g^\sigma-\frac{zP_{\mathrm{avg}}}{V}.
\end{equation*}
It follows that
\begin{equation*}
    H_{K-1,r}(a,z)
    \geq-(K-1)g^\sigma
    -\frac{(K-1)zP_{\mathrm{avg}}}{V}.
\end{equation*}
Substituting this bound into \eqref{eq:app_predictive_composite_lyapunov} yields
\begin{align*}
    \Psi(t)
    &\geq\frac{z^2}{2}
    -(K-1)P_{\mathrm{avg}}z
    -V(K-1)g^\sigma+C\\
    &\geq\frac{z^2}{4}
    -(K-1)^2P_{\mathrm{avg}}^2
    -V(K-1)g^\sigma+C,
\end{align*}
where the last inequality follows by completing the square.

Therefore, choosing
\begin{equation*}
    C:=(K-1)^2P_{\mathrm{avg}}^2
    +V(K-1)g^\sigma
\end{equation*}
ensures that
\begin{equation}
    \Psi(t)\geq\frac{Z(t)^2}{4}\geq 0
    \quad\text{for all }t\geq 0.
    \label{eq:app_predictive_lyapunov_lower_bound}
\end{equation}
Thus, the composite Lyapunov function is nonnegative and grows at least quadratically with the virtual-queue value.

\subsection{Drift Bound over a Complete Channel Period}

The one-slot drift inequality in \eqref{eq:slot_predictive_drift} contains the phase-dependent term $Z(t)\delta_{r(t)\oplus(K-1)}^\sigma$, which need not be nonpositive in every slot. We therefore aggregate this term over a complete channel period.
Consider any interval of $L$ consecutive slots starting at time $t_0$. Since the shifted phases $r(t_0+i)\oplus(K-1)$ cover all temporal phases exactly once as $i$ ranges from $0$ to $L-1$, \eqref{eq:app_benchmark_power_feasibility} implies
\begin{align*}
    \sum_{i=0}^{L-1}
    \delta_{r(t_0+i)\oplus(K-1)}^\sigma
    =\sum_{r=0}^{L-1}\delta_r^\sigma
    \leq 0.
\end{align*}

Decomposing the virtual-queue value into its initial value and its subsequent variation gives
\begin{align*}
    &\sum_{i=0}^{L-1}
    Z(t_0+i)\delta_{r(t_0+i)\oplus(K-1)}^\sigma
    =Z(t_0)
    \sum_{i=0}^{L-1}
    \delta_{r(t_0+i)\oplus(K-1)}^\sigma\\
    &\hspace{2.2cm}+\sum_{i=0}^{L-1}
    (Z(t_0+i)-Z(t_0))
    \delta_{r(t_0+i)\oplus(K-1)}^\sigma\\
    &\quad\leq\sum_{i=0}^{L-1}
    |Z(t_0+i)-Z(t_0)|
    |\delta_{r(t_0+i)\oplus(K-1)}^\sigma|.
\end{align*}
Here, the inequality follows because $Z(t_0)\geq 0$ and the sum of the phase-dependent power-budget excesses is nonpositive.

Since $|Z(t+1)-Z(t)|\leq c_P$, we have $|Z(t_0+i)-Z(t_0)|\leq ic_P$. Combining this relation with $|\delta_r^\sigma|\leq c_P$ yields 
\begin{align}
    &\sum_{i=0}^{L-1}
    Z(t_0+i)\delta_{r(t_0+i)\oplus(K-1)}^\sigma
    \leq c_P^2\sum_{i=0}^{L-1}i
    =\frac{L(L-1)}{2}c_P^2.
    \label{eq:app_predictive_period_power_bound}
\end{align}

Taking expectations in \eqref{eq:slot_predictive_drift}, summing over the $L$ consecutive slots, and applying \eqref{eq:app_predictive_period_power_bound}, we obtain
\begin{align*}
    &\mathbb{E}[\Psi(t_0+L)-\Psi(t_0)]
    +V\sum_{i=0}^{L-1}
    \left(\mathbb{E}[A(t_0+i)]-g^\sigma\right)\\
    &\quad\leq L\left(K-\frac{1}{2}\right)c_P^2
    +\frac{L(L-1)}{2}c_P^2
    =L\left(K+\frac{L}{2}-1\right)c_P^2.
\end{align*}
Thus, defining $B_K:=(K+L/2-1)c_P^2$, we obtain the complete-period drift inequality
\begin{align}
    &\mathbb{E}[\Psi(t_0+L)-\Psi(t_0)]
    +V\sum_{i=0}^{L-1}\mathbb{E}[A(t_0+i)] \label{eq:app_predictive_period_drift} \\
    &\hspace{5cm}\leq L(Vg^\sigma+B_K). \nonumber
\end{align}

\subsection{Average AoI Performance Bound}

Consider a time horizon consisting of $N$ complete channel periods, i.e., $T=NL$. Summing \eqref{eq:app_predictive_period_drift} over the $N$ periods yields
\begin{align}
    &\mathbb{E}[\Psi(T)]-\Psi(0)
    +V\sum_{t=0}^{T-1}\mathbb{E}[A(t)]
    \leq T(Vg^\sigma+B_K).
    \label{eq:app_predictive_telescoping_bound}
\end{align}
By \eqref{eq:app_predictive_lyapunov_lower_bound}, $\Psi(T)\geq 0$. Therefore,
\begin{equation*}
    \frac{1}{T}\sum_{t=0}^{T-1}\mathbb{E}[A(t)]
    \leq g^\sigma+\frac{B_K}{V}
    +\frac{\Psi(0)}{VT}.
\end{equation*}
Since the initial AoI is finite and $Z(0)=0$, the initial composite Lyapunov value $\Psi(0)$ is finite. Taking the limit superior along complete-period horizons gives
\begin{equation*}
    \limsup_{N\to\infty}
    \frac{1}{NL}\sum_{t=0}^{NL-1}\mathbb{E}[A(t)]
    \leq g^\sigma+\frac{B_K}{V}.
\end{equation*}

To extend this bound to arbitrary horizons, let $T^+:=L\lceil T/L\rceil$ denote the smallest complete-period horizon no smaller than $T$. By nonnegativity of the AoI,
\begin{equation*}
    \frac{1}{T}\sum_{t=0}^{T-1}\mathbb{E}[A(t)]
    \leq\frac{T^+}{T}
    \frac{1}{T^+}\sum_{t=0}^{T^+-1}\mathbb{E}[A(t)].
\end{equation*}
Since $T^+/T\to 1$ as $T\to\infty$, the same bound holds for arbitrary time horizons. Consequently,
\begin{equation*}
    \bar A_{\mathrm{VQ}(K)}
    \leq g^\sigma+\frac{B_K}{V}.
\end{equation*}
Substituting the definitions of $g^\sigma$ and $B_K$ yields
\begin{equation*}
    \bar A_{\mathrm{VQ}(K)}
    \leq\bar A_L(\boldsymbol{\eta}^\sigma)
    +\frac{(K+L/2-1)c_P^2}{V},
\end{equation*}
which establishes \eqref{eq:intermediate_slot_dpp_bound}.

\subsection{Mean-Rate Stability and Average-Power Feasibility}

We next establish that the virtual queue is mean-rate stable. Since the AoI is nonnegative, \eqref{eq:app_predictive_telescoping_bound} implies
\begin{equation*}
    \mathbb{E}[\Psi(T)]
    \leq\Psi(0)+T(Vg^\sigma+B_K)
\end{equation*}
for every complete-period horizon $T=NL$.

Applying the quadratic lower bound in \eqref{eq:app_predictive_lyapunov_lower_bound} gives
\begin{equation*}
    \frac{1}{4}\mathbb{E}[Z(T)^2]
    \leq\Psi(0)+T(Vg^\sigma+B_K).
\end{equation*}
Consequently, by the Cauchy--Schwarz inequality,
\begin{align*}
    \frac{\mathbb{E}[Z(T)]}{T}
    &\leq\frac{\sqrt{\mathbb{E}[Z(T)^2]}}{T} 
    \leq\frac{2\sqrt{\Psi(0)+T(Vg^\sigma+B_K)}}{T}.
\end{align*}
The right-hand side converges to zero as $T\to\infty$ along complete-period horizons.

For an arbitrary horizon $T$, let $T^-:=L\lfloor T/L\rfloor$. Since the virtual-queue variation per slot is bounded by $c_P$, we have
\begin{equation*}
    Z(T)\leq Z(T^-)+(L-1)c_P.
\end{equation*}
Dividing by $T$ and taking expectations shows that the mean-rate stability result also holds for arbitrary horizons. Therefore,
\begin{equation}
    \lim_{T\to\infty}\frac{\mathbb{E}[Z(T)]}{T}=0.
    \label{eq:app_predictive_mean_rate_stability}
\end{equation}

From the virtual-queue dynamics,
\begin{equation*}
    Z(t+1)\geq Z(t)+P(t)-P_{\mathrm{avg}}.
\end{equation*}
Summing this inequality over $t=0,\ldots,T-1$ and recalling that $Z(0)=0$ gives
\begin{equation*}
    \sum_{t=0}^{T-1}P(t)
    \leq TP_{\mathrm{avg}}+Z(T).
\end{equation*}
Taking expectations, dividing by $T$, and applying \eqref{eq:app_predictive_mean_rate_stability}, we obtain
\begin{align*}
    \bar P_{\mathrm{VQ}(K)}
    &=\limsup_{T\to\infty}
    \frac{1}{T}\sum_{t=0}^{T-1}\mathbb{E}[P(t)]
    \leq P_{\mathrm{avg}}
    +\lim_{T\to\infty}\frac{\mathbb{E}[Z(T)]}{T}\\
    &=P_{\mathrm{avg}}.
\end{align*}
Hence, the $\mathrm{VQ}(K)$ policy satisfies the average-power constraint for every $K\in\{1,\ldots,L\}$ and $V>0$.

\subsection{Multiplicative Approximation Guarantee}

By the independent thinning bound established in Appendix~\ref{app:power_slack_ratio}, the benchmark average AoI satisfies
\begin{equation*}
    \bar A_L(\boldsymbol{\eta}^\sigma)
    \leq\frac{2-\sigma}{\sigma}\bar A^\star.
\end{equation*}
Combining this inequality with \eqref{eq:intermediate_slot_dpp_bound} gives
\begin{equation*}
    \bar A_{\mathrm{VQ}(K)}
    \leq\frac{2-\sigma}{\sigma}\bar A^\star
    +\frac{(K+L/2-1)c_P^2}{V}.
\end{equation*}
Since $K\leq L$, we have
\begin{equation*}
    K+\frac{L}{2}-1
    \leq\frac{3L}{2}-1.
\end{equation*}
For any $\epsilon>0$, choosing
\begin{equation*}
    V=\frac{(3L/2-1)c_P^2}
    {\epsilon\bar A_{\mathrm{PLB}}}
\end{equation*}
therefore yields
\begin{align*}
    \bar A_{\mathrm{VQ}(K)}
    &\leq\frac{2-\sigma}{\sigma}\bar A^\star
    +\epsilon\bar A_{\mathrm{PLB}}
    \leq\left(
        \frac{2-\sigma}{\sigma}+\epsilon
    \right)\bar A^\star,
\end{align*}
where the last inequality follows from Theorem~\ref{theorem:phase_aware_lower_bound}.

Finally, dividing both sides by $\bar A^\star>0$ gives
\begin{equation*}
    \frac{\bar A_{\mathrm{VQ}(K)}}{\bar A^\star}
    \leq\frac{2-\sigma}{\sigma}+\epsilon.
\end{equation*}
Since the chosen value of $V$ is independent of $K$, this guarantee holds simultaneously for every $K\in\{1,\ldots,L\}$. This completes the proof. \hfill$\square$